\documentclass[12pt,reqno]{amsart}
\usepackage{booktabs}

\usepackage{amssymb,amsthm}
\usepackage{amsmath}
\usepackage[authoryear,round]{natbib}

\usepackage[letterpaper,margin=1.25in]{geometry}
\usepackage{setspace}
\SetSinglespace{1.241}
\usepackage{mathpazo}
\usepackage{microtype}
\usepackage{xcolor}
\usepackage{tikz}
\usetikzlibrary{arrows.meta}

\usepackage{etoolbox}
\patchcmd{\abstract}{\Small}{\normalsize}{}{\PackageWarningNoLine{preamble}{abstract font patch failed}}
\usepackage{needspace}
\usepackage{float}
\patchcmd{\section}{\scshape}{\bfseries}{}{}
\makeatletter
\renewcommand{\@secnumfont}{\bfseries}
\makeatother

\theoremstyle{plain}
\newtheorem{theorem}{Theorem}
\newtheorem{proposition}{Proposition}
\newtheorem{lemma}{Lemma}

\newtheoremstyle{boldremark}
 {8pt plus 2pt minus 1pt}{8pt plus 2pt minus 1pt}
 {\normalfont}{}
 {\bfseries}{.}
 {.5em}{}
\theoremstyle{boldremark}
\newtheorem{remark}{Remark}

\newtheorem{example}{Example}

\usepackage[
 colorlinks=true,
 linkcolor=blue,
 citecolor=blue,
 urlcolor=blue,
 filecolor=blue,
 hyperfootnotes=false,
 hyperindex,
 breaklinks
]{hyperref}

\newcommand{\E}{\mathbb E}
\newcommand{\Prb}{\mathbb P}
\newcommand{\1}{\mathbf 1}
\newcommand{\T}{\mathcal T}
\newcommand{\CO}{\ensuremath{\mathrm{CO}}}
\newcommand{\OC}{\ensuremath{\mathrm{OC}}}
\newcommand{\Eg}{\mathrm{E}}
\newcommand{\Ng}{\mathrm{N}}
\newcommand{\dCO}{\ensuremath{\mathrm{dCO}}}
\newcommand{\dOC}{\ensuremath{\mathrm{dOC}}}
\providecommand{\theHtheorem}{\arabic{theorem}}
\providecommand{\theHproposition}{\arabic{proposition}}
\providecommand{\theHlemma}{\arabic{lemma}}
\providecommand{\theHcorollary}{\arabic{corollary}}
\providecommand{\theHremark}{\arabic{remark}}
\newcommand{\beginoanumbering}{%
\setcounter{section}{0}\setcounter{equation}{0}%
\setcounter{theorem}{0}\setcounter{proposition}{0}\setcounter{lemma}{0}%
\setcounter{corollary}{0}\setcounter{remark}{0}%
\renewcommand{\thesection}{S.\arabic{section}}%
\renewcommand{\theequation}{S.\arabic{equation}}%
\renewcommand{\thetheorem}{S.\arabic{theorem}}%
\renewcommand{\theproposition}{S.\arabic{proposition}}%
\renewcommand{\thelemma}{S.\arabic{lemma}}%
\renewcommand{\thecorollary}{S.\arabic{corollary}}%
\renewcommand{\theremark}{S.\arabic{remark}}%
\setcounter{table}{0}\renewcommand{\thetable}{S.\arabic{table}}%
\renewcommand{\theHtable}{supplement.\arabic{table}}%
\renewcommand{\theHsection}{supplement.\arabic{section}}%
\renewcommand{\theHequation}{supplement.\arabic{equation}}%
\renewcommand{\theHtheorem}{supplement.\arabic{theorem}}%
\renewcommand{\theHproposition}{supplement.\arabic{proposition}}%
\renewcommand{\theHlemma}{supplement.\arabic{lemma}}%
\renewcommand{\theHcorollary}{supplement.\arabic{corollary}}%
\renewcommand{\theHremark}{supplement.\arabic{remark}}%
}

\hypersetup{
  pdftitle={Should the Set-Aside Auction Come First?},
  pdfauthor={David S. Ahn, Selman Erol, and M. Bumin Yenmez},
  pdfsubject={Set-asides, sequential auctions, first-price auctions, information masking, efficiency, information rents}
}

\title[Should the Set-Aside Auction Come First?]{Should the Set-Aside Auction Come First?}
\author[Ahn, Erol, and Yenmez]{David S. Ahn \and Selman Erol \and M. Bumin Yenmez}
\thanks{Ahn: Olin Business School, Washington University in St.~Louis, USA  (\texttt{ahnd@wustl.edu}).\newline
Erol: Tepper School of Business, Carnegie Mellon University, USA (\texttt{erol@cmu.edu}).\newline
Yenmez: Department of Economics, Washington University in St.~Louis, USA; Durham University, UK; and \"Ozye\u{g}in University, T\"urkiye (\texttt{bumin@wustl.edu}).\newline
We used ChatGPT and Claude to proofread the paper. We take responsibility for the claims in the paper.}

\allowdisplaybreaks
\makeatletter\@clubpenalty=150\makeatother
\newif\ifincludesupplement
\includesupplementtrue
\newcommand{\supplementref}[2]{\ifincludesupplement\autoref{#1}\else#2\fi}

\begin{document}
\begin{abstract}
We study the order of sequential first-price auctions for identical
objects, one reserved for eligible bidders and one open to all.
Bidders have unit demand and independent private values. Efficiency
requires that the eligible runner-up win an object exactly when her
value exceeds the highest ineligible value. Under open first, her
value cannot affect who wins the open object. Under set-aside first,
it can, but asymmetric bidding can let a lower-valued bidder
win. With a common distribution and equal-sized groups,
set-aside first yields higher expected welfare in every regular
equilibrium. Under log-concavity, the same holds with more ineligible
bidders. With more ineligible bidders and nondecreasing elasticity,
eligible bidders receive more expected gross value under set-aside
first, reversing the ranking in our truthful direct benchmark. Yet in
a uniform example, eligible bidders earn higher expected utility under
open first even though set-aside first yields higher welfare and
eligible-group gross value.

\vspace{1em}

\vspace{0.5em}

\end{abstract}

\date{}
\maketitle

\section{Introduction}

The U.S.\ federal government aims to award at least 23 percent of prime
contract dollars to small businesses and at least 5 percent of prime
and subcontract dollars to each
of three groups: small disadvantaged businesses, women-owned small businesses,
and service-disabled veteran-owned small businesses.\footnote{15 U.S.C.\
\S\,644(g)(1)(A). The National Defense Authorization Act for Fiscal Year 2024
(P.L.~118-31) raised the service-disabled veteran-owned goal from 3 to 5 percent.}
A principal instrument for satisfying these goals is the \emph{set-aside auction},
a competition open only to firms in the designated class. Should eligible firms compete for the
set-aside before they bid alongside other firms in an open auction?

Until 2020, when a federal agency split a batch of contracts into a set-aside portion reserved for small businesses and an open portion open to all, the rules required awarding the open portion first.\footnote{Former FAR 19.502-3(c)(1) and (c)(2)(i). The set-aside portion
was negotiated only with eligible firms that had submitted responsive offers
on the open portion. FAR Case 2014-002 in Federal Acquisition Circular 2020-05
replaced this section, effective March 30, 2020. See 85 FR 11746, 11761
(February 27, 2020).}
The Federal Communications Commission likewise first auctioned licenses for the
open A and B blocks of broadband personal communications services (PCS)
spectrum, used for mobile phones, in 1994--95, and then the C block, reserved
for entrepreneurs and small businesses, in 1995--96.\footnote{FCC Auction
No.~4 (A and B blocks) ran from December 5, 1994, to March 13, 1995, and
Auction No.~5 (C block) from December 18, 1995, to May 6, 1996.
The FCC used simultaneous multiple-round bidding within each auction,
and qualifying small businesses received bidding credits in the C-block
auction (FCC 94-295, paragraph~6, and FCC 97-342, footnote~222). The C block
auction had been scheduled to begin 75 days after the A and B block
auction closed but was delayed by litigation. See FCC 02-179, Appendix~B,
Table~1B, p.~B-4 (July 3, 2002), FCC 95-301, paragraph~3 (July 18, 1995),
FCC 99-66, paragraph~2 (April 5, 1999), and \emph{Economic Report of the
President} (1997), p.~214, Box~6--9.}
South Africa used the reverse order in its 2022 spectrum auction.
The regulator first awarded spectrum in a round restricted to
Tier~2 operators. It published the winners' prices two days before
opening bidding to all six qualified operators.\footnote{Each winner
paid the sum of the reserve prices for its lots plus the highest
losing bid premium. Subtracting the reserve prices from either
winner's published price gives a premium of R200,000. Both winners
remained eligible for the main auction, which used simultaneous
multiple-round ascending bidding. See the Independent Communications
Authority of South Africa's
\href{https://www.icasa.org.za/uploads/files/ITA-for-the-licensing-of-IMT-Radio-Frequency-Spectrum-bands-IMT700-IMT800-IMT2600-and-IMT3500.pdf}{2021 Invitation to Apply},
sections~5.4, 17.1.1, and 17.2.7.3, and its
\href{https://www.icasa.org.za/news/2022/icasa-announces-results-of-the-opt-in-phase-of-the-bidding-process}{opt-in results}
of March~8, 2022.}

\Needspace{3\baselineskip} 
To model these processes, we study sequential first-price sealed-bid auctions for two identical objects,
one reserved for eligible bidders and one open to all bidders. Bidders have
unit demand and independent private values, possibly from different
distributions across eligible and ineligible bidders. The first winner exits, and her identity and winning bid
are made public. We study regular equilibria, defined in
\autoref{sec:equilibrium-concept}, whose requirements include a common strategy
within each group and strictly increasing bids over the values that can reach
each public history. Holding the reservation, auction format, and disclosure
rule fixed, we ask how selling order affects total welfare, the value
allocated to eligible bidders (their \emph{gross value}), and their utility net of
payments.

\Needspace{4\baselineskip}
\begin{example}[Selling order and information]\label{ex:running}
Consider three eligible and four ineligible bidders with independent uniform
values on $[0,1]$. Suppose the eligible bidders have values $0.9$, $0.3$, and $0.1$,
and the ineligible bidders have values $0.5$, $0.4$, $0.2$, and $0.1$.
Call the bidder with the highest value in each group its \emph{leader}.
Here the eligible and ineligible leaders have values $0.9$ and $0.5$,
respectively. The eligible bidder with the second-highest value, $0.3$,
is the \emph{eligible runner-up}.
Under open first, the $0.9$ bidder wins the open object and the $0.3$
bidder wins the set-aside in every regular equilibrium. The ineligible leader, who values
an object at $0.5$, would contribute more to welfare than the runner-up.
Suppose instead that the runner-up values an object at $0.7$. The same
two eligible bidders win, this time efficiently. Since bids rise with
value within each group, the runner-up is outbid by the $0.9$ bidder at
both profiles, and the open auction is decided by the two leaders'
values alone, whatever the runner-up's value happens to be. We call
this effect \emph{information masking}.

Under set-aside first, the $0.9$ bidder wins and exits. In the
continuation game at the revealed value $0.9$, the remaining values
are independent. Eligible values are uniform on $[0,0.9]$ and
ineligible values are uniform on $[0,1]$. In every regular equilibrium
of this continuation game, the $0.5$ bidder wins the open object in
the first profile and the $0.7$ bidder wins it in the second
(\autoref{sec:static-info}). Here the runner-up's bid changes who wins
the open auction, and both allocations are efficient. Truncation also makes the
runner-up bid more than an ineligible bidder with the same positive
value. At other profiles she can therefore outbid an ineligible leader
who values the open object more.
\end{example}

To separate the effect of selling order from the effect of strategic
bidding, we first study a direct benchmark. The auctioneer uses one
report per bidder for both objects. She awards each object in turn to
the bidder with the highest report among those who qualify for it and
have yet to receive an object. To price a winner's object, the auctioneer
holds the other reports fixed and considers all reports that would win
this bidder either object. The winner pays the infimum of those reports.
With this critical price, truth-telling is a dominant strategy for both
selling orders.
In this benchmark, set-aside first is \emph{constrained efficient}: it maximizes
total welfare subject to awarding at least one object to an eligible
bidder. The two orders select different winners only when the ineligible
leader's value lies between those of the eligible leader and the eligible
runner-up. Open first then awards both objects to eligible bidders, so it
gives them more expected gross value. It also gives them more expected
utility (\autoref{prop:direct-benchmark}).

We then study equilibrium bidding when the reserved object and the open
object are sold sequentially by first-price sealed-bid auctions. Bidders
submit a separate bid in each auction they enter, and each winner pays
her own bid. Both selling orders admit a regular equilibrium
(\autoref{thm:global-existence}). Under set-aside first, the final open
auction depends on the value the winner reveals, and we select its
equilibria jointly across those values so that bids in the initial
set-aside are strictly increasing.
In \autoref{thm:masking-decomposition}(i), we decompose each order's expected
welfare shortfall from constrained efficiency. Given only the two
leaders' values, the best rule uses the eligible leader's value to
compute the runner-up's expected value. It selects the ineligible
leader when her value exceeds this conditional mean. The welfare cost
of using the mean in place of the runner-up's realized value is the
\emph{information loss}. Open-first equilibrium bids can imply a
different cutoff for the ineligible leader. We call the additional
welfare loss from using that cutoff the \emph{implementation loss}.
Under set-aside first, the eligible runner-up competes directly with the
ineligible leader. The bidder with the lower value can win the open object because
the two groups use different bid functions. The resulting welfare loss is the \emph{strategic distortion}.%
\footnote{If the final open auction were second-price, bidding one's
value there would be weakly dominant. With a common strictly increasing
bid function in the initial set-aside, the eligible leader wins it.
Truthful bidding in the final auction then awards the open object to
the highest-valued remaining bidder, so the allocation is constrained
efficient. Our first-price format captures sealed-bid procurement in
which the agency pays each winning firm its own offer.}
Set-aside first therefore yields higher expected welfare exactly when
its strategic distortion is smaller than the sum of the information
and implementation losses under open first. We compare the orders by
bounding the cutoffs above which the ineligible leader receives an
object. The rankings below hold in every regular equilibrium, under
their respective conditions, without solving for equilibrium bids.

With a common log-concave value distribution and at least as many ineligible
as eligible bidders, set-aside first yields higher expected welfare. With
a common distribution and equal group sizes, no shape restriction is needed.
The welfare ranking also holds with more ineligible bidders if their value
distribution dominates the eligible distribution in the reverse hazard rate
order and is log-concave. In each of these cases, the strategic
distortion under set-aside first is smaller than the information loss alone.
Set-aside first therefore yields higher expected welfare than any rule that
gives one object to the eligible leader and uses only the two leaders' values
to allocate the other. With a common distribution, more ineligible bidders,
and nondecreasing elasticity of the value distribution, set-aside first gives
eligible bidders more expected gross value, reversing the direct benchmark
(\autoref{thm:allocative-consequences}). Under these conditions, set-aside
first leaves the remaining eligible bidders with no later auction to fall
back on and a bid advantage from truncation, while the eligible leader's
chance of winning the later set-aside limits her bid under open first.
As a result, set-aside first raises the group's expected gross value above
its level under the constrained-efficient allocation, and open first lowers
it below that level.

When the ineligible distribution dominates the eligible distribution in the
reverse hazard rate order, set-aside first gives the eligible group more
expected utility than it receives under set-aside first in the direct
benchmark. Expected utility under open first can lie above both of these
levels, between them, or below both (\autoref{thm:minority-utility}). With
uniform values and fourteen eligible and fifteen ineligible bidders,
set-aside first yields higher expected welfare and higher expected gross
value for eligible bidders than open first, yet open first gives them higher
expected utility. Under open first the runner-up receives an object whenever
the eligible leader wins the open auction, regardless of her own value.
Serving low types raises the rents of higher types.

\textbf{Related Literature.} Sequential auctions of identical objects are
studied by \citet{Weber1983} and \citet{MilgromWeber2000}. Selling order can affect
competition, efficiency, or revenue in settings where objects differ,
buyers value combinations of objects, or bidders face budget constraints
\citep{Elmaghraby2003,BenoitKrishna2001,ShiXing2022,GunayMengPerez2026}.
\citet{CasonKannanSiebert2011} and \citet{Azacis2020} study how bidding
responds to what the auctioneer discloses between auctions.
In our setting the objects are identical and the disclosure rule is fixed.
The first winner exits, and the auctioneer announces her identity and winning bid.
Selling order determines whether the eligible runner-up can influence the open
allocation. Under open first, the auctioneer receives her bid, but only the
two group leaders can win. Under set-aside first, the eligible leader exits
before the open auction, so the runner-up competes directly with the
ineligible leader.
Our comparison concerns the allocation rather than the information
that auction prices convey to an outside observer
\citep{AwayaKrishnaOsipov2026}.

To analyze the final open auction, we draw on the theory of asymmetric first-price
auctions \citep{Lebrun1999,MaskinRiley2000,OlszewskiRenySiegel2026}. Under
set-aside first, we construct continuation equilibria of the final open
auction that vary continuously with the value revealed by the winning
set-aside bid. We select them so that an eligible bidder whose value equals
the revealed value has a willingness to pay for the set-aside that is
nondecreasing in that value, which yields a strictly increasing bid in the
initial set-aside. Like \citet{Kirkegaard2009,Kirkegaard2012}, we use bounds on equilibrium behavior
to make comparisons without explicitly solving for bidding strategies.

Researchers have studied how set-asides and bid preferences affect entry and
competition \citep{AyresCramton1996,RothkopfHarstadFu2003,KrasnokutskayaSeim2011,Marion2007,Nakabayashi2013,AtheyCoeyLevin2013,PaiVohra2012}.
In contrast, we hold the bidder pool and the reservation fixed to isolate the effect of
selling order.

In school choice, \citet{HafalirYenmezYildirim2013} and
\citet{EcheniqueYenmez2015} give applicants priority up to the reserve
for their type.
Under the soft-bound rule of \citet{EhlersHafalirYenmezYildirim2014},
a school gives a type priority while its lower bound is unfilled.
Take a school with two seats, one reserved for eligible applicants,
and no other type-specific ceilings. If the school ranks applicants by value, each of these rules first
admits the eligible leader and then the best applicant who is left.
Direct set-aside first chooses the same two applicants.

For a fixed applicant pool and fixed priorities,
\citet{DurKominersPathakSonmez2018} show that a school admits weakly more
eligible students when it fills its open seats first, since an eligible
student who wins an open seat leaves a reserved seat free for another
eligible student. Open first also favors eligible bidders in our direct benchmark,
where it gives them higher expected gross value. Students make no payments
in these school-choice models. Our winners pay critical prices in the
benchmark, and open first gives eligible bidders higher expected utility
as well. Under first-price bidding, set-aside first can give the group
higher expected gross value, and either order can give it higher
expected utility.

\section{Model and Direct Benchmark}\label{sec:model}
In this section, we introduce the model, our equilibrium concept, and a direct benchmark.

\subsection{Environment}\label{sec:environment}

A seller has two identical objects, and bidders have unit demand.
Each bidder belongs to one of two disjoint groups: \emph{eligible}
bidders $\Eg$ and \emph{ineligible} bidders $\Ng$. One object is
reserved for $\Eg$, and the other is open to both groups.
There are $m\ge3$ eligible bidders and $n\ge2$ ineligible bidders.
Even if an eligible bidder wins the first auction, at least two eligible
bidders remain for the second. In the open auction, each ineligible bidder
faces eligible bidders as well as the other $n-1$ ineligible bidders.
Competition from those $n-1$ rivals gives the lower bound in
\autoref{lem:ordinary-lower}.

Bidder $i\in\Eg\cup\Ng$ privately observes her value $v_i\in[0,1]$
for an object. Values are drawn independently across bidders and
are identically distributed within each group.
For $g\in\{\Eg,\Ng\}$, let $F_g$ denote the cumulative distribution
function of values in group $g$. Each $F_g$ is continuous and
strictly increasing on $[0,1]$, with $F_g(0)=0$ and $F_g(1)=1$,
and has a positive and
continuously differentiable density $f_g$ on $(0,1)$.
The density conditions apply only inside the interval, so the power
family $F(v)=v^\alpha$, which we use later, qualifies with $\alpha>0$.\footnote{Its density goes to zero at the origin when
$\alpha>1$ and to infinity when $0<\alpha<1$.}

Group membership and the value distributions $F_{\Eg}$ and $F_{\Ng}$
are common knowledge. If $F_{\Eg}=F_{\Ng}$, we write $F$ for the
common CDF and $f$ for its density, and we call this the
\emph{common-distribution case}. The two groups then differ only in
eligibility and size.

Bidders are risk neutral. A bidder with value $v_i$ who receives an
object and pays $p$ in total gets $v_i-p$. A bidder who receives no
object gets zero.

\subsection{Two selling orders}\label{sec:orders}

The seller runs two first-price sealed-bid auctions, one for each
object. She accepts bids from both groups in the \emph{open auction}
($O$) and from eligible bidders alone in the \emph{set-aside auction}
($C$). Bids are nonnegative, and each auction goes to its highest
bidder at the price she bid, with an exogenous lottery breaking ties
for the top bid (including the case in which every bid is zero). The
winner of the first auction takes her object and leaves before the
second auction opens.

We write $\CO$ for \emph{set-aside first} and $\OC$ for \emph{open first}.
Under set-aside first, the final
open auction has $m-1$ eligible and $n$ ineligible bidders.
Under open first, the final set-aside has $m-1$ eligible bidders
if the winner of the open auction is eligible and $m$ otherwise.

After the first auction, the auctioneer announces the winner's identity
and winning bid. The auctioneer keeps all losing bids private.
Consider a bidder, fix her rivals' bids and the tie-breaking draw, and
let $b$ be the highest rival bid. Any two bids of hers strictly below
$b$ give the same winner and winning price. The remaining rivals
therefore have the same information when they bid in the second
auction.
We leave open the case of public losing bids, where even a
bidder who loses could influence her rivals' later bids.\footnote{At the Yerseke mussel auction, bidders could see the buyer's name and the winning
price. Lower bids remained private \citep[Sec.~3]{KleijnenVanSchaik2011}. For
negotiated U.S.\ small-business set-asides, the award notice names the
winner and gives price information. Bidders may also learn their
rankings at a postaward debriefing. In choosing a contractor, the
agency may weigh quality as well as price (FAR 15.503(b)(1), 15.506(d),
and 15.101-1). Under FAR Part~14,
officials open all timely unclassified bids in public and make bid
abstracts available for inspection (14.402-1(a) and 14.403(b)).}

\subsection{Equilibrium concept}\label{sec:equilibrium-concept}

For each selling order, we study weak perfect Bayesian equilibria of the
game formed by the two first-price auctions. In the second auction, a
bidder observes the public announcement and remembers her own bid
in the first auction, if she submitted one. At
every feasible information history where she can bid, her continuation
strategy must maximize her expected utility given her beliefs and her
rivals' strategies. A deviation in the first auction may change her
bids in both auctions. Given a bidder's information, her beliefs agree
almost surely with the conditional distribution induced by the prior,
the strategies, and the tie-breaking lotteries.

We call such an equilibrium a \emph{regular equilibrium} if it satisfies
the following restrictions. Bidders in the same group use the same
\emph{pure strategy}, a measurable function that assigns a nonnegative
bid to each value and observed history at which the bidder can bid,
including after a deviation. Strategies depend on the first winner's
identity only through her group. At each public history, bids are continuous and
strictly increasing in value over the range of values that can reach
that history. When both groups bid, their inverse bid functions are
continuously differentiable on the interior of their common bid support.

When we state a result at a specified upper bound $x$ on eligible
values, we consider a regular equilibrium of the continuation game at
that bound. The remaining values in this game are independent. Eligible
values have distribution $F_\Eg$ truncated at $x$, and ineligible values
in a final open auction have distribution $F_\Ng$. Bayesian updating
gives these conditional distributions for almost every public announcement
in the two-auction game. In Appendix~\ref{app:equilibrium-foundations},
we specify the beliefs used in our equilibrium construction at histories
left unrestricted by Bayesian consistency.

\subsection{Objectives}\label{sec:objectives}

Let $X^{(1)}$ and $X^{(2)}$ be the highest and second-highest eligible
values, respectively, and let $Y$ be the highest ineligible value.
Write $x$, $z$, and $y$ for their respective realizations.
We call the bidders with values $X^{(1)}$, $X^{(2)}$, and $Y$ the
\emph{eligible leader}, the \emph{eligible runner-up}, and the
\emph{ineligible leader}, respectively. We assign these labels by value
before either auction, so the eligible runner-up keeps her label after
the eligible leader exits. A fundamental observation is an efficient allocation assigns one object to the eligible leader and the other object to the eligible runner-up or the ineligible leader, whichever has the higher value. 

We use $\sigma\in\{\CO,\OC,\dCO,\dOC,*\}$ to index the two selling
orders, their direct mechanisms (prefix $\mathrm{d}$), and the
constrained-efficient benchmark ($*$) defined in
\autoref{sec:direct-benchmark}. We fix a regular equilibrium for each
selling order and evaluate each direct mechanism at truthful reports.
For each $\sigma$, 
we write $G_{\Eg}^\sigma$ for the eligible group's \emph{gross value}, 
the expected sum of its winners' values, and $W^\sigma$ for total 
\emph{welfare}, the expected sum of all winners' values. Expectations are over
bidders' values and the lotteries used to break ties.

For each of the four mechanisms, let $p_i^\sigma$ denote bidder $i$'s
payment, equal to zero if she receives no object. The eligible group's \emph{utility}
is its gross value minus its expected total payments,
\[
U_{\Eg}^\sigma := G_{\Eg}^\sigma - \sum_{i\in\Eg}\E[p_i^\sigma].
\]
One order can yield higher total welfare and more gross value for eligible bidders
even when they earn higher expected utility under the other order.

\subsection{Direct benchmark}\label{sec:direct-benchmark}

We use two direct mechanisms as a benchmark. Each bidder submits
a single value report, which is used to allocate both objects.
Ties are resolved by a fixed priority order. The objects are
allocated one at a time, and the recipient of the first object
is excluded from the allocation of the second. The set-aside
goes to the remaining eligible bidder with the highest report,
and the open object goes to the remaining bidder with the
highest report. In \emph{direct set-aside first} ($\dCO$), the
set-aside is allocated before the open object. In \emph{direct
open first} ($\dOC$), the open object is allocated before the
set-aside.

A winner pays her \emph{critical price}, the infimum of the reports
with which she would receive an object when all other reports are fixed.\footnote{Consider
direct set-aside first at the second profile in \autoref{ex:running}.
The $0.9$ bidder faces eligible reports of $0.7$ and $0.1$ and a highest
ineligible report of $0.5$. If she reports $0.6$, the $0.7$ bidder takes
the set-aside and she wins the open object. She still wins it with a
report just above $0.5$ and receives nothing below $0.5$, so she pays
$0.5$.}
A bidder who receives no object pays zero.

A direct mechanism is \emph{dominant-strategy incentive compatible}
if truthful reporting is optimal regardless of others' reports,
and \emph{ex post individually rational} if every bidder's truthful
utility is nonnegative at every value profile. At a given value profile, 
an allocation is \emph{constrained efficient} if it maximizes the sum 
of the winners' values subject to the requirement that at least one of 
the two objects is assigned to an eligible bidder.

Let $W^*$ and $G_{\Eg}^*$ denote expected total welfare and
eligible-group gross value under the constrained-efficient allocation.
We write $U_{\Eg}^*$ for the eligible group's expected utility under
any Bayesian incentive-compatible implementation of that allocation
that gives each bidder zero interim utility at value zero. With this
normalization, the envelope formula determines each bidder's interim
utility from the allocation rule.

\begin{proposition}\label{prop:direct-benchmark}
Both direct mechanisms are dominant-strategy incentive compatible
and ex post individually rational. Direct set-aside first is
constrained efficient. Apart from ties, the two mechanisms select
different winners exactly when $X^{(1)}>Y>X^{(2)}$, and
\[
\begin{aligned}
W^{\dCO}-W^{\dOC}
&=\E[(Y-X^{(2)})\1\{X^{(1)}>Y>X^{(2)}\}]>0,\\
G_{\Eg}^{\dOC}-G_{\Eg}^{\dCO}
&=\E[X^{(2)}\1\{X^{(1)}>Y>X^{(2)}\}]>0.
\end{aligned}
\]
At almost every value profile, direct open first gives each
eligible bidder weakly higher utility than direct set-aside
first, and
\[
U_{\Eg}^{\dOC}>U_{\Eg}^{\dCO}=U_{\Eg}^*.
\]
\end{proposition}
We prove this result in \supplementref{supp:proof-direct}{Supplement~S.3}.

When $X^{(1)}>Y>X^{(2)}$, direct set-aside first gives the set-aside to the
eligible leader and the open object to the ineligible leader.
Direct open first gives the open object to the eligible leader
and the set-aside to the eligible runner-up. Thus, direct open
first replaces the ineligible leader with the eligible runner-up,
lowering total value by $Y-X^{(2)}$ and raising eligible-group gross
value by $X^{(2)}$.

In \autoref{ex:running}, the eligible leader's value is $0.9$ and
the ineligible leader's value is $0.5$. Direct set-aside first selects
the constrained-efficient winners at both profiles. The eligible leader
receives the set-aside, and the open object goes to the ineligible
leader when the eligible runner-up's value is $0.3$ and to the runner-up
when her value is $0.7$. Direct open first gives the eligible leader the
open object and the eligible runner-up the set-aside in both cases.
More generally, fix all other reports under direct open first. As long
as the runner-up's report ranks strictly second among eligible reports,
she cannot change whether she wins (\autoref{sec:static-info}).

At the second profile in \autoref{ex:running}, the same two eligible bidders win
under both direct mechanisms. The bidder with value $0.7$ pays $0.1$ under direct
open first and $0.5$ under direct set-aside first. More generally, fix an eligible
bidder at a value profile without ties, and hold her rivals' truthful
reports fixed. There are two cases. First, suppose her highest-valued
eligible rival has a higher value than the ineligible leader. Under
direct open first, she can report below her highest-valued eligible
rival and still win the set-aside by outbidding her other eligible
rivals. Her critical price is therefore the second-highest value among
her eligible rivals. Under direct set-aside first, she must also beat
the ineligible leader, so her critical price is the larger of that
value and the ineligible leader's value. Second, suppose the ineligible
leader has a higher value than all of her eligible rivals. Then her
critical price under either mechanism is the highest value among her
eligible rivals. In both cases her
critical price is weakly lower under direct open first, so she earns
weakly higher utility when she reports truthfully.

First-price bidding preserves the masking of the eligible runner-up's
value under open first. Under direct open first, the cutoff for the
ineligible leader to win the open object is the eligible leader's value.
First-price bidding can move this cutoff, even when both groups have the
same value distribution. The reason is that an eligible bidder who loses
the open auction can still win the set-aside. The chance of winning
the set-aside limits what she is willing to pay in the open auction. Under set-aside first, the runner-up can win the open object. From the winning
set-aside bid, the remaining bidders learn an upper bound on eligible values,
while ineligible values retain their original distribution. The
resulting bidding asymmetry can cause the lower-valued of the eligible
runner-up and the ineligible leader to win the open object.
In \autoref{sec:static-info}, we measure each order's welfare loss
relative to constrained efficiency. Under open first, the welfare loss has two
components. The
information loss comes from masking. The implementation loss arises
because the equilibrium cutoff can differ from the best cutoff based on
the two leaders' values. Under set-aside first, it has a single
component, the strategic
distortion from bidding in the final open auction.

\section{Equilibrium Foundations}\label{sec:equilibrium-foundations}

In a regular equilibrium, first-auction bids increase strictly with
value within each group. The winner's identity and winning bid
therefore reveal her value almost surely. What the remaining bidders
learn depends on which object is sold first.

If the set-aside comes first, the winner's value is an upper bound on
the values of the other eligible bidders. The ineligible bidders' values retain their
original distribution, so the final open auction is asymmetric even
when the two groups initially draw from the same distribution. If the
open auction comes first, the announcement determines a common upper
bound (possibly one) on the values of the remaining eligible bidders. Conditional on
the announcement, those values are independent draws from $F_{\Eg}$
truncated at that bound, so the final set-aside is symmetric.

\begin{theorem}[Existence and on-path uniqueness]
\label{thm:global-existence}
\begin{enumerate}
\item[(i)] Under each selling order, the game formed by the two first-price
auctions admits a regular equilibrium.
\item[(ii)] Suppose $F_\Eg=F_\Ng=F$ and there exist constants
$0<\underline e\le\overline e<\infty$ such that
$\underline e\le vf(v)/F(v)\le\overline e$ for all sufficiently
small $v>0$. Then any two regular equilibria under the same
selling order induce the same allocations, payments, and
disclosed histories almost surely for the same realizations
of values and tie-breaking lotteries.
\end{enumerate}
\end{theorem}

Part~(i) allows the two groups to have different value distributions.
\citet{MaskinRiley2003} and \citet{Lebrun2006} give uniqueness results for a
single asymmetric first-price auction. Part~(ii) establishes uniqueness of
on-path outcomes under each selling order when the groups share a common
distribution $F$ whose elasticity stays between two positive constants for
all sufficiently small $v>0$.
For example, $F(v)=v^\alpha$ has elasticity $vf(v)/F(v)=\alpha$ at
every positive value. Our welfare, gross-value, and utility comparisons
hold in every regular equilibrium under their respective hypotheses.

We prove existence by working backward. Under open first, we solve the symmetric final set-aside to find an eligible
bidder's expected payoff if she loses the open auction. Under set-aside first, we construct an equilibrium
of the final open auction for each value $x$ that the set-aside winner
might reveal. Consider an eligible bidder whose own value is also $x$.
Her willingness to pay for the set-aside equals $x$ minus her expected
payoff in that continuation.
We choose the continuation equilibria so that they vary continuously
with $x$ and this willingness to pay is nondecreasing in $x$. This gives
a strictly increasing equilibrium bid in the initial set-aside.
We prove both parts in Supplement~\ifincludesupplement\ref{supp:foundations}\else S.4\fi.

With $k\ge2$ bidders drawing values independently from $F$, the
symmetric first-price equilibrium bid is
\[
\beta_k^F(v)
=v-\int_0^v\!\left(\frac{F(t)}{F(v)}\right)^{k-1}\,dt
\quad(v>0),\qquad \beta_k^F(0)=0.
\]
Write $\beta_k^g=\beta_k^{F_g}$ for $g\in\{\Eg,\Ng\}$.
In the final set-aside, each of the $k$ remaining bidders bids
$\beta_k^{\Eg}(v)$ for values up to the inferred bound
(\autoref{oo:lem:reserve}) because truncation at any upper bound $x$
leaves $F_{\Eg}(t)/F_{\Eg}(v)$ unchanged for $0<v\le x$ and $0\le t\le v$.

In \autoref{ex:running}, three eligible and four ineligible bidders
have independent uniform values on $[0,1]$. Under open first, the
remaining eligible bidders' values are uniform up to the inferred
bound. If an eligible bidder wins, two bidders remain for the set-aside
and each bids $v/2$. Otherwise all three remain and each bids $2v/3$.

\begin{figure}[tb]
\centering
\definecolor{bidEligible}{RGB}{36,76,123}
\definecolor{bidIneligible}{RGB}{191,83,55}
\begin{tikzpicture}[>=Latex,font=\small,x=3.6cm,y=2.2cm]
\begin{scope}[xshift=0.0cm]
\draw[->] (0,0)--(1.08,0) node[right] {$v$};
\draw[->] (0,0)--(0,1.08) node[above] {$b$};
\draw (0,0)--(0,-0.025) node[below] {$ 0 $};
\draw (0.5,0)--(0.5,-0.025) node[below] {$ 0.5 $};
\draw (0,0.5)--(-0.025,0.5) node[left] {$ 0.5 $};
\draw (1,0)--(1,-0.025) node[below] {$ 1 $};
\draw (0,1)--(-0.025,1) node[left] {$ 1 $};
\draw[black!70,thick,densely dotted] (0,0)--(1,{2/3});
\draw[bidEligible,thick] plot coordinates {(0.0000000,0.0000000) (0.0055556,0.0037037) (0.0111111,0.0074074) (0.0166667,0.0111111) (0.0222222,0.0148148) (0.0277778,0.0185185) (0.0333333,0.0222222) (0.0388889,0.0259259) (0.0444444,0.0296296) (0.0500000,0.0333333) (0.0555556,0.0370370) (0.0611111,0.0407407) (0.0666667,0.0444444) (0.0722222,0.0481481) (0.0777778,0.0518517) (0.0833333,0.0555554) (0.0888889,0.0592590) (0.0944444,0.0629626) (0.1000000,0.0666662) (0.1055556,0.0703697) (0.1111111,0.0740733) (0.1166667,0.0777767) (0.1222222,0.0814802) (0.1277778,0.0851835) (0.1333333,0.0888868) (0.1388889,0.0925901) (0.1444444,0.0962933) (0.1500000,0.0999963) (0.1555556,0.1036993) (0.1611111,0.1074022) (0.1666667,0.1111049) (0.1722222,0.1148075) (0.1777778,0.1185099) (0.1833333,0.1222122) (0.1888889,0.1259143) (0.1944444,0.1296162) (0.2000000,0.1333178) (0.2055556,0.1370193) (0.2111111,0.1407204) (0.2166667,0.1444213) (0.2222222,0.1481219) (0.2277778,0.1518222) (0.2333333,0.1555221) (0.2388889,0.1592216) (0.2444444,0.1629207) (0.2500000,0.1666194) (0.2555556,0.1703176) (0.2611111,0.1740153) (0.2666667,0.1777125) (0.2722222,0.1814091) (0.2777778,0.1851051) (0.2833333,0.1888005) (0.2888889,0.1924952) (0.2944444,0.1961892) (0.3000000,0.1998824) (0.3055556,0.2035748) (0.3111111,0.2072664) (0.3166667,0.2109570) (0.3222222,0.2146467) (0.3277778,0.2183354) (0.3333333,0.2220231) (0.3388889,0.2257096) (0.3444444,0.2293950) (0.3500000,0.2330791) (0.3555556,0.2367620) (0.3611111,0.2404436) (0.3666667,0.2441237) (0.3722222,0.2478024) (0.3777778,0.2514795) (0.3833333,0.2551550) (0.3888889,0.2588288) (0.3944444,0.2625009) (0.4000000,0.2661711) (0.4055556,0.2698394) (0.4111111,0.2735057) (0.4166667,0.2771700) (0.4222222,0.2808321) (0.4277778,0.2844919) (0.4333333,0.2881494) (0.4388889,0.2918045) (0.4444444,0.2954570) (0.4500000,0.2991070) (0.4555556,0.3027542) (0.4611111,0.3063985) (0.4666667,0.3100400) (0.4722222,0.3136784) (0.4777778,0.3173137) (0.4833333,0.3209457) (0.4888889,0.3245743) (0.4944444,0.3281994) (0.5000000,0.3318210) (0.5055556,0.3354388) (0.5111111,0.3390527) (0.5166667,0.3426626) (0.5222222,0.3462685) (0.5277778,0.3498700) (0.5333333,0.3534672) (0.5388889,0.3570599) (0.5444444,0.3606478) (0.5500000,0.3642310) (0.5555556,0.3678092) (0.5611111,0.3713822) (0.5666667,0.3749500) (0.5722222,0.3785123) (0.5777778,0.3820691) (0.5833333,0.3856201) (0.5888889,0.3891651) (0.5944444,0.3927041) (0.6000000,0.3962367) (0.6055556,0.3997629) (0.6111111,0.4032825) (0.6166667,0.4067953) (0.6222222,0.4103011) (0.6277778,0.4137996) (0.6333333,0.4172908) (0.6388889,0.4207744) (0.6444444,0.4242502) (0.6500000,0.4277180) (0.6555556,0.4311776) (0.6611111,0.4346288) (0.6666667,0.4380713) (0.6722222,0.4415050) (0.6777778,0.4449296) (0.6833333,0.4483449) (0.6888889,0.4517507) (0.6944444,0.4551467) (0.7000000,0.4585328) (0.7055556,0.4619085) (0.7111111,0.4652738) (0.7166667,0.4686283) (0.7222222,0.4719719) (0.7277778,0.4753041) (0.7333333,0.4786249) (0.7388889,0.4819339) (0.7444444,0.4852308) (0.7500000,0.4885154) (0.7555556,0.4917874) (0.7611111,0.4950465) (0.7666667,0.4982925) (0.7722222,0.5015249) (0.7777778,0.5047437) (0.7833333,0.5079483) (0.7888889,0.5111386) (0.7944444,0.5143143) (0.8000000,0.5174749) (0.8055556,0.5206203) (0.8111111,0.5237500) (0.8166667,0.5268639) (0.8222222,0.5299614) (0.8277778,0.5330423) (0.8333333,0.5361063) (0.8388889,0.5391530) (0.8444444,0.5421820) (0.8500000,0.5451931) (0.8555556,0.5481858) (0.8611111,0.5511598) (0.8666667,0.5541148) (0.8722222,0.5570503) (0.8777778,0.5599659) (0.8833333,0.5628614) (0.8888889,0.5657363) (0.8944444,0.5685901) (0.9000000,0.5714227) (0.9055556,0.5742334) (0.9111111,0.5770219) (0.9166667,0.5797879) (0.9222222,0.5825308) (0.9255620,0.5841685) (0.9277778,0.5852503) (0.9333333,0.5879460) (0.9388889,0.5906173) (0.9444444,0.5932640) (0.9445898,0.5933329) (0.9500000,0.5958854) (0.9555556,0.5984813) (0.9587537,0.5999639) (0.9611111,0.6010513) (0.9666667,0.6035957) (0.9692971,0.6047917) (0.9722222,0.6061150) (0.9771454,0.6083270) (0.9777778,0.6086097) (0.9829875,0.6109270) (0.9833333,0.6110801) (0.9873362,0.6128453) (0.9888889,0.6135267) (0.9905733,0.6142639) (0.9929830,0.6153147) (0.9944444,0.6159499) (0.9947767,0.6160940) (0.9961118,0.6166726) (0.9971057,0.6171024) (0.9978456,0.6174219) (0.9983963,0.6176595) (0.9988062,0.6178362) (0.9991114,0.6179676) (0.9993385,0.6180654) (0.9995076,0.6181382) (0.9996335,0.6181923) (0.9997272,0.6182326) (0.9997969,0.6182626) (0.9998488,0.6182850) (0.9998875,0.6183016) (0.9999162,0.6183139) (0.9999376,0.6183232) (0.9999536,0.6183300) (0.9999654,0.6183351) (0.9999743,0.6183389) (0.9999809,0.6183417) (0.9999857,0.6183438) (0.9999894,0.6183454) (0.9999921,0.6183466) (0.9999941,0.6183474) (0.9999956,0.6183481) (0.9999967,0.6183486) (0.9999976,0.6183489) (0.9999982,0.6183492) (0.9999987,0.6183494) (0.9999990,0.6183495) (1.0000000,0.6183500)};
\node[anchor=north,font=\small\bfseries] at (0.52,-0.23) {(a) Initial set-aside};
\end{scope}
\begin{scope}[xshift=4.9cm]
\draw[->] (0,0)--(1.08,0) node[right] {$v$};
\draw[->] (0,0)--(0,1.08) node[above] {$b$};
\draw (0,0)--(0,-0.025) node[below] {$ 0 $};
\draw (0.5,0)--(0.5,-0.025) node[below] {$ 0.5 $};
\draw (0,0.5)--(-0.025,0.5) node[left] {$ 0.5 $};
\draw (1,0)--(1,-0.025) node[below] {$ 1 $};
\draw (0,1)--(-0.025,1) node[left] {$ 1 $};
\draw[bidEligible,thick] plot coordinates {(0.0000000,0.0000000) (0.0055556,0.0029101) (0.0111111,0.0058201) (0.0166667,0.0087302) (0.0222222,0.0116402) (0.0277778,0.0145503) (0.0333333,0.0174603) (0.0388889,0.0203704) (0.0444444,0.0232804) (0.0500000,0.0261905) (0.0555556,0.0291005) (0.0611111,0.0320106) (0.0666667,0.0349206) (0.0722222,0.0378307) (0.0777778,0.0407407) (0.0833333,0.0436508) (0.0888889,0.0465608) (0.0944444,0.0494709) (0.1000000,0.0523810) (0.1055556,0.0552910) (0.1111111,0.0582011) (0.1166667,0.0611111) (0.1222222,0.0640212) (0.1277778,0.0669312) (0.1333333,0.0698413) (0.1388889,0.0727513) (0.1444444,0.0756614) (0.1500000,0.0785714) (0.1555556,0.0814815) (0.1611111,0.0843915) (0.1666667,0.0873016) (0.1722222,0.0902116) (0.1777778,0.0931217) (0.1833333,0.0960317) (0.1888889,0.0989418) (0.1944444,0.1018519) (0.2000000,0.1047619) (0.2055556,0.1076720) (0.2111111,0.1105820) (0.2166667,0.1134921) (0.2222222,0.1164021) (0.2277778,0.1193122) (0.2333333,0.1222222) (0.2388889,0.1251323) (0.2444444,0.1280423) (0.2500000,0.1309524) (0.2555556,0.1338624) (0.2611111,0.1367725) (0.2666667,0.1396825) (0.2722222,0.1425926) (0.2777778,0.1455026) (0.2833333,0.1484127) (0.2888889,0.1513228) (0.2944444,0.1542328) (0.3000000,0.1571429) (0.3055556,0.1600529) (0.3111111,0.1629630) (0.3166667,0.1658730) (0.3222222,0.1687831) (0.3277778,0.1716931) (0.3333333,0.1746032) (0.3388889,0.1775132) (0.3444444,0.1804233) (0.3500000,0.1833334) (0.3555556,0.1862434) (0.3611111,0.1891535) (0.3666667,0.1920635) (0.3722222,0.1949736) (0.3777778,0.1978837) (0.3833333,0.2007937) (0.3888889,0.2037038) (0.3944444,0.2066139) (0.4000000,0.2095239) (0.4055556,0.2124340) (0.4111111,0.2153441) (0.4166667,0.2182542) (0.4222222,0.2211643) (0.4277778,0.2240744) (0.4333333,0.2269845) (0.4388889,0.2298946) (0.4444444,0.2328048) (0.4500000,0.2357149) (0.4555556,0.2386251) (0.4611111,0.2415352) (0.4666667,0.2444454) (0.4722222,0.2473556) (0.4777778,0.2502659) (0.4833333,0.2531761) (0.4888889,0.2560864) (0.4944444,0.2589968) (0.5000000,0.2619071) (0.5055556,0.2648176) (0.5111111,0.2677280) (0.5166667,0.2706385) (0.5222222,0.2735491) (0.5277778,0.2764598) (0.5333333,0.2793705) (0.5388889,0.2822814) (0.5444444,0.2851923) (0.5500000,0.2881033) (0.5555556,0.2910145) (0.5611111,0.2939258) (0.5666667,0.2968373) (0.5722222,0.2997489) (0.5777778,0.3026607) (0.5833333,0.3055728) (0.5888889,0.3084851) (0.5944444,0.3113976) (0.6000000,0.3143105) (0.6055556,0.3172236) (0.6111111,0.3201371) (0.6166667,0.3230511) (0.6222222,0.3259654) (0.6277778,0.3288803) (0.6333333,0.3317956) (0.6388889,0.3347116) (0.6444444,0.3376282) (0.6500000,0.3405455) (0.6555556,0.3434635) (0.6611111,0.3463825) (0.6666667,0.3493023) (0.6722222,0.3522232) (0.6777778,0.3551452) (0.6833333,0.3580684) (0.6888889,0.3609930) (0.6944444,0.3639191) (0.7000000,0.3668467) (0.7055556,0.3697761) (0.7111111,0.3727075) (0.7166667,0.3756409) (0.7222222,0.3785766) (0.7277778,0.3815147) (0.7333333,0.3844556) (0.7388889,0.3873995) (0.7444444,0.3903465) (0.7500000,0.3932971) (0.7555556,0.3962515) (0.7611111,0.3992100) (0.7666667,0.4021730) (0.7722222,0.4051410) (0.7777778,0.4081143) (0.7833333,0.4110933) (0.7888889,0.4140788) (0.7944444,0.4170711) (0.8000000,0.4200708) (0.8055556,0.4230787) (0.8111111,0.4260955) (0.8166667,0.4291219) (0.8222222,0.4321588) (0.8277778,0.4352071) (0.8333333,0.4382680) (0.8388889,0.4413424) (0.8444444,0.4444317) (0.8500000,0.4475372) (0.8555556,0.4506604) (0.8611111,0.4538031) (0.8666667,0.4569671) (0.8722222,0.4601545) (0.8777778,0.4633677) (0.8833333,0.4666092) (0.8888889,0.4698821) (0.8944444,0.4731897) (0.9000000,0.4765359) (0.9055556,0.4799251) (0.9111111,0.4833623) (0.9166667,0.4868536) (0.9222222,0.4904059) (0.9255620,0.4925741) (0.9277778,0.4940274) (0.9333333,0.4977282) (0.9388889,0.5015203) (0.9444444,0.5054187) (0.9445898,0.5055223) (0.9500000,0.5094424) (0.9555556,0.5136156) (0.9587537,0.5160981) (0.9611111,0.5179709) (0.9666667,0.5225527) (0.9692971,0.5248185) (0.9722222,0.5274254) (0.9771454,0.5320647) (0.9777778,0.5326879) (0.9829875,0.5381237) (0.9833333,0.5385070) (0.9873362,0.5432156) (0.9888889,0.5452088) (0.9905733,0.5475126) (0.9929830,0.5511513) (0.9944444,0.5536364) (0.9947767,0.5542411) (0.9961118,0.5568711) (0.9971057,0.5591141) (0.9978456,0.5610303) (0.9983963,0.5626696) (0.9988062,0.5640737) (0.9991114,0.5652775) (0.9993385,0.5663106) (0.9995076,0.5671979) (0.9996335,0.5679603) (0.9997272,0.5686158) (0.9997969,0.5691797) (0.9998488,0.5696650) (0.9998875,0.5700828) (0.9999162,0.5704426) (0.9999376,0.5707525) (0.9999536,0.5710195) (0.9999654,0.5712496) (0.9999743,0.5714479) (0.9999809,0.5716188) (0.9999857,0.5717662) (0.9999894,0.5718932) (0.9999921,0.5720028) (0.9999941,0.5720972) (0.9999956,0.5721787) (0.9999967,0.5722490) (0.9999976,0.5723096) (0.9999982,0.5723619) (0.9999987,0.5724070) (0.9999990,0.5724459) (1.0000000,0.5726902)};
\draw[bidIneligible,thick,dashed] plot coordinates {(0.0000000,0.0000000) (0.0055556,0.0047619) (0.0111111,0.0095238) (0.0166667,0.0142857) (0.0222222,0.0190476) (0.0277778,0.0238095) (0.0333333,0.0285714) (0.0388889,0.0333333) (0.0444444,0.0380952) (0.0500000,0.0428571) (0.0555556,0.0476190) (0.0611111,0.0523810) (0.0666667,0.0571429) (0.0722222,0.0619048) (0.0777778,0.0666667) (0.0833333,0.0714286) (0.0888889,0.0761905) (0.0944444,0.0809524) (0.1000000,0.0857143) (0.1055556,0.0904762) (0.1111111,0.0952381) (0.1166667,0.1000000) (0.1222222,0.1047619) (0.1277778,0.1095238) (0.1333333,0.1142857) (0.1388889,0.1190476) (0.1444444,0.1238095) (0.1500000,0.1285714) (0.1555556,0.1333333) (0.1611111,0.1380952) (0.1666667,0.1428571) (0.1722222,0.1476190) (0.1777778,0.1523810) (0.1833333,0.1571429) (0.1888889,0.1619048) (0.1944444,0.1666667) (0.2000000,0.1714286) (0.2055556,0.1761905) (0.2111111,0.1809524) (0.2166667,0.1857143) (0.2222222,0.1904762) (0.2277778,0.1952381) (0.2333333,0.2000000) (0.2388889,0.2047619) (0.2444444,0.2095237) (0.2500000,0.2142856) (0.2555556,0.2190475) (0.2611111,0.2238094) (0.2666667,0.2285712) (0.2722222,0.2333331) (0.2777778,0.2380949) (0.2833333,0.2428567) (0.2888889,0.2476185) (0.2944444,0.2523803) (0.3000000,0.2571420) (0.3055556,0.2619037) (0.3111111,0.2666653) (0.3166667,0.2714268) (0.3222222,0.2761883) (0.3277778,0.2809497) (0.3333333,0.2857110) (0.3388889,0.2904721) (0.3444444,0.2952330) (0.3500000,0.2999938) (0.3555556,0.3047543) (0.3611111,0.3095145) (0.3666667,0.3142744) (0.3722222,0.3190339) (0.3777778,0.3237929) (0.3833333,0.3285514) (0.3888889,0.3333092) (0.3944444,0.3380663) (0.4000000,0.3428225) (0.4055556,0.3475778) (0.4111111,0.3523318) (0.4166667,0.3570845) (0.4222222,0.3618356) (0.4277778,0.3665848) (0.4333333,0.3713320) (0.4388889,0.3760768) (0.4444444,0.3808189) (0.4500000,0.3855578) (0.4555556,0.3902932) (0.4611111,0.3950244) (0.4666667,0.3997511) (0.4722222,0.4044724) (0.4777778,0.4091879) (0.4833333,0.4138966) (0.4888889,0.4185977) (0.4944444,0.4232904) (0.5000000,0.4279735) (0.5055556,0.4326459) (0.5111111,0.4373064) (0.5166667,0.4419536) (0.5222222,0.4465860) (0.5277778,0.4512020) (0.5333333,0.4558000) (0.5388889,0.4603779) (0.5444444,0.4649340) (0.5500000,0.4694660) (0.5555556,0.4739717) (0.5611111,0.4784488) (0.5666667,0.4828948) (0.5722222,0.4873072) (0.5777778,0.4916834) (0.5833333,0.4960206) (0.5888889,0.5003162) (0.5944444,0.5045673) (0.6000000,0.5087712) (0.6055556,0.5129251) (0.6111111,0.5170263) (0.6166667,0.5210722) (0.6222222,0.5250602) (0.6277778,0.5289880) (0.6333333,0.5328531) (0.6388889,0.5366536) (0.6444444,0.5403873) (0.6500000,0.5440527) (0.6555556,0.5476479) (0.6611111,0.5511718) (0.6666667,0.5546231) (0.6722222,0.5580009) (0.6777778,0.5613044) (0.6833333,0.5645330) (0.6888889,0.5676863) (0.6944444,0.5707642) (0.7000000,0.5737740) (0.7055556,0.5767976) (0.7111111,0.5798566) (0.7166667,0.5829497) (0.7222222,0.5860756) (0.7277778,0.5892330) (0.7333333,0.5924207) (0.7388889,0.5956377) (0.7444444,0.5988828) (0.7500000,0.6021551) (0.7555556,0.6054534) (0.7611111,0.6087769) (0.7666667,0.6121247) (0.7722222,0.6154958) (0.7777778,0.6188896) (0.7833333,0.6223051) (0.7888889,0.6257416) (0.7944444,0.6291984) (0.8000000,0.6326748) (0.8055556,0.6361701) (0.8111111,0.6396836) (0.8166667,0.6432148) (0.8222222,0.6467631) (0.8277778,0.6503278) (0.8333333,0.6539085) (0.8388889,0.6575047) (0.8444444,0.6611157) (0.8500000,0.6647412) (0.8555556,0.6683806) (0.8611111,0.6720335) (0.8666667,0.6756996) (0.8722222,0.6793783) (0.8777778,0.6830693) (0.8833333,0.6867722) (0.8888889,0.6904866) (0.8944444,0.6942121) (0.9000000,0.6979485) (0.9055556,0.7016954) (0.9111111,0.7054525) (0.9166667,0.7092194) (0.9222222,0.7129959) (0.9255620,0.7152707) (0.9277778,0.7167817) (0.9333333,0.7205765) (0.9388889,0.7243801) (0.9444444,0.7281921) (0.9445898,0.7282920) (0.9500000,0.7320124) (0.9555556,0.7358407) (0.9587537,0.7380481) (0.9611111,0.7396768) (0.9666667,0.7435205) (0.9692971,0.7453429) (0.9722222,0.7473715) (0.9771454,0.7507900) (0.9777778,0.7512296) (0.9829875,0.7548538) (0.9833333,0.7550946) (0.9873362,0.7578836) (0.9888889,0.7589664) (0.9905733,0.7601416) (0.9929830,0.7618239) (0.9944444,0.7628448) (0.9947767,0.7630769) (0.9961118,0.7640100) (0.9971057,0.7647049) (0.9978456,0.7652222) (0.9983963,0.7656074) (0.9988062,0.7658942) (0.9991114,0.7661077) (0.9993385,0.7662666) (0.9995076,0.7663849) (0.9996335,0.7664730) (0.9997272,0.7665386) (0.9997969,0.7665874) (0.9998488,0.7666237) (0.9998875,0.7666507) (0.9999162,0.7666709) (0.9999376,0.7666858) (0.9999536,0.7666970) (0.9999654,0.7667053) (0.9999743,0.7667115) (0.9999809,0.7667161) (0.9999857,0.7667195) (0.9999894,0.7667221) (0.9999921,0.7667240) (0.9999941,0.7667254) (0.9999956,0.7667264) (0.9999967,0.7667272) (0.9999976,0.7667278) (0.9999982,0.7667282) (0.9999987,0.7667285) (0.9999990,0.7667288) (1.0000000,0.7667295)};
\node[anchor=north,font=\small\bfseries] at (0.52,-0.23) {(b) Initial open};
\end{scope}
\begin{scope}[xshift=9.8cm]
\draw[->] (0,0)--(1.08,0) node[right] {$v$};
\draw[->] (0,0)--(0,1.08) node[above] {$b$};
\draw (0,0)--(0,-0.025) node[below] {$ 0 $};
\draw (0.5,0)--(0.5,-0.025) node[below] {$ 0.5 $};
\draw (0,0.5)--(-0.025,0.5) node[left] {$ 0.5 $};
\draw (1,0)--(1,-0.025) node[below] {$ 1 $};
\draw (0,1)--(-0.025,1) node[left] {$ 1 $};
\draw[bidEligible,thick] plot coordinates {(0.0000000,0.0000000) (0.0050000,0.0041667) (0.0100000,0.0083333) (0.0150000,0.0125000) (0.0200000,0.0166667) (0.0250000,0.0208333) (0.0300000,0.0250000) (0.0350000,0.0291667) (0.0400000,0.0333333) (0.0450000,0.0375000) (0.0500000,0.0416667) (0.0550000,0.0458333) (0.0600000,0.0500000) (0.0650000,0.0541667) (0.0700000,0.0583333) (0.0750000,0.0625000) (0.0800000,0.0666667) (0.0850000,0.0708333) (0.0900000,0.0750000) (0.0950000,0.0791667) (0.1000000,0.0833333) (0.1050000,0.0875000) (0.1100000,0.0916667) (0.1150000,0.0958333) (0.1200000,0.1000000) (0.1250000,0.1041667) (0.1300000,0.1083333) (0.1350000,0.1125000) (0.1400000,0.1166667) (0.1450000,0.1208333) (0.1500000,0.1250000) (0.1550000,0.1291667) (0.1600000,0.1333333) (0.1650000,0.1375000) (0.1700000,0.1416667) (0.1750000,0.1458333) (0.1800000,0.1500000) (0.1850000,0.1541667) (0.1900000,0.1583333) (0.1950000,0.1625000) (0.2000000,0.1666667) (0.2050000,0.1708333) (0.2100000,0.1750000) (0.2150000,0.1791667) (0.2200000,0.1833333) (0.2250000,0.1875000) (0.2300000,0.1916667) (0.2350000,0.1958333) (0.2400000,0.2000000) (0.2450000,0.2041667) (0.2500000,0.2083333) (0.2550000,0.2125000) (0.2600000,0.2166667) (0.2650000,0.2208333) (0.2700000,0.2250000) (0.2750000,0.2291667) (0.2800000,0.2333333) (0.2850000,0.2375000) (0.2900000,0.2416667) (0.2950000,0.2458333) (0.3000000,0.2500000) (0.3050000,0.2541667) (0.3100000,0.2583333) (0.3150000,0.2625000) (0.3200000,0.2666667) (0.3250000,0.2708333) (0.3300000,0.2750000) (0.3350000,0.2791667) (0.3400000,0.2833333) (0.3450000,0.2875000) (0.3500000,0.2916667) (0.3550000,0.2958333) (0.3600000,0.3000000) (0.3650000,0.3041667) (0.3700000,0.3083333) (0.3750000,0.3125000) (0.3800000,0.3166667) (0.3850000,0.3208333) (0.3900000,0.3250000) (0.3950000,0.3291667) (0.4000000,0.3333333) (0.4050000,0.3375000) (0.4100000,0.3416667) (0.4150000,0.3458333) (0.4200000,0.3500000) (0.4250000,0.3541667) (0.4300000,0.3583333) (0.4350000,0.3625000) (0.4400000,0.3666667) (0.4450000,0.3708333) (0.4500000,0.3750000) (0.4550000,0.3791667) (0.4600000,0.3833333) (0.4650000,0.3875000) (0.4700000,0.3916667) (0.4750000,0.3958333) (0.4800000,0.4000000) (0.4850000,0.4041667) (0.4900000,0.4083333) (0.4950000,0.4125000) (0.5000000,0.4166667) (0.5050000,0.4208333) (0.5100000,0.4250000) (0.5150000,0.4291667) (0.5200000,0.4333333) (0.5250000,0.4375000) (0.5300000,0.4416667) (0.5350000,0.4458333) (0.5400000,0.4500000) (0.5450000,0.4541667) (0.5500000,0.4583333) (0.5550000,0.4625000) (0.5600000,0.4666667) (0.5650000,0.4708333) (0.5700000,0.4750000) (0.5750000,0.4791667) (0.5800000,0.4833333) (0.5850000,0.4875000) (0.5900000,0.4916667) (0.5950000,0.4958334) (0.6000000,0.5000000) (0.6050000,0.5041667) (0.6100000,0.5083334) (0.6150000,0.5125001) (0.6200000,0.5166667) (0.6250000,0.5208334) (0.6300000,0.5250001) (0.6350000,0.5291668) (0.6400000,0.5333336) (0.6450000,0.5375003) (0.6500000,0.5416670) (0.6550000,0.5458338) (0.6600000,0.5500006) (0.6650000,0.5541674) (0.6700000,0.5583342) (0.6750000,0.5625011) (0.6800000,0.5666681) (0.6850000,0.5708351) (0.6900000,0.5750022) (0.6950000,0.5791695) (0.7000000,0.5833368) (0.7050000,0.5875044) (0.7100000,0.5916721) (0.7150000,0.5958401) (0.7200000,0.6000084) (0.7250000,0.6041770) (0.7300000,0.6083462) (0.7350000,0.6125158) (0.7400000,0.6166862) (0.7450000,0.6208574) (0.7500000,0.6250297) (0.7550000,0.6292031) (0.7600000,0.6333781) (0.7650000,0.6375549) (0.7700000,0.6417339) (0.7750000,0.6459155) (0.7800000,0.6501004) (0.7850000,0.6542892) (0.7900000,0.6584827) (0.7950000,0.6626819) (0.8000000,0.6668880) (0.8050000,0.6711025) (0.8100000,0.6753270) (0.8150000,0.6795637) (0.8200000,0.6838152) (0.8250000,0.6880846) (0.8300000,0.6923757) (0.8330058,0.6949678) (0.8350000,0.6966935) (0.8400000,0.7010438) (0.8450000,0.7054341) (0.8500000,0.7098741) (0.8501308,0.7099910) (0.8550000,0.7143760) (0.8600000,0.7189564) (0.8628784,0.7216370) (0.8650000,0.7236373) (0.8700000,0.7284497) (0.8723674,0.7307864) (0.8750000,0.7334390) (0.8794308,0.7380639) (0.8800000,0.7386757) (0.8846887,0.7439168) (0.8850000,0.7442799) (0.8886026,0.7486695) (0.8900000,0.7504883) (0.8915160,0.7525611) (0.8936847,0.7557706) (0.8950000,0.7579171) (0.8952990,0.7584338) (0.8965007,0.7606555) (0.8973952,0.7625173) (0.8980610,0.7640838) (0.8985567,0.7654062) (0.8989256,0.7665258) (0.8992002,0.7674762) (0.8994047,0.7682847) (0.8995569,0.7689739) (0.8996701,0.7695622) (0.8997544,0.7700652) (0.8998172,0.7704957) (0.8998639,0.7708647) (0.8998987,0.7711812) (0.8999246,0.7714528) (0.8999439,0.7716862) (0.8999582,0.7718868) (0.8999689,0.7720593) (0.8999769,0.7722077) (0.8999828,0.7723354) (0.8999872,0.7724453) (0.8999905,0.7725400) (0.8999929,0.7726216) (0.8999947,0.7726919) (0.8999961,0.7727525) (0.8999971,0.7728047) (0.8999978,0.7728497) (0.8999984,0.7728885) (0.8999988,0.7729219) (0.8999991,0.7729508) (0.9000000,0.7731318)};
\draw[bidIneligible,thick,dashed] plot coordinates {(0.0000000,0.0000000) (0.0055556,0.0046296) (0.0111111,0.0092593) (0.0166667,0.0138889) (0.0222222,0.0185185) (0.0277778,0.0231481) (0.0333333,0.0277778) (0.0388889,0.0324074) (0.0444444,0.0370370) (0.0500000,0.0416667) (0.0555556,0.0462963) (0.0611111,0.0509259) (0.0666667,0.0555556) (0.0722222,0.0601852) (0.0777778,0.0648148) (0.0833333,0.0694444) (0.0888889,0.0740741) (0.0944444,0.0787037) (0.1000000,0.0833333) (0.1055556,0.0879630) (0.1111111,0.0925926) (0.1166667,0.0972222) (0.1222222,0.1018519) (0.1277778,0.1064815) (0.1333333,0.1111111) (0.1388889,0.1157407) (0.1444444,0.1203704) (0.1500000,0.1250000) (0.1555556,0.1296296) (0.1611111,0.1342593) (0.1666667,0.1388889) (0.1722222,0.1435185) (0.1777778,0.1481481) (0.1833333,0.1527778) (0.1888889,0.1574074) (0.1944444,0.1620370) (0.2000000,0.1666667) (0.2055556,0.1712963) (0.2111111,0.1759259) (0.2166667,0.1805556) (0.2222222,0.1851852) (0.2277778,0.1898148) (0.2333333,0.1944444) (0.2388889,0.1990741) (0.2444444,0.2037037) (0.2500000,0.2083333) (0.2555556,0.2129630) (0.2611111,0.2175926) (0.2666667,0.2222222) (0.2722222,0.2268519) (0.2777778,0.2314815) (0.2833333,0.2361111) (0.2888889,0.2407407) (0.2944444,0.2453704) (0.3000000,0.2500000) (0.3055556,0.2546296) (0.3111111,0.2592593) (0.3166667,0.2638889) (0.3222222,0.2685185) (0.3277778,0.2731481) (0.3333333,0.2777778) (0.3388889,0.2824074) (0.3444444,0.2870370) (0.3500000,0.2916667) (0.3555556,0.2962963) (0.3611111,0.3009259) (0.3666667,0.3055556) (0.3722222,0.3101852) (0.3777778,0.3148148) (0.3833333,0.3194444) (0.3888889,0.3240741) (0.3944444,0.3287037) (0.4000000,0.3333333) (0.4055556,0.3379630) (0.4111111,0.3425926) (0.4166667,0.3472222) (0.4222222,0.3518519) (0.4277778,0.3564815) (0.4333333,0.3611111) (0.4388889,0.3657407) (0.4444444,0.3703704) (0.4500000,0.3750000) (0.4555556,0.3796296) (0.4611111,0.3842593) (0.4666667,0.3888889) (0.4722222,0.3935185) (0.4777778,0.3981481) (0.4833333,0.4027778) (0.4888889,0.4074074) (0.4944444,0.4120370) (0.5000000,0.4166667) (0.5055556,0.4212963) (0.5111111,0.4259259) (0.5166667,0.4305556) (0.5222222,0.4351852) (0.5277778,0.4398148) (0.5333333,0.4444444) (0.5388889,0.4490741) (0.5444444,0.4537037) (0.5500000,0.4583333) (0.5555556,0.4629630) (0.5611111,0.4675926) (0.5666667,0.4722222) (0.5722222,0.4768518) (0.5777778,0.4814815) (0.5833333,0.4861111) (0.5888889,0.4907407) (0.5944444,0.4953704) (0.6000000,0.5000000) (0.6055556,0.5046296) (0.6111111,0.5092592) (0.6166667,0.5138889) (0.6222222,0.5185185) (0.6277778,0.5231481) (0.6333333,0.5277777) (0.6388889,0.5324073) (0.6444444,0.5370369) (0.6500000,0.5416665) (0.6555556,0.5462961) (0.6611111,0.5509256) (0.6666667,0.5555552) (0.6722222,0.5601847) (0.6777778,0.5648142) (0.6833333,0.5694436) (0.6888889,0.5740730) (0.6944444,0.5787023) (0.7000000,0.5833316) (0.7055556,0.5879607) (0.7111111,0.5925898) (0.7166667,0.5972186) (0.7222222,0.6018473) (0.7277778,0.6064757) (0.7333333,0.6111037) (0.7388889,0.6157314) (0.7444444,0.6203586) (0.7500000,0.6249852) (0.7555556,0.6296110) (0.7611111,0.6342359) (0.7666667,0.6388597) (0.7722222,0.6434820) (0.7777778,0.6481025) (0.7833333,0.6527209) (0.7888889,0.6573366) (0.7944444,0.6619491) (0.8000000,0.6665576) (0.8055556,0.6711613) (0.8111111,0.6757590) (0.8166667,0.6803496) (0.8222222,0.6849315) (0.8277778,0.6895028) (0.8333333,0.6940615) (0.8388889,0.6986048) (0.8444444,0.7031299) (0.8500000,0.7076331) (0.8555556,0.7121103) (0.8611111,0.7165566) (0.8666667,0.7209666) (0.8722222,0.7253340) (0.8777778,0.7296516) (0.8833333,0.7339117) (0.8888889,0.7381057) (0.8944444,0.7422243) (0.9000000,0.7462578) (0.9055556,0.7501959) (0.9111111,0.7540283) (0.9166667,0.7577450) (0.9222222,0.7613361) (0.9255620,0.7634307) (0.9277778,0.7647927) (0.9333333,0.7681066) (0.9388889,0.7712711) (0.9444444,0.7742945) (0.9445898,0.7743731) (0.9500000,0.7773107) (0.9555556,0.7803535) (0.9587537,0.7821169) (0.9611111,0.7834221) (0.9666667,0.7865159) (0.9692971,0.7879892) (0.9722222,0.7896340) (0.9771454,0.7924170) (0.9777778,0.7927758) (0.9829875,0.7957430) (0.9833333,0.7959407) (0.9873362,0.7982349) (0.9888889,0.7991279) (0.9905733,0.8000986) (0.9929830,0.8014906) (0.9944444,0.8023369) (0.9947767,0.8025295) (0.9961118,0.8033042) (0.9971057,0.8038817) (0.9978456,0.8043119) (0.9983963,0.8046325) (0.9988062,0.8048712) (0.9991114,0.8050490) (0.9993385,0.8051814) (0.9995076,0.8052799) (0.9996335,0.8053533) (0.9997272,0.8054079) (0.9997969,0.8054486) (0.9998488,0.8054789) (0.9998875,0.8055014) (0.9999162,0.8055182) (0.9999376,0.8055307) (0.9999536,0.8055400) (0.9999654,0.8055469) (0.9999743,0.8055521) (0.9999809,0.8055559) (0.9999857,0.8055588) (0.9999894,0.8055609) (0.9999921,0.8055625) (0.9999941,0.8055636) (0.9999956,0.8055645) (0.9999967,0.8055652) (0.9999976,0.8055657) (0.9999982,0.8055660) (0.9999987,0.8055663) (0.9999990,0.8055665) (1.0000000,0.8055671)};
\node[anchor=north,font=\small\bfseries] at (0.52,-0.23) {(c) Final open, $x=0.9$};
\end{scope}
\end{tikzpicture}
\caption{Equilibrium bids in \autoref{ex:running}. Solid curves show eligible bids and dashed curves show ineligible bids.
In panel~(a), the dotted line is the stand-alone bid $2v/3$. The
eligible bid is lower for $v>0$. For $v\le0.955$ the gap is about $0.0484v^5$,
which is about $0.0015$ at $v=0.5$ and $0.029$ at $v=0.9$. Panel~(c)
shows the final open auction after a set-aside winner with value $0.9$.
Two eligible and four ineligible bidders remain. Both curves start out
close to $5v/6$, the symmetric bid with six uniform bidders. At each
value $0<v\le0.9$, the eligible bid is higher. The gap is easiest to
see near $v=0.9$.}
\label{fig:running-bids}
\end{figure}
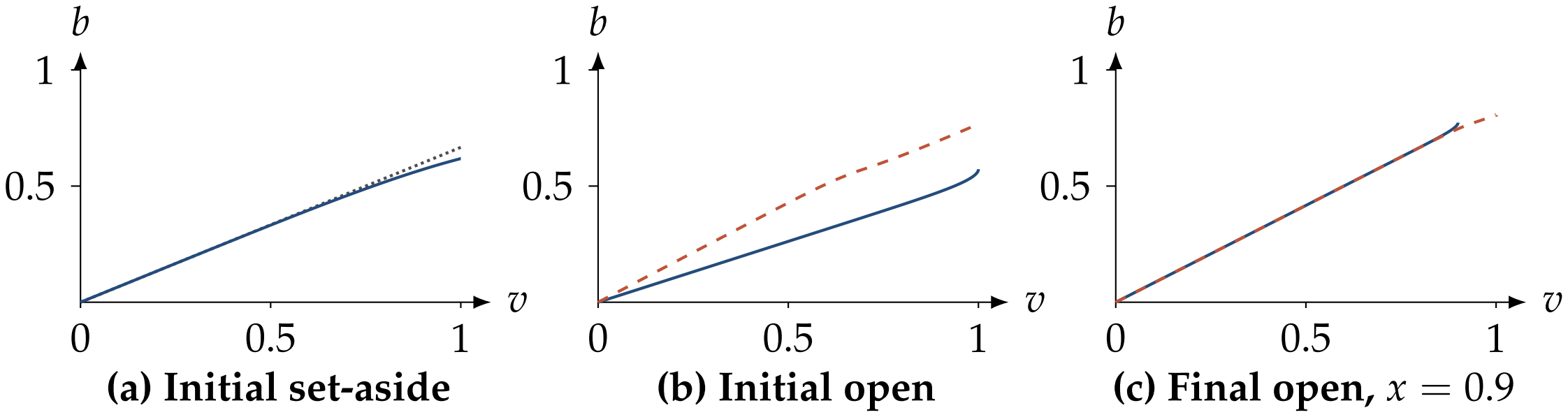

We compare bids under the two selling orders in \autoref{fig:running-bids}.
In panel~(a), an eligible bidder with a positive value
bids less in the initial set-aside than the $2v/3$ she would bid in a
set-aside held on its own, because losing still leaves her a chance to
win the open object. In panel~(b), where the open auction comes first,
only eligible bidders get another chance after losing, and they
therefore bid less than ineligible bidders with the same positive value. The ordering reverses in
panel~(c), where the open auction comes last. The set-aside winner's
bid reveals that each remaining eligible bidder has a value of at most $0.9$.
An eligible bidder faces four ineligible rivals whose values can exceed
$0.9$, while an ineligible bidder faces only three. Facing stronger
competition, eligible bidders bid more than ineligible bidders with the
same value $0<v\le0.9$ (\autoref{sec:static-info}). At $v=0.9$, the
eligible bid is about $0.773$ and the ineligible bid is about $0.746$.
We derive the bidding formulas for both orders in
\supplementref{supp:running-bids}{Supplement~S.1.1}.

\section{Information Masking}\label{sec:static-info}

Throughout this section, statements about
who wins hold apart from probability-zero ties. In every regular equilibrium of either auction sequence, the eligible leader receives an object. Under set-aside first, she wins the
set-aside. Under open first, either the eligible leader or the ineligible leader wins the first open auction because bids are strictly increasing within each group.
If the ineligible leader wins, the eligible leader
wins the final set-aside. 

For the allocation to be constrained efficient, the remaining object must go to
whichever of the eligible runner-up and the ineligible leader has the higher
value. Under open first, the auctioneer observes all bids, including the
runner-up's. Yet $X^{(1)}$ and $Y$ alone determine who wins the open auction.
The runner-up receives the set-aside exactly when the eligible leader
wins that auction. Under set-aside first, the runner-up bids against the 
ineligible leader, so the
winner can depend on $X^{(2)}$. The two groups then draw from different conditional
value distributions.

Under open first, even the best allocation rule based only on the
two leaders' values falls short of constrained efficiency in
expectation. We call this shortfall the information loss. The
implementation loss is the additional loss in expected welfare
from equilibrium bidding relative to this best rule.

\medskip\noindent\textbf{Information loss.}
We call an allocation rule \emph{leader-based} if it assigns
one object to the eligible leader and uses only $X^{(1)}$ and $Y$
to choose between the eligible runner-up and the ineligible
leader for the other object.

Conditional on the eligible leader's value $X^{(1)}=x$, the other eligible
bidders' values have CDF
$F_{\Eg}(v)/F_{\Eg}(x)$ on $[0,x]$. Let
$\mu(x)=\E[X^{(2)}\mid X^{(1)}=x]$ denote the eligible runner-up's
conditional expected value. Since $Y$ is independent of
$(X^{(1)},X^{(2)})$,
\[
\E[X^{(2)}\mid X^{(1)}=x,Y=y]=\mu(x).
\]
Given $X^{(1)}=x$ and $Y=y$, selecting the ineligible leader contributes
$y$ to expected total value, while selecting the eligible runner-up
contributes $\mu(x)$. The optimal leader-based rule therefore selects
the ineligible leader when $y>\mu(x)$ and the eligible runner-up
when $y<\mu(x)$. Randomization cannot improve on this choice.

Let $\Psi(z)=\E[\max\{Y,z\}]$. Conditional on $X^{(1)}=x$, the expected
value of the other recipient is $\E[\Psi(X^{(2)})\mid X^{(1)}=x]$ under constrained
efficiency and $\Psi(\mu(x))$ under the best leader-based rule. We define
the conditional and expected \emph{information losses} by
\[
J(x)=\E[\Psi(X^{(2)})\mid X^{(1)}=x]-\Psi(\mu(x)),
\qquad
\overline{J}=\E[J(X^{(1)})].
\]
The function $\Psi$ is strictly convex, and the conditional
distribution of $X^{(2)}$ given $X^{(1)}=x$ is nondegenerate for
$0<x<1$. Jensen's inequality therefore gives $J(x)>0$.
Conditional on $X^{(1)}=x$, observing the runner-up's realized value raises
expected welfare by $J(x)$ relative to the best leader-based rule.

In both profiles of \autoref{ex:running}, the best leader-based rule
compares $Y=0.5$ with $\mu(0.9)=0.6$, since $\mu(x)=2x/3$.
Under this rule the eligible runner-up receives the other object at both profiles.
For constrained efficiency, the ineligible leader must receive it when $X^{(2)}=0.3$ and
the runner-up when $X^{(2)}=0.7$.

\medskip\noindent\textbf{Implementation loss.}
The best leader-based cutoff, $\mu(x)=\beta_m^{\Eg}(x)$, equals the
bid that an eligible bidder with value $x$ would submit in a stand-alone
set-aside with all $m$ eligible bidders. Open first can induce a
different cutoff.
In a regular equilibrium, the ineligible leader wins the
open object exactly when $Y>h(X^{(1)})$, where $h(x)$ is the value
at which an ineligible bidder matches the equilibrium bid
of an eligible bidder with value $x$. Such a value exists
for every $0<x<1$ (\autoref{het:lem:oc-coverage}).
\autoref{het:lem:oc-slack} bounds $h(x)$ in terms of the two groups'
symmetric bids.

Write $F_Y(y)=F_{\Ng}(y)^n$ for the CDF of $Y$. Conditional on
$X^{(1)}=x$, a leader-based rule with threshold $t$ selects the ineligible
leader when $Y>t$ and the eligible runner-up otherwise. Their respective
contributions to expected total value are $\E[Y\1\{Y>t\}]$ and
$\mu(x)F_Y(t)$. Relative to the best leader-based rule, the loss is
\[
T(x,t)
=
\Psi(\mu(x))
-
\bigl(\E[Y\1\{Y>t\}]+\mu(x)F_Y(t)\bigr).
\]
Equivalently,
\[
T(x,t)
=
\int_{\mu(x)}^t
\bigl(y-\mu(x)\bigr)\,dF_Y(y)
\ge0.
\]
We define the conditional \emph{implementation loss} under
open first and its expectation as
\[
T^{\OC}(x)=T(x,h(x)),
\qquad
\overline{T}^{\OC}=\E[T^{\OC}(X^{(1)})].
\]
When $h(x)>\mu(x)$, the eligible runner-up receives an object more
often than under the best leader-based rule. When $h(x)<\mu(x)$,
the ineligible leader does.

\medskip\noindent\textbf{Strategic distortion.}
Under set-aside first, the eligible leader wins the set-aside
and exits. In the final open auction, the eligible runner-up
and the ineligible leader submit the highest bids in their
respective groups. The choice between them can therefore
depend on $X^{(2)}$. The winning set-aside bid reveals the eligible leader's
value $x$. Conditional on that bid, however, an ineligible bidder's value still has
distribution $F_{\Ng}$, while a remaining eligible bidder's value has
distribution $F_{\Eg}$ truncated at $x$.

Let $g_x(z)$ denote the cutoff induced by an eligible
runner-up with value $z$: the ineligible leader wins
exactly when $Y>g_x(z)$. On the common bid support, an
ineligible bidder with value $g_x(z)$ matches the runner-up's
bid. We set $g_x(z)=1$ if the runner-up's bid exceeds the
ineligible bid support.

\Needspace{4\baselineskip}
The efficient cutoff is $z$. Using $g_x(z)$ instead gives a
conditional welfare loss, the \emph{strategic distortion},
\[
D(x)
=
\E\!\left[
\int_{X^{(2)}}^{g_x(X^{(2)})}(y-X^{(2)})\,dF_Y(y)
\,\middle|\,X^{(1)}=x
\right]
\ge0.
\]
Its expectation is
\[
\overline{D}
=
\E[D(X^{(1)})]
=
\E\!\left[
\int_{X^{(2)}}^{g_{X^{(1)}}(X^{(2)})}(y-X^{(2)})\,dF_Y(y)
\right].
\]
When the runner-up has value $z$ and $Y$ lies strictly between $z$
and $g_x(z)$, the bidder with the lower value wins the open object.
The resulting welfare loss is $\lvert Y-z\rvert$.

\medskip\noindent\textbf{Welfare comparison.}
For part~(ii) of the following theorem, we impose an ordering on the value
distributions. Writing $\ell_g(v)=f_g(v)/F_g(v)$ for group $g$'s
\emph{reverse hazard rate}, we say that the ineligible distribution
dominates the eligible distribution in \emph{reverse hazard rate order} if
\begin{equation}\label{hex:eq:rhr-order}
\ell_{\Ng}(v)\ge\ell_{\Eg}(v)
\qquad(0<v<1).
\end{equation}
We call this condition \emph{reverse hazard rate dominance} and impose it
only when explicitly stated.

\begin{samepage}
\begin{theorem}[Welfare decomposition]
\label{thm:masking-decomposition}
Fix a regular equilibrium under each selling order. Almost surely, the
ineligible leader receives an object exactly when $Y>g_{X^{(1)}}(X^{(2)})$ under
set-aside first and exactly when $Y>h(X^{(1)})$ under open first.
\begin{enumerate}
\item[(i)] The optimal leader-based cutoff is $\mu(X^{(1)})$,
and $T(x,t)\ge0$ for every $0<x<1$ and $t\in[0,1]$.
The losses relative to constrained efficiency are
\[
W^*-W^{\OC}=\overline{J}+\overline{T}^{\OC},
\qquad
W^*-W^{\CO}=\overline{D},
\]
where $\overline{J}>0$, $\overline{T}^{\OC}\ge0$, and
$\overline{D}\ge0$. Hence
\begin{equation}\label{eq:main-accounting}
W^{\CO}-W^{\OC}
=
\overline{J}+\overline{T}^{\OC}-\overline{D}.
\end{equation}
\item[(ii)] Suppose reverse hazard rate dominance holds. At each cap
$0<x<1$, every regular equilibrium of the final open continuation game
satisfies $g_x(z)>z$ for all $0<z<x$. Consequently,
$G_{\Eg}^{\CO}>G_{\Eg}^*$.
\end{enumerate}
\end{theorem}
\end{samepage}

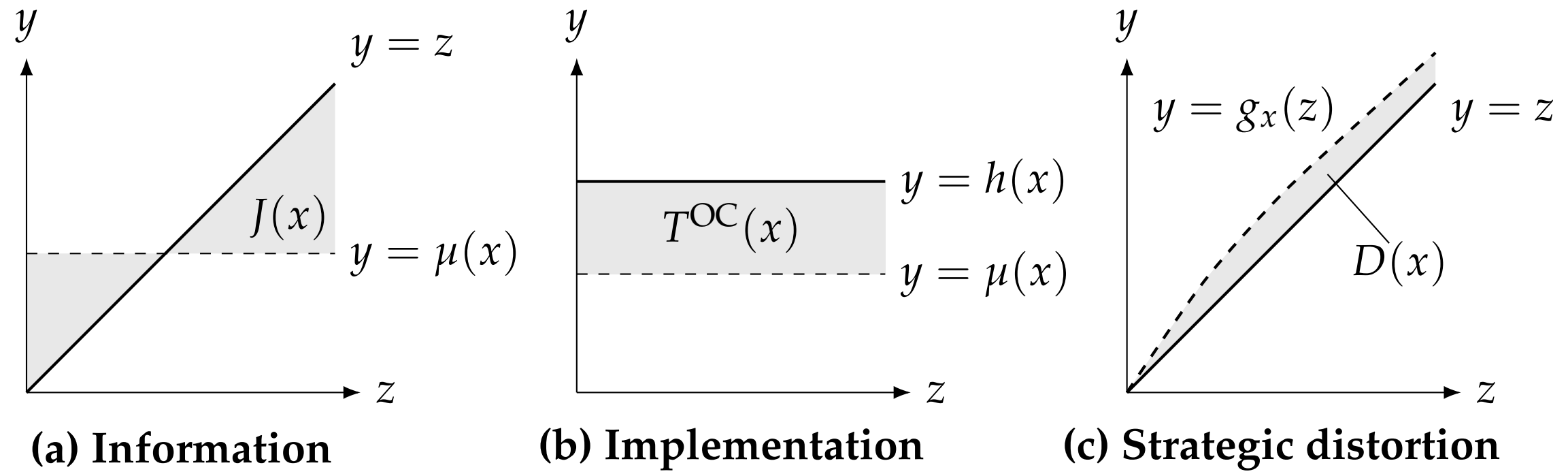
\begin{figure}[tb]
\centering
\begin{tikzpicture}[>=Latex,font=\normalsize]
  \begin{scope}[xshift=0cm]
    \fill[gray!18] (0,1.35)--(1.35,1.35)--(0,0)--cycle;
    \fill[gray!18] (1.35,1.35)--(3,1.35)--(3,3)--cycle;
    \draw[->] (0,0)--(3.25,0) node[right] {$z$};
    \draw[->] (0,0)--(0,3.25) node[above] {$y$};
    \draw[thick] (0,0)--(3,3)
      node[above right] {$y=z$};
    \draw[dashed] (0,1.35)--(3,1.35)
      node[right] {$y=\mu(x)$};
    \node at (2.55,1.7) {$J(x)$};
    \node[font=\bfseries] at (1.5,-0.55)
      {(a) Information};
  \end{scope}
  \begin{scope}[xshift=5.35cm]
    \fill[gray!18] (0,1.15) rectangle (3,2.05);
    \draw[->] (0,0)--(3.25,0) node[right] {$z$};
    \draw[->] (0,0)--(0,3.25) node[above] {$y$};
    \draw[dashed] (0,1.15)--(3,1.15)
      node[right] {$y=\mu(x)$};
    \draw[thick] (0,2.05)--(3,2.05)
      node[right] {$y=h(x)$};
    \node at (1.5,1.60) {$T^{\OC}(x)$};
    \node[font=\bfseries] at (1.5,-0.55)
      {(b) Implementation};
  \end{scope}
  \begin{scope}[xshift=10.7cm]
    \fill[gray!18]
      (0,0)--(3,3)--(3,3.3)--plot[smooth] coordinates
      {(3,3.3) (2.25,2.62) (1.50,1.92) (0.75,1.08) (0,0)}
      --cycle;
    \draw[->] (0,0)--(3.25,0) node[right] {$z$};
    \draw[->] (0,0)--(0,3.25) node[above] {$y$};
    \draw[thick] (0,0)--(3,3)
      node[below right] {$y=z$};
    \draw[thick,dashed] plot[smooth] coordinates
      {(0,0) (0.75,1.08) (1.50,1.92) (2.25,2.62) (3,3.3)};
    \node at (1.15,2.75) {$y=g_x(z)$};
    \draw[thin] (2.55,1.45)--(1.95,2.12);
    \node at (2.65,1.25) {$D(x)$};
    \node[font=\bfseries] at (1.5,-0.55)
      {(c) Strategic distortion};
  \end{scope}
\end{tikzpicture}
\caption{Loss regions conditional on $X^{(1)}=x$. Each region is
integrated against the conditional joint distribution of
$(X^{(2)},Y)$. (a) Between $y=z$ and the best leader-based cutoff
$y=\mu(x)$, with weight $|y-z|$: $J(x)$.
(b) Between $y=\mu(x)$ and the equilibrium cutoff $y=h(x)$
under open first, with weight $|y-\mu(x)|$: $T^{\OC}(x)$,
drawn for $h(x)>\mu(x)$.
(c) Between $y=z$ and the equilibrium cutoff $y=g_x(z)$
in the final open auction, with weight $|y-z|$: $D(x)$,
drawn for $g_x(z)>z$.}
\label{fig:masking-decomposition}
\end{figure}

The decomposition in part~(i) holds without reverse hazard
rate dominance. Under open first, only $X^{(1)}$ and $Y$ determine which of the eligible runner-up and
the ineligible leader receives an object, so the information loss $\overline{J}$
is unavoidable. The implementation loss $\overline{T}^{\OC}$
measures the additional cost of the equilibrium cutoff.
Under set-aside first, the runner-up's bid depends on $X^{(2)}$, but she and the
ineligible leader bid differently, creating the distortion $\overline{D}$.
In \autoref{fig:masking-decomposition}, we shade the regions where the
allocation rules disagree for each of the three losses, conditional on $X^{(1)}=x$.
We prove the theorem in \autoref{app:direct-information}.

\Needspace{3\baselineskip}
The direct benchmark in \autoref{sec:direct-benchmark}
fits the same decomposition. Direct open first is a
leader-based rule with threshold $X^{(1)}$, since the
ineligible leader receives an object exactly when $Y>X^{(1)}$.
Direct set-aside first is constrained efficient, so
\[
W^{\dCO}-W^{\dOC}
=
\overline{J}+\E[T(X^{(1)},X^{(1)})].
\]
First-price bidding leaves the information loss
$\overline{J}$ unchanged. It changes the threshold under
open first from $X^{(1)}$ to $h(X^{(1)})$ and introduces the distortion
$\overline{D}$ under set-aside first.

\medskip\noindent\textbf{Direction of the distortion.}
Under reverse hazard rate dominance, the value distribution of ineligible
bidders weakly first-order stochastically dominates that of eligible
bidders. Truncating the eligible distribution from above preserves the
ordering in \eqref{hex:eq:rhr-order} because the eligible reverse hazard
rate is unchanged below the truncation point.

With the ordering preserved after truncation, an eligible bidder in the
final open auction bids more than an ineligible bidder with the same value $z$,
so $g_x(z)>z$ for $0<z<x<1$, as stated in part~(ii)
(\autoref{het:lem:co-ordering}). \citet{MaskinRiley2000} study this
bidding response to distributional asymmetry. When $X^{(2)}<Y<g_{X^{(1)}}(X^{(2)})$, the eligible runner-up wins the open
object even though the ineligible leader values it more. These
additional wins raise eligible-group gross value above the
constrained-efficient benchmark. Without reverse hazard rate dominance,
the direction of the distortion can differ.

\Needspace{3\baselineskip}
We can now verify the allocations in \autoref{ex:running}.
The cutoffs satisfy
$h(x)>(11/18)x$ and $z<g_x(z)<(19/18)z$.\footnote{\autoref{lem:oc-power-lower} gives the bound on $h$.
Lemmas~\ref{het:lem:co-ordering}
and~\ref{lem:rank-growth-identity} give the bounds on $g_x$.}
These bounds imply
\[
h(0.9)>0.5,
\qquad
g_{0.9}(0.3)<0.5,
\qquad
g_{0.9}(0.7)>0.5.
\]
Under open first, the eligible leader wins the open object and the
eligible runner-up receives the set-aside at both profiles. In the
final open continuation game at $x=0.9$, the ineligible leader wins
when $X^{(2)}=0.3$ and the eligible runner-up wins when $X^{(2)}=0.7$. These
are the constrained-efficient choices at the two profiles.

Since $\overline{T}^{\OC}\ge0$, the inequality
$\overline{D}<\overline{J}$ suffices for set-aside first
to yield higher expected total welfare. In
\autoref{sec:allocative-welfare}, we establish conditions
for this inequality by bounding $\overline{D}$ directly
in terms of the value distributions and population sizes,
without solving the asymmetric final auction.

\section{Allocative Consequences}\label{sec:allocative-welfare}

We use \autoref{thm:masking-decomposition} to compare the two selling
orders, first in expected total welfare and then in the gross value
received by eligible bidders. For the welfare comparison when $n>m$, we use log-concavity.
For the eligible-group gross-value comparison, we use nondecreasing elasticity.
\emph{Log-concavity} means that $\log F$ is concave. We define the
\emph{elasticity} of $F$ as $e(v):=vf(v)/F(v)$. Every power distribution $F(v)=v^\alpha$,
including the uniform distribution ($\alpha=1$), is log-concave and has
nondecreasing elasticity.

\Needspace{4\baselineskip}
\begin{theorem}[Welfare and gross-value rankings]
\label{thm:allocative-consequences}
Fix a regular equilibrium under each selling order.
\begin{enumerate}
\item[(i)] Suppose $F_{\Eg}=F_{\Ng}=F$, $n\ge m$, and $\log F$ is concave. Then
\[
\overline{D}<\overline{J}\qquad\text{and}\qquad W^{\CO}>W^{\OC}.
\]
If $n=m$, the same conclusion holds without any shape restriction.
\item[(ii)] Suppose reverse hazard rate dominance holds, $n>m$, and
$\log F_{\Ng}$ is concave. Then
\[
\overline{D}<\overline{J}\qquad\text{and}\qquad W^{\CO}>W^{\OC}.
\]
\item[(iii)] Suppose $F_{\Eg}=F_{\Ng}=F$, $n>m$, and $e$ is nondecreasing. Then
\[
G_{\Eg}^{\CO}>G_{\Eg}^*>G_{\Eg}^{\OC}.
\]
\end{enumerate}
\end{theorem}

Parts~(i) and~(ii) give conditions under which first-price bidding
preserves the welfare advantage of set-aside first in
\autoref{prop:direct-benchmark}. Under the conditions of part~(iii),
first-price bidding reverses the ranking of eligible-group gross value.
Under set-aside first, it raises the group's gross value above
$G_{\Eg}^*$, the value that direct set-aside first gives it. Under
open first, it lowers the group's gross value from above $G_{\Eg}^*$
to below it.

When $n>m$, we bound the eligible bid advantage in the final open
auction. We measure it by $g_x(z)-z$, the extra value an ineligible
bidder needs to match the bid of an eligible runner-up with value $z$.
Under reverse hazard rate dominance, \autoref{lem:rank-growth-identity} gives
\[
0<g_x(z)-z\le\frac{z-\beta_n^{\Ng}(z)}{n-1}
\qquad(0<z<x<1).
\]
For a given $z$, the bound is the same for every set-aside winner's
value $x$ above $z$.

Strategic distortion occurs when the ineligible leader's value $y$ lies
between $z$ and $g_x(z)$. We integrate the loss $y-z$ over this range.
For information loss, \eqref{het:eq:hetero-J} of
\autoref{app:direct-information} gives an integral of $z-y$ over values
of $y$ below $z$. Reverse hazard rate dominance and log-concavity of
$F_{\Ng}$ bound the probability weights on the two sides of $z$.
Under the conditions of part~(ii), the integral bounding
distortion above $z$ is smaller than the information-loss integral
below $z$ for every $0<z<1$. Averaging over $X^{(2)}$ gives $\overline{D}<\overline{J}$ without solving the asymmetric
equilibrium (\autoref{het:sec:logconcave-majority}). With a common log-concave
distribution, \eqref{hex:eq:rhr-order} holds with equality and $F_{\Ng}$
is log-concave, so part~(ii) implies part~(i) for $n>m$.

When the groups have the same size, we can compare the losses for any
common value distribution. Take two percentiles. In the distortion
integral, the ineligible leader occupies the higher percentile and the
eligible runner-up the lower one. Exchanging their ranks gives the same
value gap in the information-loss integral. With $n=m$, each gap carries
at least as much weight in the latter integral. For a range of percentile pairs,
bid shading drives the distortion weight to zero while the information-loss
weight is positive (\autoref{app:logconcave-proof}).
For $n>m$, we do not know whether the welfare ranking holds for every
common distribution.

For eligible-group gross value, \autoref{thm:masking-decomposition}(ii)
already gives $G_{\Eg}^{\CO}>G_{\Eg}^*$. Fix $X^{(1)}=x$. The eligible leader
contributes $x$ under both open first and constrained efficiency.
The eligible runner-up's expected contribution is
\[
\begin{aligned}
\mu(x)F_Y(h(x)) &\quad \text{under open first},\\
\E[X^{(2)} F_Y(X^{(2)})\mid X^{(1)}=x] &\quad \text{under constrained efficiency}.
\end{aligned}
\]
Under open first, a runner-up facing an eligible leader with value $x$
wins with probability $F_Y(h(x))$ whatever her own value. Since that
probability does not vary with her value, her expected contribution is
$\mu(x)F_Y(h(x))$. An eligible leader who loses the open auction can
still win the set-aside, and this fallback holds down her open-auction
bid. \autoref{het:lem:oc-slack} uses the two groups' symmetric
first-price bids to bound from above the ineligible value $h(x)$ that
matches her bid, and replacing $h(x)$ with this bound can only raise
$\mu(x)F_Y(h(x))$. Even at the bound, the runner-up
contributes less than under constrained efficiency for every $0<x<1$.
We prove this inequality for power distributions and use it to cover
the remaining common distributions with nondecreasing elasticity
(Appendix~\ref{app:power-proofs}). Averaging over $X^{(1)}$ gives
$G_{\Eg}^*>G_{\Eg}^{\OC}$.

\begin{remark}\label{rem:distinct}
Log-concavity of $F$ does not imply that its elasticity is nondecreasing,
and nondecreasing elasticity does not imply that $F$ is log-concave.
The distribution $F(v)=2v-v^2$ is log-concave with decreasing elasticity
$2(1-v)/(2-v)$. The distribution $F(v)=v\,e^{3(v^2-1)/2}$ has
increasing elasticity $1+3v^2$. Its reverse hazard rate $(1+3v^2)/v$
increases for $v>1/\sqrt3$. Since the reverse hazard rate is the
derivative of $\log F$, its increase on this interval rules out
log-concavity.
\end{remark}

With a common power distribution and $n>m$, set-aside first yields both
higher expected total welfare and higher expected gross value for eligible
bidders than open first. \autoref{ex:running}, with uniform values and
$m=3<n=4$, is such an economy. Open first gives eligible bidders more
gross value at the first profile, but set-aside first gives them more
on average. Both rankings also hold for ordered
powers $F_g(v)=v^{\alpha_g}$ with $\alpha_{\Ng}\ge\alpha_{\Eg}$ and
$n>m$. The welfare comparison follows from part~(ii). We prove the
gross-value comparison in \supplementref{subsec:ordered-powers}{Supplement~S.2}.

\section{Eligible-Group Utility}\label{sec:utility-main}

In the direct benchmark, eligible bidders prefer open first
(\autoref{prop:direct-benchmark}). Under first-price bidding, set-aside first can give eligible bidders
greater expected gross value (\autoref{thm:allocative-consequences}(iii)). Even then, once payments are taken into
account, eligible bidders can prefer either selling order.

Let $q^\sigma(v)$ be the probability that an eligible bidder with value
$v$ receives an object under $\sigma$. Each regular equilibrium induces
Bayesian incentive-compatible interim allocation and payment rules, and
a bidder with value zero earns zero utility. The envelope formula
therefore gives the first identity below (\autoref{uti:prop:hetero-utility-envelope}).
The second follows from the definition of gross value.
\[
U_{\Eg}^\sigma=m\int_0^1 \bigl(1-F_{\Eg}(v)\bigr)q^\sigma(v)\,dv,
\qquad
G_{\Eg}^\sigma=m\int_0^1 vf_{\Eg}(v)q^\sigma(v)\,dv.
\]
An increase in the chance of serving types near $v$ contributes to gross
value in proportion to $vf_{\Eg}(v)$. It also raises the rents of all
higher types, whose share of the eligible population is $1-F_{\Eg}(v)$.

These rents help explain why eligible bidders can prefer open first.
Under that order, the runner-up receives the set-aside whenever the eligible leader wins
the open object, an event determined by $X^{(1)}$ and $Y$ alone. Conditional
on being the runner-up and on $X^{(1)}$, her own value does not affect her
chance of receiving an object. Under set-aside first, she wins
when $Y<g_{X^{(1)}}(X^{(2)})$, so her winning probability depends on her own value.
Serving low types creates rents for every higher type, while serving high
types generates more value. Masking thus creates both rents and the
information loss $\overline{J}$.

\Needspace{7\baselineskip}
\begin{theorem}[Utility rankings]
\label{thm:minority-utility}
\begin{enumerate}
\item[(i)] Under reverse hazard rate dominance, every regular equilibrium under
set-aside first satisfies
\[
U_{\Eg}^{\CO}>U_{\Eg}^*.
\]
\item[(ii)] For each of the following rankings, there is an economy with a
common power distribution in which all regular equilibria under the two
orders satisfy that ranking:
\[
\begin{aligned}
U_{\Eg}^{\OC}&>U_{\Eg}^{\CO}>U_{\Eg}^*,\\
U_{\Eg}^{\CO}&>U_{\Eg}^{\OC}>U_{\Eg}^*,\\
U_{\Eg}^{\CO}&>U_{\Eg}^*>U_{\Eg}^{\OC}.
\end{aligned}
\]
\end{enumerate}
\end{theorem}

\Needspace{3\baselineskip}
Part~(i) follows from the same bid advantage that raises eligible-group
gross value in \autoref{thm:masking-decomposition}(ii). Under reverse
hazard rate dominance, $g_x(v)>v$, so an eligible runner-up with value
$v$ wins the open object whenever $v<Y<g_x(v)$, even though the
ineligible leader values it more. This gives $q^{\CO}(v)>q^*(v)$ for
every $0<v<1$. The utility formula then gives $U_{\Eg}^{\CO}>U_{\Eg}^*$
(\autoref{uti:prop:hetero-utility-envelope}).

Consider two uniform economies with group sizes $(m,n)=(14,15)$ and $(3,6)$. In
both, ineligible bidders outnumber eligible bidders, so expected welfare and
eligible-group gross value are higher under set-aside first
(\autoref{thm:allocative-consequences}). Yet at $(14,15)$
open-first utility exceeds both other utilities, while at $(3,6)$ it
falls below both. We establish these rankings by applying the utility
envelope to bounds on the equilibrium cutoffs, without solving for
equilibrium bids.

Under open first, the eligible runner-up receives the set-aside when
$Y<h(X^{(1)})$. Under constrained efficiency, she receives an object when
$Y<X^{(2)}$. At $(14,15)$, her probability of receiving an object under open
first is between $15\%$ and $17\%$, more than two-thirds of the
$22.4\%$ under constrained efficiency. At $(3,6)$, it is below
$3.5\%$, less than half of the $8.3\%$ under constrained
efficiency.\footnote{With independent uniform values,
$\Prb(Y<cX^{(1)})=\E[(cX^{(1)})^n]=c^n m/(m+n)$ for $0\le c\le1$.
At $(14,15)$, \autoref{lem:oc-power-lower}
gives $h(x)>(363/392)x$. \autoref{het:lem:oc-slack} gives
$h(x)\le(2925/3136)x$ at $(14,15)$ and $h(x)\le(24/35)x$ at $(3,6)$.
Under constrained efficiency,
$\Prb(Y<X^{(2)})=\E[(X^{(2)})^n]=m(m-1)/[(m+n-1)(m+n)]$.}

To see why open first can give the group more utility than constrained
efficiency even when the runner-up wins less often, fix the eligible
leader's value $x$. A runner-up with
value $z$ wins with probability $z^n$ under constrained efficiency.
Under open first she wins with probability $h(x)^n$ regardless of $z$.
A runner-up with value below $h(x)$ therefore wins more often
under open first than under constrained efficiency. Through the
utility envelope, additional winning probability at low values raises
the rents of all higher eligible types. The winning probability lost
at high values carries little weight, because few eligible types lie
above them. At $(14,15)$, this shift toward low values raises the
group's utility by more than the extra wins under set-aside first do. Since
$g_x(z)<(393/392)z$, those wins occur only when the ineligible leader's
value exceeds the runner-up's by less than $0.26\%$.

For the middle ranking, hold $(m,n)=(14,15)$ fixed and vary the common
power exponent. At exponent $1/15$, $U_{\Eg}^{\OC}<U_{\Eg}^*$.
At exponent $1$, the uniform case above gives
$U_{\Eg}^{\OC}>U_{\Eg}^{\CO}$. By \supplementref{oo:lem:power-continuity}{Lemma~S.10}, when the
eligible percentiles are held fixed, the ineligible cutoff percentile
varies continuously with the common power exponent. The utility envelope
then gives continuity of expected utility (Appendix~\ref{uti:sec:uniform-examples}). Since $U_{\Eg}^{\CO}>U_{\Eg}^*$
throughout the interval by part~(i), open-first utility lies strictly
between them for some intermediate exponent. We report computed equilibria
for five uniform economies in \supplementref{supp:numerics}{Supplement~S.1}.

\section{Conclusion}\label{sec:conclusion}

Under open first, the eligible runner-up's value cannot affect who
wins the open object. Under set-aside first, she competes directly
with the ineligible leader. The winning set-aside bid, however,
reveals an upper bound on the remaining eligible values, and
asymmetric bidding can let the bidder with the lower value win.
In \autoref{thm:allocative-consequences}, we show when the welfare
gain from using the runner-up's value outweighs this distortion.
For example, suppose ineligible bidders outnumber eligible bidders
and both groups draw from the same power distribution, including
the uniform case. Set-aside first then yields higher expected
welfare. Eligible bidders also receive more expected gross value
under this order, reversing the ranking in the truthful direct
benchmark.\footnote{We do not model resale. If resale is possible,
an eligible bidder may win the reserved object and sell it to
an ineligible bidder who values it more. Her bid for the set-aside could then
reflect what another bidder would pay her for the object. \citet{HafalirKrishna2008} study this
incentive in an asymmetric first-price auction.}

These results carry over to the procurement of two identical contracts
when each firm can perform at most one, costs lie in $[0,1]$, and the
price ceiling is one. Writing $v=1-c$ and $b=1-p$ makes the lowest
price the highest bid and preserves a winning firm's profit,
$p-c=v-b$.\footnote{For a cost distribution $F_g^c$, the corresponding
value distribution is $F_g(v)=1-F_g^c(1-v)$. Log-concavity of $F_g$
means that the cost hazard rate $f_g^c/(1-F_g^c)$ is nondecreasing in
cost. Reverse hazard rate dominance means that at each interior cost
the hazard rate is at least as high for ineligible firms as for eligible
firms. With a common cost distribution, nondecreasing value elasticity
means that $(1-c)f^c(c)/(1-F^c(c))$ is nonincreasing in $c$.
Power value distributions $v^\alpha$ correspond to cost distributions
$F^c(c)=1-(1-c)^\alpha$, including uniform costs when $\alpha=1$.}
With uniform costs and at least as many ineligible firms as eligible
firms, awarding the set-aside first lowers both expected total
production cost and the agency's expected total payment
(Appendix~\ref{uti:sec:uniform-revenue}). Eligible firms may prefer
the other order. With fourteen eligible and fifteen ineligible firms
and uniform costs, the eligible group's expected profit is higher when the open
contract is awarded first, even though the agency then pays more.

\appendix
\section{Equilibrium Foundations}\label{app:equilibrium-foundations}

We work in quantiles to derive the bidding equations and a lower bound
on ineligible bids. Write $Q_g=F_g^{-1}$ for the quantile functions and
$Q=F^{-1}$ in the common-distribution case. Our assumptions imply that each
$Q_g$ is continuous and strictly increasing on $[0,1]$, with $Q_g(0)=0$
and $Q_g(1)=1$, and twice continuously differentiable with $Q_g'>0$ on
$(0,1)$.

\subsection{Equilibrium setup}

A bidder knows her value, the public announcements, and her own past
bids. At each feasible information history, she assigns probability one
to histories consistent with this information. Her beliefs vary
measurably with her information and agree almost surely with the
conditional distributions induced by the independent prior over values,
the strategies, and the tie-breaking lotteries. As in
Section~\ref{sec:equilibrium-concept}, no measurable deviation from her
continuation strategy may raise her expected utility, even if her value
lies outside the support her rivals infer.

When the upper bound on eligible values is $x$, the eligible rank cap is
$a=F_{\Eg}(x)$. In the open auction at cap $a$, all ranks are independent.
Eligible ranks are uniform on $[0,a]$ and ineligible ranks on $[0,1]$,
with values $Q_{\Eg}(r)$ and $Q_{\Ng}(u)$, respectively. We extend existence arguments for asymmetric first-price auctions
\citep{Lebrun1999,MaskinRiley2000Equilibrium} to the group distributions in
\autoref{sec:environment}.

For a nondecreasing continuous $H$ with $H(0)=0$ and $k\ge1$, define
\[
(\T_kH)(r)=\frac{k}{r^k}\int_0^r t^{k-1}H(t)\,dt=\mathbb E[H(rU_k)],
\qquad(\T_kH)(0)=0,
\]
where $U_k$ has density $kt^{k-1}$ on $[0,1]$. If $H$ is strictly increasing,
then $\T_kH<H$ on $(0,1]$, $(\T_kH)'(r)=k\{H(r)-\T_kH(r)\}/r>0$, and $\T_kH$ increases
strictly in $k$. Each $\T_k$ is monotone with sup-norm one.

\subsection{The final set-aside}\label{oo:sec:reserve}

With $p\ge2$ eligible bidders, write the ordinary symmetric first-price
bid in rank coordinates as
\begin{equation}\label{oo:eq:Brec}
B_p(r):=\beta_p^{\Eg}(Q_\Eg(r))=(\T_{p-1}Q_\Eg)(r).
\end{equation}
Let $V_{p,1}(v;a)$ be the optimized payoff of a bidder with actual value $v$
in this auction at cap $a$, including values outside the inferred support.
For the case with no subsequent set-aside, put $V_{p,0}(v;a)=0$.

\begin{lemma}\label{oo:lem:reserve}
For $p\ge2$, $B_p$ is continuous and strictly increasing, with
$0<B_p<Q_\Eg$ on $(0,1]$ and
$B_p'(r)=(p-1)\{Q_\Eg(r)-B_p(r)\}/r>0$. Moreover,
\begin{equation}\label{oo:eq:order}
0<B_{p-1}<B_p<Q_\Eg\qquad(p\ge3).
\end{equation}
At every cap, $B_p$ is the unique regular symmetric bid on the inferred support, and
\begin{equation}\label{oo:eq:high}
v-V_{p,1}(v;a)=B_p(a)\quad(v\ge Q_\Eg(a)),\qquad
v-V_{p,1}(v;a)\le B_p(a)\quad(v<Q_\Eg(a)).
\end{equation}
\end{lemma}

\begin{proof}
The derivative and strict inequalities follow from the properties of $\T_k$.
In any regular symmetric equilibrium at cap $a$, rank $r$ wins with
probability $(r/a)^{p-1}$. The envelope formula and zero utility at
value zero imply
\[
 r^{p-1}\{Q_\Eg(r)-b(r)\}=\int_0^r t^{p-1}\,dQ_\Eg(t).
\]
Integration by parts gives $b(r)=B_p(r)$. To verify optimality, consider a bidder with value $v$ who imitates rank $z\le a$.
Her payoff is $(v-B_p(z))(z/a)^{p-1}$, and its derivative with respect to $z$ has the sign of $v-Q_\Eg(z)$. A type above the cap therefore bids $B_p(a)$, and bidding above that only raises the price. This gives the equality in \eqref{oo:eq:high}. Since optimized payoffs are suprema of affine functions with slopes in $[0,1]$, $v-V_{p,1}(v;a)$ is nondecreasing, giving the inequality.

\end{proof}

\subsection{The open auction under either order}\label{oo:sec:open}

Let $q\in\{0,1\}$ indicate whether a final set-aside remains, and let
$p\ge q+2$ and $n\ge2$ be the numbers of eligible and ineligible bidders
before the open auction. We write $OC^q$ for this open auction and its
continuation: $O$ when no set-aside remains, and $OC$ otherwise. The relevant cases are $(p,q)=(m-1,0)$ under
set-aside first and $(p,q)=(m,1)$ under open first. Fix an eligible cap $a$.
When $q=1$, an eligible bidder who loses to another eligible bidder
continues in the final set-aside with $p-1$ bidders. After an ineligible
winner, she continues with $p$ bidders. Put
\[
(A(r),C(r))=
\begin{cases}
(Q_\Eg(r),Q_\Eg(r)),&q=0,\\
(B_{p-1}(r),B_p(r)),&q=1.
\end{cases}
\]
By \autoref{oo:lem:reserve}, $0<A<C<Q_\Eg$ on $(0,1]$ when $q=1$.
Let $S=p+n-1$. At a common bid $b$, let $r(b)$ and $u(b)$ be the
tied eligible and ineligible ranks, and define
\begin{align*}
E&=nC(r)-(n-1) Q_\Ng(u)-b,\qquad N=p Q_\Ng(u)-(p-1)A(r)-b,\\
L&=pE+(n-1)N=S\{C(r)-b\}+(p-1)(n-1)\{C(r)-A(r)\}.
\end{align*}
The first-order conditions of the tied eligible and ineligible types are
\begin{align}
1&=(p-1)\frac{r_b}{r}\{A(r)-b\}+n\frac{u_b}{u}\{C(r)-b\},\label{oo:eq:FOCE}\\
1&=\{ Q_\Ng(u)-b\}\Bigl[p\frac{r_b}{r}+(n-1)\frac{u_b}{u}\Bigr].\label{oo:eq:FOCN}
\end{align}
Solving this linear system gives
\begin{equation}\label{oo:eq:inverse}
\frac{dr}{db}=\frac{rE}{\{ Q_\Ng(u)-b\}L},\qquad\frac{du}{db}=\frac{uN}{\{ Q_\Ng(u)-b\}L}.
\end{equation}
The \emph{admissible region} has $r,u>0$, $b<Q_\Ng(u)$, $b<C(r)$ and
$E,N>0$, so $L>0$. In a regular equilibrium, the first-order
conditions and nonnegative inverse slopes imply $Q_\Ng(u)>b$, $C(r)>b$,
$L>0$ and $E,N\ge0$. An interior zero of $E$ would give $r_b=0$ and
$E_b=-1-(n-1)Q_\Ng'(u)u_b<0$, contradicting $E\ge0$ just afterward.
Likewise, at $N=0$, $u_b=0$ and $N_b=-1-(p-1)A'(r)r_b<0$.
Thus both slacks and both inverse slopes are strictly positive in the interior.
The support and deviation arguments in Appendix~\ref{app:one-group}
give the following conditions at the terminal common bid $b_T$.
\begin{equation}\label{oo:eq:terminal}
r_T=a,\qquad u_T\le1,\qquad E_T\ge0,\qquad(1-u_T)E_T=0.
\end{equation}
When $u_T<1$, only ineligible bidders bid above $b_T$.

A set-aside winner reveals her rank. Suppose the open auction ends at a
positive winning bid $b$ on the common support. The remaining eligible
ranks are then independent draws truncated at $r(b)$. A winning bid in
the ineligible-only tail leaves these ranks independent with their
previous cap. If the winning bid is zero or outside the prescribed range,
we use independent draws truncated at the last positive eligible cap.
An eligible bidder whose value exceeds the inferred upper bound chooses
her best response from the full range of bids.
An optimum in the final auction exists because the highest opposing bid has
a continuous distribution and the bidder can restrict attention to a compact
bid interval. Private losing bids leave rivals' beliefs and strategies unchanged.

\subsection{Ineligible bidders in the open auction}

Both bid supports start at zero. If the larger bid floor were positive,
low types in a group with that floor would win with positive probability
at a price above their value. Bidding zero avoids that loss. Whenever
the bidder would lose with either bid, the winner and announcement are
the same, so she can use the same continuation. Thus every positive bid
wins with positive probability. In particular, an ineligible type $y>0$
can earn strictly positive utility by bidding $y/2$, so her equilibrium
bid is strictly below $y$, including at the top of the common support.

\begin{lemma}\label{lem:ordinary-lower}
In every regular equilibrium of $OC^q$ at any eligible cap, the bid of an ineligible type $y$ satisfies $b_{\Ng}(y)\ge\beta_n^{\Ng}(y)$, including on an ineligible-only tail.

\end{lemma}

\begin{proof}
Her winning probability has the form $P(y)=F_{\Ng}(y)^{n-1}K(y)$, where $K(y)$, the probability that every eligible bid lies below hers, is nondecreasing. The envelope identity gives $(y-b_{\Ng}(y))P(y)=\int_0^yP(t)\,dt$. For $y>0$, the zero bid floors give $P(y)>0$. Dividing the envelope identity by $P(y)$ and using $K(t)\le K(y)$ for $t\le y$ gives
\[
y-b_{\Ng}(y)\le\int_0^y\left(\frac{F_{\Ng}(t)}{F_{\Ng}(y)}\right)^{n-1}dt=y-\beta_n^{\Ng}(y).\qedhere
\]
\end{proof}

\section{Information Masking}\label{app:direct-information}

We establish the bid and cutoff properties used in the equilibrium proof
and in the comparisons of welfare, eligible-group gross value, and
eligible-group utility. We then prove \autoref{thm:masking-decomposition}.

\subsection{Bidding on an interval contested by one group}\label{app:one-group}
For an auction or upper bid interval contested
by one group of $k\ge2$ bidders, write $b(r)$ for the bid at rank $r$ and
$w(r)=Q_g(r)-V_r(Q_g(r))$ for willingness. Here $V_t(v)$ is the optimized
payoff after losing to rank $t$. For $r_1<r_2$ in the interval, incentive compatibility implies
\begin{equation}\label{eq:onegroup-payment}
r_2^{k-1}b(r_2)-r_1^{k-1}b(r_1)
=\int_{r_1}^{r_2}w(t)\,d(t^{k-1}).
\end{equation}
The endpoint imitation inequalities bound each increment between integrals
of $v-V_t(v)$ at the two endpoint values. The $1$-Lipschitz property of $V_t(v)$
makes these bounds coincide on refining partitions. Thus continuous $w$
gives $rb'=(k-1)(w-b)$. On the tails below, either $w=0$, excluding an
increasing nonnegative bid, or $w'>0$. In the latter case monotonicity
gives $w\ge b$. At an interior equality the bid equation would give
$(w-b)'=w'>0$, contradicting nonnegativity just to its left. Thus $w>b$
and the inverse bid is differentiable in the interior.

These observations give \eqref{oo:eq:terminal} at every cap of $OC^q$.
On an eligible-only upper tail, willingness is $A(r)$ by
\eqref{oo:eq:high} when $q=1$ and by $A=Q_\Eg$ when $q=0$.
At a bid $b$ on that tail, the top ineligible type earns
$(1-b)(r(b)/a)^p$. Dividing its bid derivative by $(r(b)/a)^p$ gives
\[
 \frac{p}{p-1}\frac{1-b}{A(r(b))-b}-1>0,
\]
since $b<A(r(b))\le1$. Continuity at the junction therefore gives a
profitable upward deviation from her prescribed bid. This rules out
an eligible-only tail, so $r_T=a$. Since $E$ is positive in the interior and continuous at the terminal bid, $E_T\ge0$.
If $u_T<1$, the ineligible tail satisfies
$u\widetilde b_\Ng'(u)=(n-1)(Q_\Ng(u)-\widetilde b_\Ng(u))$ by
\eqref{eq:onegroup-payment}, where $\widetilde b_\Ng(u)$ is the bid at rank $u$.
The top eligible type's payoff from imitating $u$ on that tail is
$(Q_\Eg(a)-\widetilde b_\Ng(u))u^n+V_{p,q}(Q_\Eg(a);a)(1-u^n)$.
Its right derivative at $u_T$ is $u_T^{n-1}E_T$, since her willingness
is $C(a)$. Optimality gives $E_T\le0$ and hence $E_T=0$.

\Needspace{4\baselineskip}
\subsection{Open-first support and cutoff bounds}
\begin{lemma}\label{het:lem:oc-coverage}
In a regular $\OC$ equilibrium, every eligible bidder with an interior
value bids on the common bid branch.
\end{lemma}
\begin{proof}
Apply the eligible-only tail argument in Appendix~\ref{app:one-group}
with $q=1$, $p=m$ and $a=1$. Both bid supports start at zero, so every
interior eligible value ties an interior ineligible value.
\end{proof}

\begin{lemma}\label{het:lem:oc-slack}
Every regular $\OC$ equilibrium satisfies
\[
 (n-1)h(x)+\beta_n^{\Ng}(h(x))\le n\beta_m^{\Eg}(x)
 \qquad(0<x<1).
\]
\end{lemma}
\begin{proof}
At the tied bid $b$, use the $q=1$, $p=m$ case of \eqref{oo:eq:inverse}. By \eqref{oo:eq:Brec}, $C(F_\Eg(x))=\beta_m^{\Eg}(x)$, so the eligible slack is
$E=n\beta_m^{\Eg}(x)-(n-1)h(x)-b>0$ on the interior common branch. By \autoref{het:lem:oc-coverage} this covers all interior eligible types. By \autoref{lem:ordinary-lower}, $b=b_{\Ng}(h(x))\ge\beta_n^{\Ng}(h(x))$. Combining the inequalities gives the bound.

\end{proof}

\begin{lemma}\label{lem:oc-power-lower}
Suppose both groups draw values from $F(v)=v^\alpha$, with $\alpha>0$.
Write $c_j=\alpha(j-1)/[1+\alpha(j-1)]$. In every regular open-first
equilibrium,
\[
 h(x)>\rho_0 x\quad(0<x<1),\qquad
 \rho_0=\frac{n c_m+(m-1)c_{m-1}}{m+n-1}.
\]
\end{lemma}
\begin{proof}
Write $b(x)$ for the eligible bid, $\rho(x)=h(x)/x$, and
$\mathcal E(x)=nc_m-(n-1)\rho(x)-b(x)/x$. The common branch covers all interior
eligible values by \autoref{het:lem:oc-coverage}. Since
$\beta_j^F(x)=c_jx$, its eligible slack is $x\mathcal E(x)>0$. The ratio of the
two inverse slopes in \eqref{oo:eq:inverse} gives
\[
 \frac{d\log\rho}{d\log x}
 =\frac{(m+n-1)(\rho-\rho_0)}{\mathcal E(x)}.
\]
To determine the sign of $\rho-\rho_0$, let
$P(x)=x^{\alpha(m-1)}h(x)^{\alpha n}$ be the eligible bidder's probability
of winning the open object. Using $P'/P=\alpha(m-1)/x+\alpha n h'/h$
in the eligible first-order condition \eqref{oo:eq:FOCE} gives
\[
 \frac{d}{dx}\{P(x)(c_m x-b(x))\}
 =\alpha(m-1)(1-c_{m-1})P(x)>0.
\]
The product tends to zero at zero. Since $P(x)\le1$, the margin
$c_m x-b(x)$ stays bounded away from zero near one. If the common branch
ends at ineligible rank one, then $h(x)\to1$ and
$\rho(x)\to1>\rho_0$ as $x\uparrow1$. Otherwise the branch ends at an
ineligible-only tail, so \eqref{oo:eq:terminal} gives $\mathcal E(x)\to0$ as
$x\uparrow1$. Then $(n-1)(\rho-c_m)=c_m-b(x)/x-\mathcal E(x)>0$ near one,
and $c_m>\rho_0$. In both cases $\rho>\rho_0$ near one. The
differential equation for $\rho-\rho_0$ preserves its sign on each
compact interior interval, which proves the bound.
\end{proof}

\Needspace{3\baselineskip}
\subsection{Final-open cutoff ordering}
\begin{lemma}\label{het:lem:co-ordering}
Suppose reverse hazard rate dominance \eqref{hex:eq:rhr-order} holds.
In every regular final-open continuation following
a proper eligible cap $0<x<1$, the cutoff against ineligible bidders satisfies
\[
g_x(z)>z\qquad(0<z<x).
\]
Consequently $G_{\Eg}^{\CO}>G_{\Eg}^*$ in every regular $\CO$ equilibrium.
\end{lemma}
\begin{proof}
There are $p=m-1\ge2$ remaining eligible bidders and $n$ ineligible bidders.
At a common bid $b$, let $\xi(b)$ and $\upsilon(b)$ be the inverse
values, and put $S=p+n-1$. Truncation preserves the eligible reverse
hazard rate. The first-order conditions give
\begin{align*}
\xi'&=\frac{n/(\upsilon-b)-(n-1)/(\xi-b)}
                 {S\ell_{\Eg}(\xi)},\\
\upsilon'&=\frac{p/(\xi-b)-(p-1)/(\upsilon-b)}
                 {S\ell_{\Ng}(\upsilon)}.
\end{align*}
On the diagonal $\xi=\upsilon=v$,
\[
(\xi-\upsilon)'=
\frac{1/\ell_{\Eg}(v)-1/\ell_{\Ng}(v)}{S(v-b)}\ge0.
\]
By Appendix~\ref{app:one-group}, the common branch reaches $\xi_T=x$.
At a common top, $\upsilon_T=1>x$. At an ineligible-only junction,
\eqref{oo:eq:terminal} gives $n x-(n-1)\upsilon_T-b_T=0$.
The ineligible type $\upsilon_T$ bids below value, so
$\upsilon_T-x=(\upsilon_T-b_T)/n>0$.

It follows that $\Delta=\xi-\upsilon<0$ near the terminal bid.
To extend the inequality backward, write $D(b,\xi,\upsilon)$ for the
difference of the two right-hand sides above. On any compact interior
interval, $D$ is continuously differentiable in its value arguments
between $(\xi,\upsilon)$ and $(\upsilon,\upsilon)$, since both values
exceed $b$. Thus
$\Delta'=d(b)\Delta+D(b,\upsilon,\upsilon)$ with $d$ bounded and the
last term nonnegative by reverse hazard rate dominance. Multiplying by
the positive integrating factor shows that a nonnegative $\Delta$ at
any earlier bid would remain nonnegative thereafter. Hence
$g_x(z)>z$ for $0<z<x$.

The eligible leader receives an object both under $\CO$ and in the
constrained-efficient allocation, so the eligible group's gross-value difference
is
\[
G_{\Eg}^{\CO}-G_{\Eg}^*
=\E\!\left[X^{(2)}\{F_{\Ng}(g_{X^{(1)}}(X^{(2)}))^n-F_{\Ng}(X^{(2)})^n\}\right]>0.
\]
Positive interior densities and the strict cutoff inequality give
strictness.
\end{proof}

\subsection{Information and allocation losses}\label{app:heterogeneous}
Fix a regular equilibrium under each order and use the notation of
\autoref{sec:static-info}. The identity $\mu(x)=\beta_m^{\Eg}(x)$ follows from
$\Prb(X^{(2)}\le z\mid X^{(1)}=x)=[F_{\Eg}(z)/F_{\Eg}(x)]^{m-1}$.
By \autoref{het:lem:oc-coverage}, the open-first cutoff covers every interior eligible value.

\begin{proof}[Proof of part~(i) of \autoref{thm:masking-decomposition}]
We also establish the information-loss formula
\begin{equation}\label{het:eq:hetero-J}
\overline{J}=\E\!\left[\int_{\beta_m^{\Eg}(X^{(2)})}^{X^{(2)}}(X^{(2)}-y)\,dF_Y(y)\right].
\end{equation}

In \autoref{sec:static-info}, we prove optimality of $\mu(x)$ and nonnegativity
of $T(x,t)$. Strict convexity gives $J(x)>0$ by Jensen's inequality. For either direction of
the cutoff error, the cutoff integrals give $W^*-W^{\OC}=\overline{J}+\overline{T}^{\OC}$
and $W^*-W^{\CO}=\overline{D}$. Subtracting proves part~(i).

Fix $X^{(1)}=x$. Write $H$ for the conditional distribution of $X^{(2)}$ and
$M(z)=\E[X^{(2)}\mid X^{(1)}=x,X^{(2)}\le z]=\beta_m^{\Eg}(z)$. Differentiating
$H(z)M(z)=\int_0^z w\,dH(w)$ gives $H M'=H'(z-M)$.
Hence $(H\Psi(M))'=H'[\Psi(M)+\Psi'(M)(z-M)]$.
Integrate from zero to $x$ and use $M(x)=\mu(x)$, $H(x)=1$.
Subtracting the result from $\E[\Psi(X^{(2)})\mid X^{(1)}=x]$ expresses $J(x)$ as the
conditional expectation of
$\Psi(z)-\Psi(M(z))-\Psi'(M(z))(z-M(z))=\int_{M(z)}^z(z-w)\,dF_Y(w)$
at $z=X^{(2)}$, since $\Psi'=F_Y$. Averaging over $X^{(1)}$ proves \eqref{het:eq:hetero-J}.

\end{proof}

\begin{proof}[Proof of part~(ii) of \autoref{thm:masking-decomposition}]
Under reverse hazard rate dominance, \autoref{het:lem:co-ordering} gives both
$g_x(z)>z$ for $0<z<x<1$ and $G_{\Eg}^{\CO}>G_{\Eg}^*$.
\end{proof}

\section{Total Efficiency}\label{sec:general-technical}
We prove parts~(i) and~(ii) of \autoref{thm:allocative-consequences}.
All inequalities below hold in every regular equilibrium.
Log-concavity of $F_g$ is equivalent to $rQ_g'(r)$ being nondecreasing.

\subsection{Rank growth}

To bound strategic distortion, fix a revealed eligible cap $x$. Let $b_x(z)$
be a remaining eligible bidder's bid at value $z$ and $g_x(z)$ the value at
which an ineligible bidder makes the same bid. Put
\[
s_x(z):=z-b_x(z),
\qquad
 t_x(z):=\frac{d\log F_{\Ng}(g_x(z))}{d\log F_{\Eg}(z)}.
\]
For the rank cap $c=F_{\Eg}(x)$ and rank $r=F_{\Eg}(z)$, write
$\Gamma_c(r):=F_{\Ng}(g_{Q_{\Eg}(c)}(Q_{\Eg}(r)))$ for the same cutoff in ranks.

\begin{lemma}\label{lem:rank-growth-identity}
At any eligible cap $0<x\le1$, for $0<z<x$ on the common bid branch,
\begin{equation}\label{eq:exact-rank-distortion}
 g_x(z)-z
 =s_x(z)\,
 \frac{t_x(z)-1}{(m-1)+(n-1)t_x(z)}.
\end{equation}
If reverse hazard rate dominance \eqref{hex:eq:rhr-order} holds, then
$t_x(z)\ge1$, $\Gamma_c(r)/r$ is nondecreasing on $(0,c]$, and
\begin{equation}\label{eq:distribution-free-shading}
z-b_x(z)\le z-\beta_{m+n-1}^{\Eg}(z),
\qquad
g_x(z)-z<\frac{z-\beta_{m+n-1}^{\Eg}(z)}{n-1}.
\end{equation}
Under the same condition, for $0<z<x<1$, the cutoff also satisfies
\begin{equation}\label{eq:ineligible-cutoff-bounds}
0<g_x(z)-z
\le \frac{g_x(z)-\beta_n^{\Ng}(g_x(z))}{n}
\le \frac{z-\beta_n^{\Ng}(z)}{n-1}.
\end{equation}
\end{lemma}

\begin{proof}
Let $s=s_x(z)$ and $t=t_x(z)$. The two first-order conditions give
\[
b_x'(z)=s\ell_{\Eg}(z)(m-2+nt)
=\{s+g_x(z)-z\}\ell_{\Eg}(z)\{m-1+(n-1)t\}.
\]
Rearranging gives \eqref{eq:exact-rank-distortion}. Under reverse hazard
rate dominance, \autoref{het:lem:co-ordering} gives $g_x(z)>z$ for $x<1$.
At $x=1$, an ineligible-only tail would give $n(\upsilon_T-1)=
\upsilon_T-b_T>0$, which is impossible. Thus both terminal ranks equal
one. If the tied values satisfied $\xi>\upsilon$ at any interior bid,
the integrating factor in the proof of \autoref{het:lem:co-ordering}
would keep this inequality strict up to every later interior bid.
Then $r=F_\Eg(\xi)>F_\Ng(\upsilon)=u$ since dominance implies
$F_\Eg\ge F_\Ng$. But \eqref{oo:eq:inverse} gives
$(\log(r/u))'=(E-N)/((\upsilon-b)L)>0$ while $\xi>\upsilon$,
contradicting $r_T=u_T=1$. Hence $g_1(z)\ge z$.
Since $s_x(z)>0$ and the denominator in \eqref{eq:exact-rank-distortion}
is positive, $t_x\ge1$. It follows that
$d\log(\Gamma_c(r)/r)/d\log r=t_x-1\ge0$ in the interior. Continuity
extends monotonicity to $r=c$.

The eligible winning probability along the common branch is proportional to
\[
P_x(z)=F_{\Eg}(z)^{m-2}F_{\Ng}(g_x(z))^n.
\]
For $t<z$, monotonicity of $\Gamma_c(r)/r$ implies
\[
\frac{F_{\Ng}(g_x(t))}{F_{\Ng}(g_x(z))}\le\frac{F_{\Eg}(t)}{F_{\Eg}(z)}.
\]
The envelope identity therefore yields
\[
s_x(z)=\frac{\int_0^zP_x(t)\,dt}{P_x(z)}
\le
\int_0^z\left(\frac{F_{\Eg}(t)}{F_{\Eg}(z)}\right)^{m+n-2}dt
=z-\beta_{m+n-1}^{\Eg}(z).
\]
\Needspace{2\baselineskip}
Since $(t_x-1)/\{m-1+(n-1)t_x\}<1/(n-1)$, the second bound follows from
\eqref{eq:exact-rank-distortion}.

For the remaining bounds, fix $0<z<x<1$ and write $y=g_x(z)$.
By \autoref{het:lem:co-ordering}, $y>z$ and the matching bid lies
on the common support. Put
$L_{n-1}(w)=w-\beta_n^{\Ng}(w)$.
The eligible slack in \eqref{oo:eq:inverse} and
\autoref{lem:ordinary-lower} give
\[
n(y-z)\le y-b_{\Ng}(y)\le L_{n-1}(y).
\]
Splitting the integral representation at $z$, we obtain
\[
L_{n-1}(y)
=\int_0^y
 \left(\frac{F_{\Ng}(t)}{F_{\Ng}(y)}\right)^{n-1}dt
\le L_{n-1}(z)+(y-z)
\le L_{n-1}(z)+\frac{L_{n-1}(y)}{n}.
\]
Rearranging gives
$L_{n-1}(y)/n\le L_{n-1}(z)/(n-1)$, proving
\eqref{eq:ineligible-cutoff-bounds}.
\end{proof}

\subsection{Efficiency with a common distribution}\label{app:logconcave-proof}

We prove the balanced case. The common log-concave case with $n>m$ follows from part~(ii) in \autoref{het:sec:logconcave-majority}.

Let $Q=F^{-1}$. For a set-aside-first continuation with cap $x$, put
$c=F(x)$, $r=F(z)$ and $\chi_c(r)=\Gamma_c(r)/r=F(g_x(z))/F(z)$.
For $k\ge2$, define the \emph{bid-rank cutoff}
$a_k(v)=F(\beta_k^F(Q(v)))/v\in(0,1)$, and put
$\Delta_Q(v,a)=Q(v)-Q(av)$ for $0<a,v<1$.

\begin{lemma}\label{lem:common-measure}
For $0<r<u<1$, let
$L(r,u):=\operatorname{Leb}\{c\in(r,1):r\chi_c(r)\ge u\}$, where
$\operatorname{Leb}$ is Lebesgue measure over cap ranks. Then
$\nu_F(v,a):=L(av,v)/[a(1-v)]\in[0,1]$, and
\begin{align}
\frac{\overline{D}}{m(m-1)n}
&=\int_0^1 v^{m+n-2}(1-v)
\int_0^1 \Delta_Q(v,a)a^{m-1}\nu_F(v,a)\,da\,dv,\label{eq:common-measure-D}\\
\frac{\overline{J}}{m(m-1)n}
&=\int_0^1 v^{m+n-2}(1-v)
\int_{a_m(v)}^1 \Delta_Q(v,a)a^{n-1}\,da\,dv.\label{eq:common-measure-J}
\end{align}
Moreover, $\nu_F(v,a)>0$ implies $a>a_n(v)$.
\end{lemma}

\begin{proof}
The pair $(F(X^{(2)}),F(X^{(1)}))$ has joint density
$m(m-1)r^{m-2}$ on $0<r<c<1$. Conditional on $(F(X^{(2)}),F(X^{(1)}))=(r,c)$, the strategic loss equals
\[
\int_r^{r\chi_c(r)}\{Q(u)-Q(r)\}\,n u^{n-1}\,du.
\]
Integrating first over $c$ gives the factor $L(r,u)$ by Tonelli's theorem.
The substitution $r=av$, $u=v$ has Jacobian $v$ and gives \eqref{eq:common-measure-D}.
\autoref{het:lem:co-ordering} excludes an eligible-only upper tail, so
the cutoff is not clipped below the cap. If $r\chi_c(r)\ge u$,
monotonicity of $\chi_c$ (\autoref{lem:rank-growth-identity}) gives $\chi_c(c)\ge u/r$, while $c\chi_c(c)\le1$. Hence $c\le r/u$. The admissible cap set therefore has length at most $r/u-r=a(1-v)$, so $\nu_F\le1$.

By \eqref{het:eq:hetero-J}, the information loss at residual rank $v$ is
$n\int_{va_m(v)}^v\{Q(v)-Q(u)\}u^{n-1}\,du$, and the density of $F(X^{(2)})$ at $v$ is $m(m-1)v^{m-2}(1-v)$. Substituting $u=av$
gives \eqref{eq:common-measure-J}. Finally, if $\nu_F(v,a)>0$, some proper
cap $c>av$ has $\Gamma_c(av)\ge v$. The eligible bid at $av$ therefore
weakly exceeds the ineligible bid at $v$, which is at least
$\beta_n^F(Q(v))$ by \autoref{lem:ordinary-lower}. The eligible bid is
strictly below $Q(av)$, so $Q(av)>Q(va_n(v))$ and $a>a_n(v)$.
\end{proof}

\begin{proof}[Balanced case in part~(i) of \autoref{thm:allocative-consequences}]
For $n=m$, put $r_*(v)=F(\beta_m^F(Q(v)))$. The two integrals in \autoref{lem:common-measure} have the same value gap and the same power of $a$. Since $\nu_F(v,a)\le1$ and vanishes below $a_n(v)=a_m(v)$, $\overline D\le\overline J$.

To prove strictness, we establish a gap that is uniform over caps. Write $\widetilde b_c(r):=b_{Q(c)}(Q(r))$ for the eligible bid in rank coordinates. The final-open envelope and $\Gamma_c(t)\ge t$ give, for every proper cap $0<r\le c<1$,
\[
Q(r)-\widetilde b_c(r)
=\frac{\int_0^r t^{m-2}\Gamma_c(t)^nQ'(t)\,dt}{r^{m-2}\Gamma_c(r)^n}
\ge\underline\sigma(r):=
\frac{\int_0^r t^{m+n-2}Q'(t)\,dt}{r^{m-2}}>0.
\]
If $r<v\le \Gamma_c(r)$ contributes to loss, monotonicity of ineligible bids and the lower bound on their bids imply
\[
Q(r)-\underline\sigma(r)\ge B_n(v),\qquad B_n(v):=\beta_n^F(Q(v)).
\]
At $r=r_*(v)$, however, $Q(r_*(v))=B_m(v)=B_n(v)$, so the last inequality fails strictly. Continuity excludes a nonempty interval just above $r_*(v)$ from strategic support, uniformly over caps. On that interval the information integrand is strictly positive. Integrating proves $\overline{D}<\overline{J}$, and the welfare conclusion follows from \eqref{eq:main-accounting}.
\end{proof}

\subsection{Different distributions}\label{app:efficiency-different}\label{het:sec:logconcave-majority}

\begin{proof}[Proof of part~(ii) of \autoref{thm:allocative-consequences}]
Suppose $n>m\ge3$, reverse hazard rate dominance holds, and $F_{\Ng}$ is
log-concave. Fix $0<z<x<1$, write $y=g_x(z)$, and set
$L_k(w)=w-\beta_{k+1}^{\Ng}(w)=\int_0^w[F_{\Ng}(t)/F_{\Ng}(w)]^k\,dt$.
By \autoref{lem:rank-growth-identity},
\[
0<y-z\le\frac{L_{n-1}(z)}{n-1}.
\]

Write $\kappa=n\ell_{\Ng}(z)$, $A=\kappa L_{n-1}(z)$, and
$B=\kappa L_{m-1}(z)$. We compare the loss from choosing the runner-up
with $Y>z$ to the information-loss contribution
$j(z)=\int_{\mu(z)}^z(z-w)\,dF_Y(w)$ in \eqref{het:eq:hetero-J}.
For $w\ge z$, log-concavity gives
$F_Y'(w)\le\kappa F_Y(z)e^{\kappa(w-z)}$. The cutoff bound therefore gives
\[
 \frac{\kappa}{F_Y(z)}\int_z^y(w-z)\,dF_Y(w)
 \le \int_0^{A/(n-1)}s e^s\,ds.
\]
For $w\le z$, reverse hazard rate dominance gives
$F_{\Eg}(w)/F_{\Eg}(z)\ge F_{\Ng}(w)/F_{\Ng}(z)$, so
$z-\mu(z)\ge B/\kappa$. To bound $j(z)$ from below, write
$w(t)=F_Y^{-1}(F_Y(z)e^{-t})$ and $p(t)=\kappa(z-w(t))$ for $t\ge0$.
Then $p(0)=0$ and $p'(t)=\ell_{\Ng}(z)/\ell_{\Ng}(w(t))$ is positive,
at most one, and nonincreasing. Put $c=(n-1)/n$ and $b=(m-1)/n$.
Changing variables in the integrals defining $A$ and $B$ gives
\[
 A=\int_0^\infty e^{-ct}p'(t)\,dt,\qquad
 B=\int_0^\infty e^{-bt}p'(t)\,dt.
\]
Thus $A\le B$ and $A\le1/c\le4/3$. If $T$ is exponential with rate $b$,
integration by parts gives $B=\E[p(T)]\le p(1/b)$ by concavity.
There is a unique $s$ with $p(s)=B$, and $B\le s\le1/b$ since $p'\le1$.

Integrating only over $[z-B/\kappa,z]$ and using
$p(t)\ge Bt/s$ for $0\le t\le s$, we obtain
\[
 \frac{\kappa j(z)}{F_Y(z)}\ge \int_0^s p(t)e^{-t}\,dt
 \ge \frac{B}{s} I(s),\qquad I(s)=\int_0^s t e^{-t}\,dt .
\]
Here $I(s)\ge I(1)\min\{s^2,1\}$ by the substitution $t=su$ for $s\le1$
and monotonicity for $s\ge1$. Since $I(1)=1-2/e>1/4$, the last bound
exceeds $A\min\{A,2/n\}/4\ge 3A^2/(8n)$, using $B\ge A$,
$B\le s\le1/b$, $b\ge2/n$, and $A\le4/3$. In contrast,
\[
 \int_0^{A/(n-1)}t e^t\,dt
 \le \frac{e^{4/9}A^2}{2(n-1)^2}<\frac{3A^2}{8n},
\]
since $n/(n-1)^2\le4/9$ and $16e^{4/9}<27$.
Thus distortion is strictly smaller than $j(z)$ at each $(x,z)$.
Averaging gives $\overline D<\overline J$, proving part~(ii) by
\eqref{eq:main-accounting}. With common log-concave distributions the
ordering holds with equality, which proves part~(i) for $n>m$.
\end{proof}

\begin{remark}
Suppose $n>m$ and reverse hazard rate dominance holds. Write
$L_{n-1}(w)=w-\beta_n^{\Ng}(w)$. For each $0<z<1$, let $\bar g(z)$ be
the largest $w\in[z,1]$ satisfying
\[
 n(w-z)\le L_{n-1}(w),\qquad
 w-z\le\frac{z-\beta_{m+n-1}^{\Eg}(z)}{n-1}.
\]
The feasible set is closed and contains $z$. Its maximum is measurable
in $z$ because, along any sequence $z_j\to z$ in $(0,1)$, each limit point of
feasible $w_j$ is feasible at $z$, so $\bar g$ is upper semicontinuous.
\autoref{lem:rank-growth-identity} gives $z<g_x(z)\le \bar g(z)$ for $z<x<1$
under these hypotheses alone. Hence
$\E[\int_{X^{(2)}}^{\bar g(X^{(2)})}(w-X^{(2)})\,dF_Y(w)]<\overline J$ suffices for
$W^{\CO}>W^{\OC}$ even when $F_{\Ng}$ is not log-concave.
\end{remark}

\section{Eligible-Group Gross Value}\label{app:power-proofs}

To prove part~(iii) of \autoref{thm:allocative-consequences} for a common
distribution, we derive a sufficient condition on $Q$, verify it for power distributions,
and use that comparison for every distribution with nondecreasing elasticity.
Nondecreasing elasticity is equivalent to $rQ'(r)/Q(r)$ being nonincreasing.

\subsection{A primitive comparison}
For $u\in(0,1]$, write the symmetric first-price equilibrium bid in rank coordinates as $B_j(u)=\beta_j^F(Q(u))$. Put $a=m-1$ and
\begin{equation*}
I_p(u)=\int_0^1s^{p-1}\frac{Q(us)}{Q(u)}\,ds,
\qquad R_u=\left(\frac{I_{a+n}(u)}{I_a(u)}\right)^{1/n}\in(0,1).
\end{equation*}

\begin{proposition}\label{prop:primitive-minority}
If, for every $u\in(0,1)$,
\begin{equation}\label{eq:primitive-minority-cert}
(n-1)Q(uR_u)+B_n(uR_u)>nB_m(u),
\end{equation}
then $G_{\Eg}^{\CO}>G_{\Eg}^*>G_{\Eg}^{\OC}$ for any regular equilibria under the two orders.
\end{proposition}

\begin{proof}[Proof of \autoref{prop:primitive-minority}]
Fix the highest eligible rank $u$ and write $a=m-1$. The eligible runner-up's rank divided by $u$ has density $as^{a-1}$. Conditional on the eligible leader's rank $u$, the runner-up's expected contribution to eligible-group gross value under constrained efficiency is therefore
\[
Q(u)u^n a I_{a+n}(u).
\]
The corresponding contribution under open first is $B_m(u)\widehat h(u)^n$, where $\widehat h(u):=F(h(Q(u)))$ is the tied ineligible rank. Since $B_m(u)=aQ(u)I_a(u)$, the contribution under constrained efficiency is larger exactly when $\widehat h(u)/u<R_u$.

\autoref{het:lem:oc-slack} gives directly
\[
(n-1)Q(\widehat h(u))+B_n(\widehat h(u))\le nB_m(u).
\]
The left side strictly increases in $\widehat h(u)$. Condition~\eqref{eq:primitive-minority-cert} implies $\widehat h(u)<uR_u$. Integrating over the highest eligible rank proves $G_{\Eg}^*>G_{\Eg}^{\OC}$. The strict set-aside-first inequality follows from \autoref{thm:masking-decomposition}.
\end{proof}

\subsection{A power-distribution inequality}\label{subsec:power-scalar}

Suppose $n>m\ge3$ and $\alpha>0$. Write $\theta=1/\alpha$,
$a=m-1$, and $c=a+\theta$. Under $Q(u)=u^\theta$, the certificate reduces to
\begin{equation}\label{eq:power-Xi}
\Xi(\theta):=
\frac{(n-1)(n+\theta)c}{na(n+\theta-1)}
\left(\frac{c}{c+n}\right)^{\theta/n}>1.
\end{equation}
Indeed $I_p=1/(p+\theta)$, so $R_u^n=c/(c+n)$, while $B_j(u)=(j-1)Q(u)/(j-1+\theta)$.

\begin{proof}[Proof of \eqref{eq:power-Xi}]
Let $L_\Xi(\theta):=\log\Xi(\theta)$. Then $L_\Xi(0)=0$ and
\begin{equation*}
L_\Xi'(\theta)=\frac{2c+n-a}{c(c+n)}
-\frac1{(n+\theta)(n+\theta-1)}
-\frac1n\log\left(1+\frac nc\right).
\end{equation*}
Let $d=n-a-1\ge1$. Convexity of $t\mapsto1/(c+t)$ gives
\[
\frac1n\log(1+n/c)\le\frac12\left(\frac1c+\frac1{c+n}\right).
\]
Consequently
\[
L_\Xi'\ge\frac{2c+n-2a}{2c(c+n)}-\frac1{(c+d)(c+d+1)}
\ge\frac n{2c(c+n)}-\frac1{(c+d)(c+d+1)}>0.
\]
The final strict inequality follows from
\[
n(c+d)(c+d+1)-2c(c+n)
=(n-2)c^2+n(2d-1)c+nd(d+1)>0.
\]
Integrating $L_\Xi'>0$ from zero proves \eqref{eq:power-Xi} for every
$n>m\ge3$.

\end{proof}

\subsection{Nondecreasing elasticity}\label{gross:increasing-elasticity-proof}

We use the following estimate to compare a log-concave function with an exponential having the same integral.

\begin{lemma}\label{gross:point-plus-laplace}
Let $p:[0,\infty)\to(0,1]$ be continuously differentiable, strictly
decreasing, and log-concave, with $p(0)=1$ and
$A:=\int_0^\infty p(x)\,dx\in(0,\infty)$. For $d\ge0$ and
$0<z\le A/(1+A)$,
\[
p(z)+\int_0^\infty e^{-dx}p(z+x)\,dx
\ge e^{-z/A}\left(1+\frac{A}{1+dA}\right).
\]
\end{lemma}

\begin{proof}
Put $k=p(z)=e^{-v}$, $t=-(\log p)'(z)>0$, and $T=A-z>0$. The tangent to $\log p$ at $z$ gives $p(x)\le\min\{1,e^{-v+t(z-x)}\}$. It switches at $z-v/t\ge0$ because the tangent lies above $\log p(0)=0$. Integrating gives $A\le z+(1-v)/t$, whence $v/z\le t\le(1-v)/T$, $v<1$ and $v\le z/A$. Integrating the same bound up to $z$ gives the tail mass
\[
S=\int_z^\infty p(x)\,dx\ge T+(v+k-1)/t\ge kT/(1-v),
\]
using $v+k-1\ge0$. The functions $p(z+x)/k$ and $e^{-kx/S}$ have the same integral, start at one, and their log ratio is concave. Their difference can therefore change sign only from positive to negative. Weighting by $e^{-dx}$ gives $\int_0^\infty e^{-dx}p(z+x)\,dx\ge kS/(k+dS)$. This lower bound increases in $S$, so the claimed left side is at least $H(v)=e^{-v}[1+T/(1-v+dT)]$. For $0\le v\le z/A$,
\[
 e^vH'(v)=-1+\frac{T(v-dT)}{(1-v+dT)^2}
 \le-1+\frac{Tv}{(1-v)^2}\le-1+\frac{Az}{A-z}\le0.
\]
The last inequality uses $z\le A/(1+A)$. Substituting $z/A$ for $v$ in $H$ gives the claimed lower bound.

\end{proof}

\begin{proof}[Proof of part~(iii) of \autoref{thm:allocative-consequences}]
Fix the highest eligible rank $u\in(0,1)$. Put $a=m-1$, $b=n-1$, and define
\[
\varphi(x):=\frac{Q(ue^{-x})}{Q(u)},\qquad
A:=\int_0^\infty e^{-ax}\varphi(x)\,dx=I_a(u),\qquad
c:=\frac1A,\qquad \theta:=c-a.
\]
Nondecreasing elasticity makes $t\mapsto\log Q(e^t)$ concave. Thus $\varphi$ is log-concave and strictly decreasing from one. We have $A<1/a$, so $\theta>0$. The functions $\varphi(x)$ and $e^{-\theta x}$ have equal integrals weighted by $e^{-ax}$. Their log ratio is concave and starts at zero. The same single-crossing argument used above, now with the additional weight $e^{-nx}$, gives $I_{a+n}(u)\ge1/(c+n)$. Hence $z=-\log R_u\le z_0=\log(1+n/c)/n\le1/(c+1)=A/(1+A)$. For the last inequality, $\log(1+n/c)/n$ decreases in $n$. At $n=3$ the difference $3/(c+1)-\log(1+3/c)$ tends to zero at infinity and has derivative $3(1-c)/[(c+1)^2c(c+3)]\le0$ for $c\ge1$.

Apply \autoref{gross:point-plus-laplace} to
$p(x)=e^{-ax}\varphi(x)$ and $d=b-a\ge0$. It satisfies the lemma's
conditions, including $-(\log p)'\ge a>0$. Multiplying by $e^{az_0}$ gives
\[
\varphi(z_0)+\int_0^\infty e^{-bx}\varphi(z_0+x)\,dx
\ge e^{-\theta z_0}\left(1+\frac{1}{b+\theta}\right).
\]
The left side decreases in its evaluation point. Since $z\le z_0$, the same
lower bound applies at $z$. The symmetric first-price bidding formula in rank coordinates then gives
\begin{align*}
&\frac{(n-1)Q(uR_u)+B_n(uR_u)-nB_m(u)}{Q(u)}\\
&\quad=b\left(\varphi(z)+\int_0^\infty e^{-bx}\varphi(z+x)\,dx\right)-naA\\
&\quad\ge b e^{-\theta z_0}\left(1+\frac{1}{b+\theta}\right)
-\frac{na}{a+\theta}.
\end{align*}
The final expression is precisely the primitive-certificate gap for the
power quantile $r^\theta$. It is strictly positive for $n>m$ by the scalar
comparison in \autoref{subsec:power-scalar}. Therefore the certificate in
\autoref{prop:primitive-minority} holds for every $u$, which proves the
eligible-group gross-value ranking.
\end{proof}

\section{Eligible-Group Utility}\label{app:utility}
We derive the allocation and utility formulas for regular equilibria
and prove \autoref{thm:minority-utility}. For part~(ii) we use common
power distributions. In Appendix~\ref{uti:sec:uniform-revenue},
we derive expected revenue and the corresponding procurement payments
when both groups draw uniform values.

\subsection{Allocation probabilities and utility envelopes}

Write $r=F_{\Eg}(v)$ and use the cutoffs $g_x(v)$ and $h(x)$ from \autoref{sec:static-info}.

\begin{lemma}
\label{uti:prop:hetero-utility-envelope}
The interim eligible allocation probabilities satisfy
\begin{align}
 q^{\CO}(v)&=r^{m-1}+(m-1)r^{m-2}
     \int_v^1 f_{\Eg}(x)F_{\Ng}(g_x(v))^n\,dx,\label{uti:eq:utility-qco}\\
 q^{\OC}(v)&=r^{m-1}+(m-1)r^{m-2}
     \int_v^1 f_{\Eg}(x)F_{\Ng}(h(x))^n\,dx,\notag
\\
 q^*(v)&=r^{m-1}+(m-1)(1-r)r^{m-2}F_{\Ng}(v)^n.
 \label{uti:eq:utility-qstar}
\end{align}
For each allocation,
\begin{equation}\label{uti:eq:utility-envelope}
 U_{\Eg}^\sigma=m\int_0^1(1-F_{\Eg}(v))q^\sigma(v)\,dv.
\end{equation}
The common allocation term $r^{m-1}$ contributes
\[
 U_0=m\int_0^1(1-F_{\Eg}(v))F_{\Eg}(v)^{m-1}\,dv.
\]
If reverse hazard rate dominance \eqref{hex:eq:rhr-order} holds, then
$U_{\Eg}^{\CO}>U_{\Eg}^*$.
\end{lemma}
\begin{proof}
The eligible leader always receives an object. A lower eligible type
$v$ can receive the other object only if exactly one other eligible
bidder has a value $x$ above $v$. Conditional on that event, $\CO$ awards her an
object when the ineligible maximum is below $g_x(v)$, $\OC$ when it is
below $h(x)$, and constrained efficiency when it is below $v$.
Independence gives \eqref{uti:eq:utility-qco}--\eqref{uti:eq:utility-qstar}.
Any type can imitate another's strategy at every stage, which gives
Bayesian incentive compatibility. A zero type's utility is zero because
payments are nonnegative and bidding zero guarantees zero. The envelope
formula therefore gives
$u^\sigma(v)=\int_0^v q^\sigma(t)dt$. Integration over $F_{\Eg}$ gives
\eqref{uti:eq:utility-envelope}. Under reverse hazard rate dominance \eqref{hex:eq:rhr-order}, \autoref{het:lem:co-ordering} gives
$g_x(v)>v$ at every proper cap. Hence $q^{\CO}(v)>q^*(v)$ at every
interior type, and the utility inequality is strict. This also proves
part~(i) of \autoref{thm:minority-utility}.
\end{proof}

\subsection{A primitive certificate and utility rankings}\label{uti:sec:uniform-examples}
For this subsection, let the common distribution be $F(v)=v^\alpha$.
Write $\Delta^U_\sigma=U_{\Eg}^\sigma-U_0$, where
\[
 U_0=m\int_0^1(1-v^\alpha)v^{\alpha(m-1)}\,dv
 =\frac{m\alpha}{[1+\alpha(m-1)](1+\alpha m)}.
\]
Put
\[
 A=\alpha(m-1),\quad B=\alpha n,\quad H=A+B,\quad C=H+\alpha,
 \quad k=\alpha(m-2).
\]
Let $\rho_0$ be the cutoff coefficient in \autoref{lem:oc-power-lower}.
Define the positive primitive constants
\begin{align*}
 E_{\alpha,m,n}
 &=\frac{2m(m-1)\alpha^2}
 {[1+\alpha(m+n-2)][1+\alpha(m+n-1)][1+\alpha(m+n)]},\\
 C_{\alpha,m,n}
 &=mA\left\{\frac{1}{(k+1)(H+1)}
              -\frac{1}{(A+1)(C+1)}\right\},\\
 d_{\alpha,m,n}
 &=\frac{1}{(n-1)[1+\alpha(m+n-2)]}.
\end{align*}
By \eqref{uti:eq:utility-qstar} and \eqref{uti:eq:utility-envelope},
$\Delta^U_*=m(m-1)\int_0^1(1-v^\alpha)^2v^{\alpha(m+n-2)}\,dv=E_{\alpha,m,n}$.

\begin{proposition}
\label{uti:prop:utility-reverse-certificate}
Suppose $F_{\Eg}=F_{\Ng}=F$ with $F(v)=v^\alpha$ and $\alpha>0$.
Then any regular equilibria under the two orders satisfy
\[
 E_{\alpha,m,n}<\Delta^U_{\CO}
 \le(1+d_{\alpha,m,n})^B E_{\alpha,m,n},
 \qquad
 \Delta^U_{\OC}>\rho_0^B C_{\alpha,m,n}.
\]
Consequently the entirely primitive inequality
\[
 \rho_0^B C_{\alpha,m,n}>
 (1+d_{\alpha,m,n})^B E_{\alpha,m,n}
\]
implies $U_{\Eg}^{\OC}>U_{\Eg}^{\CO}>U_{\Eg}^*$.
\end{proposition}

\begin{proof}[Proof of \autoref{uti:prop:utility-reverse-certificate}]
By \autoref{uti:prop:hetero-utility-envelope},
$\Delta^U_{\CO}>\Delta^U_*=E_{\alpha,m,n}$. Since
$v-\beta_{m+n-1}^F(v)=v/[1+\alpha(m+n-2)]$ for $F(v)=v^\alpha$,
\eqref{eq:distribution-free-shading} gives
\[
 g_x(v)<(1+d_{\alpha,m,n})v.
\]
Substituting this into the interim allocation formula and integrating over the
eligible leader's value gives the upper bound on $\Delta^U_{\CO}$. Omitting clipping at the support endpoint only weakens the bound.

Under open first, put $\rho(x)=h(x)/x$. By \autoref{lem:oc-power-lower},
$\rho(x)>\rho_0$ at every interior $x$. Integrating the open-first allocation
probability in \autoref{uti:prop:hetero-utility-envelope} first over the
runner-up's value gives
\begin{equation}\label{uti:eq:oc-power-utility}
 \Delta^U_{\OC}
 =mA\int_0^1 \rho(x)^B
       \left\{\frac{x^H}{k+1}-\frac{x^C}{A+1}\right\}\,dx.
\end{equation}
The weight inside braces is positive on $(0,1)$, so
$\Delta^U_{\OC}>\rho_0^B C_{\alpha,m,n}$.
\end{proof}

\begin{proof}[Proof of part~(ii) of \autoref{thm:minority-utility}]
Suppose both groups have uniform values. For $(m,n)=(3,6)$,
$\beta_3^F(x)=2x/3$ and $\beta_6^F(y)=5y/6$, so
\autoref{het:lem:oc-slack} gives $35h(x)/6\le4x$ and hence
$h(x)\le(24/35)x$ in every regular $\OC$ equilibrium.
By \autoref{uti:prop:hetero-utility-envelope},
\[
U_{\Eg}^*=\frac14+6\int_0^1(1-v)^2v^7\,dv=\frac4{15}.
\]
Interchanging integrals gives
\begin{align*}
U_{\Eg}^{\OC}
&=\frac14+\int_0^1(3x^2-2x^3)h(x)^6\,dx\\
&\le\frac14+\frac2{15}\left(\frac{24}{35}\right)^6
<\frac4{15}=U_{\Eg}^*,
\end{align*}
where the strict inequality follows from $8(24/35)^6<1$.
Together with part~(i) of \autoref{thm:minority-utility}, this proves the lowest ranking.

For $(m,n)=(14,15)$, we have $\rho_0=363/392$, $C_{1,14,15}=43/870$,
$E_{1,14,15}=13/870$, and $1+d_{1,14,15}=393/392$.
The primitive bounds differ by
\[
\frac{43}{870}\left(\frac{363}{392}\right)^{15}
-\frac{13}{870}\left(\frac{393}{392}\right)^{15}>\frac{1}{12500}.
\]
We apply \autoref{uti:prop:utility-reverse-certificate}, and
part~(i) of \autoref{thm:minority-utility} gives the benchmark comparison.

Fix $(m,n)=(14,15)$ and vary the common power exponent $\alpha$.
At $\alpha=1/15$, \autoref{het:lem:oc-slack} gives
$h(x)\le(377/784)x$. Since $B=1$, substituting this bound in \eqref{uti:eq:oc-power-utility} gives
\[
\Delta^U_{\OC}\le\frac{377}{784}C_{1/15,14,15}
=\frac{26767}{28224}E_{1/15,14,15}<E_{1/15,14,15}.
\]
Thus $U_{\Eg}^{\OC}<U_{\Eg}^*$ at this exponent.

It remains to show that the intermediate ranking is attained. Fix an
eligible rank $r\in(0,1)$ and let $Q_\alpha(r)=r^{1/\alpha}$.
In \eqref{uti:eq:utility-qco}--\eqref{uti:eq:utility-qstar}, integrate
over the leader's rank $c=F(x)\in(r,1)$, so $f(x)\,dx=dc$.
By \supplementref{oo:lem:power-continuity}{Lemma~S.10}, the tied ineligible ranks
vary continuously with $\alpha$ at each $c$. Their $n$th powers are
bounded by one, so dominated convergence gives continuity of
$q^\sigma(Q_\alpha(r))$ under both orders. The benchmark probability
at rank $r$ is independent of $\alpha$. In \eqref{uti:eq:utility-envelope},
change variables to $v=Q_\alpha(r)$. Since $Q_\alpha'(r)\le15$
on $\alpha\in[1/15,1]$, dominated convergence gives continuity of
all three utilities.

Consequently
\[
R(\alpha):=
\frac{U_{\Eg}^{\OC}(\alpha)-U_{\Eg}^*(\alpha)}
{U_{\Eg}^{\CO}(\alpha)-U_{\Eg}^*(\alpha)}
\]
is continuous on $[1/15,1]$, with positive denominator by part~(i).
Since $R(1/15)<0$ and $R(1)>1$, some exponent satisfies $R(\alpha)=1/2$,
giving the middle ranking.
\end{proof}

\subsection{Revenue with uniform values}\label{uti:sec:uniform-revenue}
Suppose both groups draw uniform values. In either group, imitating any other type is feasible and a zero type earns zero. The envelope formula gives expected payment $\int_0^1(2v-1)q_i^\sigma(v)\,dv$ for bidder $i$. Summing gives $\mathrm{Rev}^\sigma=2W^\sigma-2$ since two objects are assigned. In procurement the agency spends $2-\mathrm{Rev}^\sigma$, so \autoref{thm:allocative-consequences}(i) gives lower expected payments under set-aside first when $n\ge m$.

\begin{singlespace}
\interlinepenalty=0\clubpenalty=0\widowpenalty=0
\bibliographystyle{abbrvnat}
\bibliography{auctions}
\end{singlespace}

\ifincludesupplement
\clearpage
\beginoanumbering
\setcounter{page}{1}
\renewcommand{\thepage}{S-\arabic{page}}
\phantomsection
\pdfbookmark[0]{Supplemental Appendix}{supplemental-appendix}
\makeatletter\def\sectionname{}\def\Hy@chapapp{section}\makeatother
\begin{center}
{\Large\bfseries Supplemental Appendix}\\[6pt]
{\large Should the Set-Aside Auction Come First?}\\[6pt]
David S. Ahn, Selman Erol, and M. Bumin Yenmez
\end{center}
\noindent In \autoref{supp:numerics}, we report computed equilibria and derive
the bidding functions in \autoref{ex:running}. We extend the gross-value
ranking to ordered power distributions in \autoref{subsec:ordered-powers}.
We prove \autoref{prop:direct-benchmark} in \autoref{supp:proof-direct}
and \autoref{thm:global-existence} in \autoref{supp:foundations}.

\section{Computed Equilibria for Two-Object Economies}\label{supp:numerics}

We define ineligible-group utility $U_{\Ng}^\sigma$ in the same way as
$U_{\Eg}^\sigma$ and write $\mathrm{Rev}^\sigma$ for \emph{revenue},
the expected total payment. Thus,
$W^\sigma=\mathrm{Rev}^\sigma+U_{\Eg}^\sigma+U_{\Ng}^\sigma$.

We do not use these computations in any proof. In
\autoref{tab:two-object-numerics}, we report outcomes for five uniform
economies with benchmark $\dCO$ and
$\beta_k=\beta_k^F$, $F(v)=v$. \citet{MarshallMeurerRichardStromquist1994}
compute equilibrium bids in asymmetric first-price auctions by solving the
inverse-bid equations backward from a candidate terminal bid.
Under set-aside first, we shoot
backward at $48$ Gauss--Legendre cap nodes and compute
$\widetilde b_C=\T_{m-1}\mathcal W$ (\autoref{oo:sec:prefix}). Under open first,
we shoot with willingness $\beta_{m-1},\beta_m$ using
the construction in \autoref{oo:sec:linear}. We stop the backward integration below $10^{-3}$, depending on rounding and
tolerances, and interpolate from there to zero. That interval has probability at
most $2\times10^{-6}$. We use this bound only for contributions to aggregate
outcomes. Terminal residuals are below
$10^{-15}$ and inverse bids are monotone. At each stage, both groups' sampled bid-grid deviation gains, including
continuation payoffs, are below $4\times10^{-7}$. Direct and envelope utilities
\eqref{uti:eq:utility-envelope} agree to $4\times10^{-7}$. With uniform
values, the envelope formula gives the exact identity
$\mathrm{Rev}=2W-2$ (Appendix~\ref{uti:sec:uniform-revenue}). The computed outcomes
satisfy this identity and $W=U_{\Eg}+U_{\Ng}+\mathrm{Rev}$ to within
$10^{-6}$. Refining quadrature and ODE tolerances changes no
displayed entry. Regular on-path outcomes are unique
(\autoref{thm:global-existence}(ii)).

At $(14,15)$, open-first utility exceeds set-aside-first utility by
$0.00069$, about $8.6$ times the certified lower bound.
The group also prefers open first at $(10,4)$, but prefers set-aside
first at $(3,4)$, $(5,6)$, and $(4,10)$.

\begin{table}[H]
\vspace{-4pt}\centering\normalsize
\setlength{\tabcolsep}{4pt}\renewcommand{\arraystretch}{0.92}
\setlength{\abovecaptionskip}{4pt}\setlength{\belowcaptionskip}{0pt}
\begin{tabular}{@{}lc cc cc cc cc@{}}
\toprule
& & \multicolumn{2}{c}{$W^{\CO}-W^{\OC}$} & \multicolumn{2}{c}{$G_{\Eg}^{\CO}-G_{\Eg}^{\OC}$} & \multicolumn{2}{c}{$U_{\Eg}^{\OC}-U_{\Eg}^{\CO}$} & \multicolumn{2}{c}{$\mathrm{Rev}^{\CO}-\mathrm{Rev}^{\OC}$}\\
\cmidrule(lr){3-4}\cmidrule(lr){5-6}\cmidrule(lr){7-8}\cmidrule(lr){9-10}
$(m,n)$ & $n/m$ & level & \% & level & \% & level & \% & level & \%\\
\midrule
$(3,4)$ & 1.33 & 0.0119 & 0.76 & 0.0695 & 8.1 & $-0.0086$ & $-3.00$ & 0.0237 & 2.08\\
$(5,6)$ & 1.20 & 0.0093 & 0.54 & 0.0749 & 7.6 & $-0.0024$ & $-1.24$ & 0.0185 & 1.30\\
$(14,15)$ & 1.07 & 0.0042 & 0.22 & 0.0721 & 6.3 & $+0.0007$ & $+0.85$ & 0.0083 & 0.47\\
$(4,10)$ & 2.50 & 0.0042 & 0.24 & 0.0482 & 5.6 & $-0.0049$ & $-2.36$ & 0.0084 & 0.59\\
$(10,4)$ & 0.40 & 0.0070 & 0.39 & 0.0470 & 3.5 & $+0.0067$ & $+4.28$ & 0.0141 & 0.88\\
\bottomrule
\end{tabular}
\caption{Computed equilibria under both orders, uniform values. Percentages are shares of $W^*$,
$G_{\Eg}^*$, $U_{\Eg}^{\CO}$, and $\dCO$'s revenue.}
\label{tab:two-object-numerics}
\end{table}

\subsection{Bidding functions in \autoref{ex:running}}\label{supp:running-bids}

For $m=3$, $n=4$, and uniform values, both open auctions admit exact
parametric bidding functions. The initial set-aside bid is also explicit.
The formulas below cover the full value supports and every positive
continuation cap.

\paragraph{Two parametric curves.}
At a common bid, let $\rho$ be the ratio of the ineligible bidder's
value to the eligible bidder's value. Put
\[
k=\frac{\sqrt{465}-9}{12},\qquad
\ell=\frac{\sqrt{465}-9}{18}.
\]
For an eligible bidder, define the normalized values
\begin{align*}
R_C(\rho)
&=\left(\frac{\rho+2}{k+2}\right)^{1/6}
  \left(\frac{\rho-1}{k-1}\right)^{1/30}
  \left(\frac{\rho}{k}\right)^{-4/5},
&&1<\rho\le k,\\
R_O(\rho)
&=\left(\frac{3\rho+4}{3\ell+4}\right)^{1/7}
  \left(\frac{18\rho-11}{18\ell-11}\right)^{13/154}
  \left(\frac{\rho}{\ell}\right)^{-8/11},
&&\frac{11}{18}<\rho\le\ell.
\end{align*}
The ineligible bidder's normalized value and the normalized common bid are then given by
\[
U_j(\rho)=\rho R_j(\rho),\qquad B_j(\rho)=q_j(\rho)R_j(\rho)
\quad(j\in\{C,O\}),
\]
where
\[
q_C(\rho)=\frac{5\rho}{2\rho+4},\qquad
q_O(\rho)=\frac{5\rho}{3\rho+4}.
\]
Each of $R_j,U_j,B_j$ increases strictly and extends continuously to
zero at the lower endpoint. The inverses below are therefore well
defined, including at zero. Evaluating a bid requires only inversion
of a scalar elementary function.

\paragraph{Open first.}
In the initial open auction, eligible and ineligible bidders use
\begin{align*}
b_{\Eg}^{\OC}(v)&=B_O\bigl(R_O^{-1}(v)\bigr),
&&0\le v\le1,\\
b_{\Ng}^{\OC}(y)&=
\begin{cases}
B_O\bigl(U_O^{-1}(y)\bigr),&0\le y\le\ell,\\[2pt]
\displaystyle\frac{3y}{4}
 +\left(\tau_O-\frac{3\ell}{4}\right)\left(\frac{\ell}{y}\right)^3,
 &\ell<y\le1,
\end{cases}
\end{align*}
where $\tau_O=B_O(\ell)=(25-\sqrt{465})/6$ is the highest eligible bid.
A positive winning bid $b\le\tau_O$ reveals the remaining eligible
cap $a=R_O(B_O^{-1}(b))$. An ineligible winner bidding above $\tau_O$
leaves that cap equal to one. The final set-aside bids are
\begin{align*}
\beta_2(v;a)&=\frac{\min\{v,a\}}2
&&\text{after an eligible winner},\\
\beta_3(v;a)&=\frac{2\min\{v,a\}}3
&&\text{after an ineligible winner}.
\end{align*}
These formulas also give optimal continuation bids for a deviator whose
value exceeds the inferred cap.

\paragraph{Set-aside first: the final open auction.}
After the first winner reveals value $0<x<1$, let
\[
\rho_x=\min\{k,1/x\},\qquad
\lambda_x=\frac{x}{R_C(\rho_x)},\qquad
y_x=x\rho_x,\qquad \tau_x=xq_C(\rho_x).
\]
Truncating the curve at $\rho_x$ and scaling all values and bids by
$\lambda_x$ gives
\begin{align*}
b_{\Eg}^{\CO}(v;x)
&=\lambda_x B_C\bigl(R_C^{-1}(v/\lambda_x)\bigr),
&&0\le v\le x,\\
b_{\Ng}^{\CO}(y;x)
&=\begin{cases}
\lambda_x B_C\bigl(U_C^{-1}(y/\lambda_x)\bigr),&0\le y\le y_x,\\[2pt]
\displaystyle\frac{3y}{4}
 +\left(\tau_x-\frac{3y_x}{4}\right)\left(\frac{y_x}{y}\right)^3,
 &y_x<y\le1.
\end{cases}
\end{align*}
When $x\le1/k$, the scale is $\lambda_x=x$ and $y_x=kx$.
When $x>1/k$, the ineligible support binds, so $y_x=1$ and there
is no tail. At $x=1$, put $y_1=1$ and $\tau_1=5/6$.
Both groups bid $5v/6$.

For completeness, an eligible deviator with $v>x$ optimizes over the
whole bid range. If $y_x=1$, she bids $\tau_x$. Otherwise define
$H_x(y)=3y+b_{\Ng}^{\CO}(y;x)$ for $y\in[y_x,1]$. Her optimal bid is
\[
b_{\Ng}^{\CO}(y^*;x),\qquad
y^*=H_x^{-1}\bigl(\min\{4v,H_x(1)\}\bigr).
\]
Indeed, her payoff increases throughout the common bid range, and its
derivative along the tail has the sign of $4v-H_x(y)$. The function
$H_x$ increases strictly and $H_x(y_x)=4x$.

\paragraph{Set-aside first: the initial auction.}
Define
\[
c=\frac1k=\frac{\sqrt{465}+9}{32},\qquad
\kappa=3(k-1)k^4,\qquad
P(v)=\frac58(v^2-v)+\frac5{16}\log(2v+1).
\]
The initial bid is
\begin{equation}\label{eq:running-initial-bid}
b_C(v)=
\begin{cases}
\displaystyle\frac{2v}{3}-\frac{2\kappa}{7}v^5,&0\le v\le c,\\[6pt]
\displaystyle\frac{2}{v^2}
 \left[\frac{2c}{7}+P(v)-P(c)\right],&c<v\le1.
\end{cases}
\end{equation}
The polynomial branch applies up to $c\simeq0.9551$. For values above $c$, the
upper endpoint of the ineligible value support binds in the continuation auction,
and we use the second formula.

\Needspace{6\baselineskip}
\paragraph{Verification.}
To obtain the curves, substitute $u=\rho r$ and $b=q(\rho)r$ into
\eqref{oo:eq:inverse}. The equations for $q$ reduce to
\begin{align*}
5\rho(\rho-1)q_C'
 &=6q_C^2-(2\rho+9)q_C+5\rho,\\*
6\rho(\rho-11/18)q_O'
 &=7q_O^2-(3\rho+23/3)q_O+5\rho.
\end{align*}
The stated rational functions satisfy these equations, with lower
limits $5/6$ and $11/21$, respectively. The remaining equations give
\begin{align*}
\frac{R_C'}{R_C}
 &=\frac{1}{6(\rho+2)}+\frac{1}{30(\rho-1)}-\frac{4}{5\rho},\\*
\frac{R_O'}{R_O}
 &=\frac{1}{7(\rho+4/3)}+\frac{13}{154(\rho-11/18)}-\frac{8}{11\rho}.
\end{align*}
Integration, normalized by $R_C(k)=R_O(\ell)=1$, yields the displayed
formulas. To check admissibility, substituting $q_C$ and $q_O$ gives
\[
 (E/r)_C=\frac{16-9\rho-6\rho^2}{2(\rho+2)},\qquad
 (E/r)_O=\frac{32-27\rho-27\rho^2}{3(3\rho+4)}.
\]
The numerators decrease to zero at $k$ and $\ell$, respectively.
On the two open intervals $(N-E)/r$ equals $5(\rho-1)$ and
$6(\rho-11/18)$, respectively, so $N>E>0$. Both rational bids
satisfy $q_j(\rho)<\rho$, giving $b<u$ and hence
$n(C(r)-b)=E+(n-1)(u-b)>0$. The rank equation
$R_j'/R_j=E/[\rho(N-E)]$ gives strictly increasing eligible values in
the interior. The ineligible values and bids increase as well since
$U_j=\rho R_j$, $B_j=q_jR_j$ and $q_j'>0$.
Truncating the $C$ curve when $u=1$ gives the alternative terminal
condition. At $x=1$, the symmetric first-price formula in
\autoref{sec:equilibrium-foundations} gives $5v/6$ with six uniform bidders. Thus \eqref{oo:eq:terminal} holds
at every cap. The tails satisfy \eqref{oo:eq:tail}, so the candidate bids form an equilibrium in
each open auction by \autoref{oo:lem:verify}. Use the
truncation and null-history beliefs specified in Appendix~\ref{oo:sec:open}.

In the final-open family the scale $\lambda_x$ increases with $x$:
it equals $x$ below $c=1/k$ and equals $x/R_C(1/x)$ above $c$.
At a fixed common bid $b$, $\rho=B_C^{-1}(b/\lambda_x)$ therefore
decreases. The tied values are $b/q_C(\rho)$ and $b\rho/q_C(\rho)$,
so the eligible value increases and the ineligible value decreases.
As $x\uparrow1$, $\rho_x\downarrow1$ and $q_C(1)=5/6$ by continuous
extension, giving the symmetric branch. At each cap the top
eligible type has willingness to win the initial set-aside
\[
\mathcal W(x)=x-(x-\tau_x)y_x^4
=\begin{cases}
x-\kappa x^5,&0<x\le c,\\[2pt]
\displaystyle\frac{5x}{2+4x},&c<x\le1.
\end{cases}
\]
The branches agree at $c$ by $6k^2+9k-16=0$. On the lower branch
$\mathcal W'(x)\ge1-15(k-1)>0$ since $k<16/15$. The upper branch
also has positive derivative. Thus willingness is continuous and strictly increasing, with
$\mathcal W(0)=0$ by continuous extension. By \autoref{oo:sec:prefix},
$b_C(v)=2v^{-2}\int_0^v t\mathcal W(t)\,dt$ for $v>0$.
Since $P'(v)=5v^2/(2+4v)$ and
$\int_0^c t\mathcal W(t)\,dt=2c/7$, integration gives
\eqref{eq:running-initial-bid}. We use these formulas to plot the bids in \autoref{fig:running-bids} without
solving differential equations numerically.

\clearpage
\section{Ordered Power Distributions}\label{subsec:ordered-powers}

Let $F_{\Eg}(v)=v^{\alpha_{\Eg}}$ and $F_{\Ng}(v)=v^{\alpha_{\Ng}}$ with
$\alpha_{\Ng}\ge\alpha_{\Eg}$, so that \eqref{hex:eq:rhr-order} holds, and
let $n>m$. Write $a=m-1$, $\theta=1/\alpha_{\Eg}$, $c=a+\theta$ and
$\rho=\alpha_{\Ng}/\alpha_{\Eg}\ge1$. The symmetric first-price equilibrium bids are
$\beta_m^{\Eg}(x)=(a/c)\,x$ and
$\beta_n^{\Ng}(y)=(n-1)\rho\,y/((n-1)\rho+\theta)$, so
\autoref{het:lem:oc-slack}, which holds for different distributions, gives in
every regular $\OC$ equilibrium
\[
\frac{h(x)}{x}\le\frac{na}{c}\,\frac{(n-1)\rho+\theta}{(n-1)(n\rho+\theta)}
\qquad(0<x<1).
\]
Conditional on $X^{(1)}=x$, the eligible runner-up's value has CDF $(z/x)^{a/\theta}$
on $[0,x]$, so the eligible-group gross value beyond $x$ is
$\E[X^{(2)}F_{\Ng}(X^{(2)})^n\mid X^{(1)}=x]=x^{1+n\alpha_{\Ng}}\,a/(c+n\rho)$ under constrained
efficiency and $\mu(x)F_{\Ng}(h(x))^n=(a/c)\,x\,h(x)^{n\alpha_{\Ng}}$
under open first. The former is larger exactly when
$h(x)/x<(c/(c+n\rho))^{\theta/(n\rho)}$, since $1/(n\alpha_{\Ng})=\theta/(n\rho)$.
It therefore suffices that
\[
\Xi_\rho:=\frac{(n-1)(n\rho+\theta)\,c}{na\,((n-1)\rho+\theta)}
\left(\frac{c}{c+n\rho}\right)^{\theta/(n\rho)}>1 .
\]
For fixed $a$, $n$ and $\theta$, both factors that depend on $\rho$ increase in
$\rho$: the derivative of $(n\rho+\theta)/((n-1)\rho+\theta)$ is
$\theta/((n-1)\rho+\theta)^2>0$, and
$(c/(c+n\rho))^{\theta/(n\rho)}=\exp\{-(\theta/c)\log(1+t)/t\}$ with
$t=n\rho/c$, where $\log(1+t)/t$ decreases. Hence
$\Xi_\rho\ge\Xi_1=\Xi(\theta)>1$ by \eqref{eq:power-Xi}. Integrating over $X^{(1)}$
gives $G_{\Eg}^*>G_{\Eg}^{\OC}$, and part~(ii) of
\autoref{thm:masking-decomposition} gives $G_{\Eg}^{\CO}>G_{\Eg}^*$. Thus
the eligible-group gross-value ranking $G_{\Eg}^{\CO}>G_{\Eg}^*>G_{\Eg}^{\OC}$ holds for ordered
power distributions with $n>m$, for any regular equilibria under the two orders.

\section{Direct Benchmark}\label{supp:proof-direct}

\begin{proof}[Proof of \autoref{prop:direct-benchmark}]
Each rule's allocation is monotone: increasing a winning report cannot make a bidder lose.

Away from ties, the critical prices are as follows. For eligible bidder $i$, let $X^{(1)}_{-i}$ and $X^{(2)}_{-i}$ be the two highest other eligible reports, and $Y$ the highest ineligible report. For ineligible bidder $i$, let $X^{(1)}$ and $X^{(2)}$ be the two highest eligible reports and $Y_{-i}$ the highest other ineligible report. Under $\dCO$, an eligible $i$ receives an object exactly when her report exceeds $\min\{X^{(1)}_{-i},\max\{Y,X^{(2)}_{-i}\}\}$, and an ineligible $i$ exactly when hers exceeds $\max\{X^{(2)},Y_{-i}\}$. Under $\dOC$, the threshold is $X^{(1)}_{-i}$ if $Y>X^{(1)}_{-i}$ and $X^{(2)}_{-i}$ otherwise for an eligible $i$, and $\max\{X^{(1)},Y_{-i}\}$ for an ineligible $i$. With tied rival reports, the fixed priority order still makes winning
monotone in the bidder's report. At the critical value itself, winning
and losing both give utility zero. Thus truthful reporting maximizes
utility and gives nonnegative utility at every profile.

With truthful reports, direct set-aside first selects the eligible leader
and the highest-valued remaining bidder, whose values are $X^{(1)}$ and
$\max\{Y,X^{(2)}\}$. This allocation maximizes welfare subject to the reservation.
The orders differ only on $X^{(1)}>Y>X^{(2)}$, where direct open first replaces $Y$
by $X^{(2)}$. The welfare difference on this event is $Y-X^{(2)}$ and the
additional eligible gross value under direct open first is $X^{(2)}$.
Both differences vanish elsewhere, giving the stated expectations.
The thresholds above give every eligible bidder a weakly lower
critical price and hence weakly higher utility under direct open first.
An eligible bidder $i$ gains strictly when $X^{(2)}_{-i}<Y<X^{(1)}_{-i}$ and
$v_i>X^{(2)}_{-i}$. By full support, the change of winners and this joint event
each have positive probability. This gives the strict expected welfare,
eligible-group gross-value, and eligible-group utility comparisons. Finally, the envelope formula
$u_i(v)=\int_0^v q_i(t)\,dt$ and the zero-type normalization give
$U_{\Eg}^{\dCO}=U_{\Eg}^*$.

\end{proof}

\section{Equilibrium Construction and Uniqueness}\label{supp:foundations}
We prove \autoref{thm:global-existence} using the bidding equations and terminal conditions in Appendix~\ref{oo:sec:open}.

\paragraph{Verifying a candidate equilibrium.}
For $u_T<1$, append the ineligible-only tail, writing $\widetilde b_\Ng(u)=b_\Ng( Q_\Ng(u))$,
\begin{equation}\label{oo:eq:tail}
\widetilde b_\Ng'(u)=\frac{n-1}{u}\{ Q_\Ng(u)-\widetilde b_\Ng(u)\},\qquad \widetilde b_\Ng(u_T)=b_T.
\end{equation}
The terminal surplus is positive by \autoref{oo:lem:rent}, applied from
the left. Integrating \eqref{oo:eq:tail} gives
\[
 u^{n-1}\widetilde b_\Ng(u)
 =u_T^{n-1}b_T+\int_{u_T}^{u}Q_\Ng(t)\,d(t^{n-1}).
\]
After division by $u^{n-1}$, the right side is a weighted average
strictly below $Q_\Ng(u)$ for every $u\ge u_T$. Thus the tail bid
increases strictly by \eqref{oo:eq:tail}.

\begin{lemma}\label{oo:lem:verify}
Let an admissible branch of \eqref{oo:eq:inverse} start at $(b,r,u)=(0,0,0)$, be
strictly increasing in both inverse ranks, and satisfy \eqref{oo:eq:terminal}. Its
inverses, the tail \eqref{oo:eq:tail} when $u_T<1$, and, when $q=1$, the final set-aside equilibrium of
\autoref{oo:lem:reserve} form a regular equilibrium of $OC^q$ at cap $a$.
\end{lemma}

\begin{proof}
\emph{Ineligible bidders.} They receive nothing after losing the open auction. By
\eqref{oo:eq:FOCN} the derivative of an ineligible deviation payoff has the sign of her
value minus $Q_\Ng(u(b))$ on the common branch. On the tail the derivative
of $(v-\widetilde b_\Ng(u))u^{n-1}$ is
$(n-1)u^{n-2}(v-Q_\Ng(u))$ by \eqref{oo:eq:tail}. Continuity at the
junction gives optimality across the full bid support.

\emph{Eligible bidders.} If $q=0$, the derivative on the common branch has the
sign of $v- Q_\Eg(r(b))$.
Let $q=1$. With $P$ the probability that all opponents bid below $b$, and
$\pi_\Eg,\pi_\Ng$ the densities of the highest opposing bid by its group, the
derivative of a type $v$'s optimized deviation payoff is
\[
-P+\pi_\Eg\{v-b-V_{p-1,q}(v;r(b))\}+\pi_\Ng\{v-b-V_{p,q}(v;r(b))\},
\]
with $\pi_\Eg/P=(p-1)r_b/r$ and $\pi_\Ng/P=nu_b/u$. At $v= Q_\Eg(r(b))$ it vanishes by
\eqref{oo:eq:FOCE}. For $v\ge  Q_\Eg(r(b))$ it still vanishes, by \eqref{oo:eq:high}. For
$v< Q_\Eg(r(b))$ it is nonpositive, because $v-V(v)$ is nondecreasing. So lower bids are
payoff-equivalent for higher types, and higher bids are unprofitable.

On the ineligible-only tail, an eligible type below the cap who bids $\widetilde b_\Ng(u)$ wins if and only if
all ineligible ranks are below $u$, and the derivative of her payoff has the sign of
\[
n\{v-V_{p,q}(v;a)\}-(n-1) Q_\Ng(u)-\widetilde b_\Ng(u)\le nC(a)-(n-1) Q_\Ng(u)-\widetilde b_\Ng(u).
\]
The right side is $E_T=0$ at the junction and strictly decreases in $u$ along the tail,
so entering the tail is unprofitable. When $q=1$, for an eligible type at or above the cap the displayed
inequality holds with equality by \eqref{oo:eq:high}, so the same conclusion applies.
For either group, bids above the maximal equilibrium bid only raise the price
of a certain win. When $q=0$,
this tail comparison is asserted only for $v\le Q_\Eg(a)$. A deviator above the
inferred cap instead optimizes over the whole bid range, including the tail.

When a final set-aside remains, an eligible bidder can use the optimal bid from
\autoref{oo:lem:reserve} at every value, including values above the inferred cap.

\end{proof}

\subsection{Constructing the open auction at each cap}\label{app:continuation-construction}

We construct a continuous family of solutions to \eqref{oo:eq:inverse}
that satisfy the terminal conditions \eqref{oo:eq:terminal}. At a common
bid, a higher cap will weakly raise the eligible inverse rank and weakly
lower the ineligible inverse rank. We call this a \emph{southeast-ordered}
family. We use this order to select branches across caps and pass from quantiles that are
linear near zero to general quantiles.

\subsubsection{Comparing branches}\label{oo:sec:order}

\begin{lemma}\label{oo:lem:competitive}
Write \eqref{oo:eq:inverse} as $(r_b,u_b)=(f_r,f_u)$. At admissible
states with $0<r,u<1$,
\begin{gather*}
\partial_uf_r=-\frac{nr\{C(r)-b\} Q_\Ng'(u)}{\{ Q_\Ng(u)-b\}^2L}<0,\\
\partial_rf_u=-\frac{pu\{(p-1)A'(r)E+nC'(r)N\}}{\{ Q_\Ng(u)-b\}L^2}<0.
\end{gather*}
On admissible coordinate segments, $f_r$ is strictly decreasing in $u$
and $f_u$ is strictly decreasing in $r$, up to rank one by continuity.
If two solutions at a common bid have $r_2>r_1$ and $u_2<u_1$, these
inequalities persist as the bid increases while both states are
admissible.
\end{lemma}

\begin{proof}
Differentiate \eqref{oo:eq:inverse} and use $L=pE+(n-1)N$.
The signs follow from $Q_\Ng',A',C'>0$ at interior ranks.
For fixed $r$, $f_r$ decreases strictly with $Q_\Ng(u)$, which is
continuous and strictly increasing up to one. For fixed $u$, $f_u$
decreases strictly with $r$ by the second formula on $0<r<1$ and
continuity at one. We compare the two states only along admissible coordinate segments. Such a segment stays admissible between admissible endpoints
because $Q_\Ng,A,C$ are increasing.

At a first interior contact with $r_2=r_1$ and $u_2<u_1$, we would have
$r_2'>r_1'$. At a contact with $u_2=u_1$ and $r_2>r_1$, we would have
$u_2'<u_1'$. Each sign precludes contact from the stated order.
Interior uniqueness excludes simultaneous interior contact. At an
admissible endpoint the same one-sided argument excludes contact in
just one rank, since the field is continuous there. To exclude
simultaneous endpoint contact when $q=1$, note that $f_r$ is locally
Lipschitz in $r$ uniformly near an admissible endpoint by
\autoref{oo:lem:reserve}. Since $f_r$ decreases in $u$, the difference
$D=r_2-r_1$ satisfies $D'\ge-KD$ near the putative contact for some
finite $K$. Thus $D$ stays positive. When $q=0$,
\[
 S\,r_b/r=n/(Q_\Ng(u)-b)-(n-1)/(Q_\Eg(r)-b).
\]
The right side is larger on branch 2, so $\log(r_2/r_1)$ increases
from a positive value and the eligible ranks cannot meet.
\end{proof}

\subsubsection{Solving for the terminal bid with linear lower tails}\label{oo:sec:linear}

Temporarily suppose both quantiles are smooth with positive derivatives on
their closed supports, with $ Q_\Eg(r)=\gamma_\Eg r$ and $ Q_\Ng(u)=\gamma_\Ng u$
near zero. The slopes and the lengths of these linear intervals may differ.
On the linear
interval, $C=c_0 Q_\Eg$ and $A=a_0 Q_\Eg$ with
\[
c_0=\frac{p-1}{p},\qquad a_0=\frac{p-2}{p-1}\quad(q=1),\qquad a_0=c_0=1\quad(q=0),
\]
by \eqref{oo:eq:Brec}, since $\T_{p-1}$ multiplies a linear function by $(p-1)/p$. Put
$H=(p-1)a_0+nc_0$ and $N_{\mathrm{tot}}=p+n=S+1$. Write $x= Q_\Eg(r)$ and $y= Q_\Ng(u)$
for tied values. Since $r Q_\Eg'(r)=x$ and $u Q_\Ng'(u)=y$ on these intervals,
the two slopes cancel from the value-coordinate equations. In normalized coordinates $\widetilde x=x/b$, $\widetilde y=y/b$ and time $\log b$,
\eqref{oo:eq:inverse} becomes the autonomous system
\[
\dot{\widetilde x}=\widetilde x\Bigl[\frac{\widehat E}{(\widetilde y-1)\widehat L}-1\Bigr],\qquad
\dot{\widetilde y}=\widetilde y\Bigl[\frac{\widehat N}{(\widetilde y-1)\widehat L}-1\Bigr],
\]
with $\widehat E=nc_0\widetilde x-(n-1)\widetilde y-1$, $\widehat N=p\widetilde y-(p-1)a_0\widetilde x-1$ and
$\widehat L=p\widehat E+(n-1)\widehat N$. Its unique interior fixed point is
$(\widetilde x_0,\widetilde y_0)=(N_{\mathrm{tot}}/H,N_{\mathrm{tot}}/S)$, and it is an admissible saddle. In the coordinates $\rho=y/x$ and
$z=c_0-b/x$, with time $\log x$, put $\mathcal E=E/x=z+(n-1)(c_0-\rho)$. Then
$d\rho/d\log x=\rho(S\rho-H)/\mathcal E$ vanishes on $\rho=\rho_0:=H/S$ for every $z$, so the Jacobian
at the fixed point $(\rho_0,z_0)$ is triangular, with $\lambda_+=S\rho_0/\mathcal E_0$. On $\rho=\rho_0$,
$N=E$ and $L/x=S\mathcal E$, so $dz/d\log x=c_0-S(\rho_0-c_0)-N_{\mathrm{tot}}z$. Hence $\lambda_-=-N_{\mathrm{tot}}<0$ and
$z_0=c_0-H/N_{\mathrm{tot}}$. Admissibility: $a_0\le c_0$ gives $H\le Sc_0$, so
$\widehat E(\widetilde x_0,\widetilde y_0)\ge N_{\mathrm{tot}}/S-1=1/S>0$, and $\mathcal E_0=\widehat E(\widetilde x_0,\widetilde y_0)/\widetilde x_0>0$, so $\lambda_+>0$. The one-dimensional unstable manifold consists of
\emph{lower-connected} solutions: after rescaling, values and bids converge to zero.
It has southeast and northwest branches. Reversing the second coordinate
makes the Jacobian's off-diagonal entries positive. The unstable eigenvector
then has coordinates of the same sign, and the velocity's variational equation
preserves these signs. Thus $\widetilde x$ increases and $\widetilde y$ decreases
on the southeast branch, with the reverse on the northwest branch. The unstable
manifold therefore gives, at any sufficiently small common bid, an arc
parameterized by $\widetilde x$ with $d\widetilde y/d\widetilde x<0$.

\begin{lemma}\label{oo:lem:rent}
On every admissible branch of \eqref{oo:eq:inverse} issuing from
$(0,0,0)$, an ineligible type $y= Q_\Ng(u)$ satisfies
\[
y-b\ge\frac y2 F_\Eg(y/2)^p F_\Ng(y/2)^{n-1}>0.
\]
Consequently $C(r)-b>\frac{n-1}{n}(y-b)$ and
$L\ge S\{C(r)-b\}>0$. For bids bounded away from zero these bounds keep the
denominators in \eqref{oo:eq:inverse} uniformly positive. They hold uniformly
along uniformly convergent strictly increasing approximations to both quantiles.
\end{lemma}

\begin{proof}
If $b<y/2$ the bound is immediate. Otherwise, for $s\le b$ the partial-branch
payoff $\phi_y(s)=(y-s)r(s)^pu(s)^{n-1}$ at cap one is nondecreasing, since
\eqref{oo:eq:FOCN} gives
$\phi_y'(s)/(r(s)^pu(s)^{n-1})=(y-Q_\Ng(u(s)))/(Q_\Ng(u(s))-s)\ge0$
for $0<s\le b$. At bid $y/2$, both inverse types have values above $y/2$,
so $\phi_y(y/2)\ge(y/2) F_\Eg(y/2)^p F_\Ng(y/2)^{n-1}$.
Since $r(b),u(b)\le1$, we have $\phi_y(b)\le y-b$. This proves the bound
at every cap using the unnormalized ranks. Continuity gives the same
weak lower bound for $y-b$ at any positive terminal bid. The other inequalities follow from $E>0$ and
the identity for $L$. Uniform convergence of both quantiles gives uniform
convergence of their inverse CDFs, so the bounds are uniform when $y$ is
bounded away from zero.
\end{proof}

\begin{lemma}\label{oo:lem:brackets}
For every target cap $a>0$, the lower-connected family has a northwest initial
condition that reaches $E=0$ below both the cap and ineligible rank one, and a
southeast initial condition that reaches $N=0$ first or reaches the cap with $E>0$ and
$u<1$. All initial states can be taken at a common, sufficiently small bid.
\end{lemma}

\begin{proof}
On the northwest branch $\widetilde x$ decreases and $\widetilde y$ increases. Before $\widehat E=0$ both are bounded, $\widetilde y-1$ is bounded away from zero, and $\widehat N$ increases. An infinite trajectory would converge to a stationary point or the boundary $\widehat E=0$. There is no second stationary point, and $\dot{\widetilde x}=-\widetilde x$ at that boundary excludes convergence in infinite time.

On the southeast branch $\widetilde x$ increases, $\widetilde y$ decreases, $\widehat E$ increases and $\widehat N$ decreases. Since $(p-1)a_0>0$, $\widehat N>0$ bounds $\widetilde x$. An infinite trajectory cannot approach an interior limit or a boundary with $\widehat N=0$ and $\widetilde y>1$, where $\dot{\widetilde y}=-\widetilde y$. If $\widetilde y\downarrow1$, $\dot{\widetilde x}$ becomes arbitrarily large, contradicting boundedness in infinite time. In finite time the same exit would give $y=b>0$ after rescaling, contrary to \autoref{oo:lem:rent}. Hence this branch reaches $\widehat N=0$ in finite time.

Scale the bid down so that both exits lie inside the linear intervals, with $r<a$ and $u<1$. Tracing back to a smaller common bid gives an arc between the brackets within those intervals.

\end{proof}

To select a branch continuously across caps, consider an eligible bidder's
optimized payoff $V_a(v)$ on a verified branch of $OC^q$. The top eligible
type's willingness to pay is
\begin{equation}\label{oo:eq:W}
\mathcal W(a):= Q_\Eg(a)-V_a( Q_\Eg(a))=C(a)-\{C(a)-b_T\}u_T^n.
\end{equation}
The top eligible type wins at $b_T$ with probability $u_T^n$. After losing she pays $C(a)$ in the final set-aside if $q=1$ by \eqref{oo:eq:high}, and receives nothing if $q=0$, when $C=Q_\Eg$.

\begin{lemma}\label{oo:lem:willing}
Under the smooth-quantile assumptions of this subsection, let a smooth
family of admissible branches have a tangent with $\partial_\theta r>0$
and $\partial_\theta u<0$ at an initial common bid. Let the branches, stopped by
\eqref{oo:eq:terminal}, cover an interval of caps. Then the cap and terminal bid
strictly increase with the southeast-order parameter, and $\mathcal W$ strictly increases with
the cap. At a switch between the two terminal regimes, the cap and the willingness have
matching one-sided derivatives.
\end{lemma}

\begin{proof}
Write $\xi=\partial_\theta r$ and $\eta=\partial_\theta u$ at a fixed bid.
In the variational equation for $(\xi,-\eta)$, the off-diagonal entries
are nonnegative by \autoref{oo:lem:competitive}. Both coordinates start
positive and each is bounded below by its initial value times the
exponential of the integral of its diagonal coefficient. These
coefficients stay bounded up to the endpoint by smoothness and the
surplus bound in \autoref{oo:lem:rent}. Hence $\xi>0$ and $\eta<0$
there as well. At an $E=0$ endpoint with $u<1$, $r_b=0$ and
$dE/db=-1-(n-1)Q_\Ng'(u)u_b<0$. At fixed bid,
$\partial_\theta E=nC'(r)\xi-(n-1)Q_\Ng'(u)\eta>0$.
The implicit function theorem gives $\partial_\theta b_T>0$ and
$a_\theta=\xi>0$. At fixed
bid, the $\theta$-derivative of $C(r)-\{C(r)-b\}u^n$ is
\[
C'(r)\xi(1-u^n)-n\{C(r)-b\}u^{n-1}\eta>0.
\]
Its derivative along the branch, $C'(r)r_b(1-u^n)+u^n-n\{C(r)-b\}u^{n-1}u_b$, vanishes at
$E=0$, because then $r_b=0$ and \eqref{oo:eq:FOCE} gives $n\{C-b\}u_b/u=1$. So the
endogenous terminal time contributes nothing. At a common top $u=1$,
$\partial_\theta b_T=-\eta/u_b>0$, $a_\theta=\xi-r_b\eta/u_b>0$, and $\mathcal W=b_T$. At $E=0,u=1$ the formulas
for the cap and the willingness agree, since $r_b=0$ and $1/u_b=n\{C-b\}$.

At a switch, extend the smooth quantiles just past rank one. Both
stopping conditions are transverse there, so locally the
terminal bid is the smaller of their two smooth hitting times, each
strictly increasing in $\theta$. This also orders the terminal bids
through the switch.
\end{proof}

\begin{lemma}\label{oo:prop:linear}
For two smooth quantiles with exact linear lower intervals, $OC^q$ has an equilibrium
at every cap. These can be selected in a continuous, southeast-ordered family, whose
willingness $\mathcal W$ is continuous and strictly increasing on positive caps.
\end{lemma}

\begin{proof}
Fix a cap, take the brackets of \autoref{oo:lem:brackets}, and vary the initial
condition continuously along the manifold arc between them. Continue each branch until
the first of $E=0$, $N=0$, $r=a$ and $u=1$. Every branch has a finite exit:
\autoref{oo:lem:rent} bounds the vector field from a fixed initial bid on and excludes
zero-surplus singularities, and it prevents $b\to1$ with both ranks below one.

The boundary derivatives in \autoref{oo:sec:open} give $E_b<0$ at
$E=0$ and $N_b<0$ at $N=0$. Simultaneous $E=N=0$ is impossible because $L>0$, and
simultaneous $N=0$, $u=1$ is impossible because $N\ge1-b>0$ there. Call an exit \emph{left}
if $E=0$ or $u=1$ occurs with $r<a$, and \emph{right} if $N=0$ occurs or the cap is reached
with $E>0$ and $u<1$. Every other exit satisfies \eqref{oo:eq:terminal}. Both classes
are open in the initial parameter, by transversality and positive rank derivatives at
the other exits. The parameter interval is connected and meets both classes, so it
contains an initial condition satisfying \eqref{oo:eq:terminal}.
By \autoref{oo:lem:verify}, the branch from this initial condition induces an
equilibrium.

At a small common bid, the branches are ordered along the unstable-manifold arc
independently of their starting bid. By \autoref{oo:lem:competitive}, this order
persists as the bid increases. At a valid endpoint $N_T>0$ by the boundary
inequalities above. At rank one, extend the smooth quantiles just past
the endpoint, where surplus is positive. The transverse stopping
conditions $E=0$ and $u=1$ give a continuous terminal bid locally,
including at a switch. The positive cap derivative in
\autoref{oo:lem:willing} then gives a continuous local inverse from
the cap to the branch parameter.

Two distinct branches in the ordered family cannot stop at the same
cap. If one stops first, its eligible rank is strictly larger at that
bid, so its ineligible rank is weakly smaller by southeast order.
It therefore has $u_T<1$ and strictly larger $E$ than the still
interior branch, contradicting $E_T=0$. If both stop at the same bid,
\eqref{oo:eq:terminal} fixes the same ineligible rank at the common cap.
The smooth field then gives backward uniqueness. Thus the local inverses
agree on overlaps. Their cap intervals cover $(0,1]$ by the fixed-cap
argument, so together they give a continuous inverse on $(0,1]$. Its
image is an interval of parameters, and $\mathcal W$ is strictly
increasing in the cap by \autoref{oo:lem:willing}.

\end{proof}

\subsubsection{General value distributions}\label{oo:sec:general}

Choose smooth strictly increasing quantiles $Q_{g,k}$ for each
$g\in\{\Eg,\Ng\}$, with the same endpoints, positive endpoint derivatives, and
an exact linear piece near zero, such that $Q_{g,k}\to Q_g$ uniformly on $[0,1]$
and in $C^1$ on compact subsets of $(0,1)$. The linear pieces may have different
slopes and lengths. Positive-slope endpoint interpolants followed by smoothing
give such approximations. Since each $\T_j$ has sup-norm one, the associated
$A_k,C_k$ converge uniformly to $A,C$. For $q=1$, their derivatives converge
locally uniformly away from zero by the derivative formula in \autoref{oo:lem:reserve}. In this case $A,C$
are locally Lipschitz up to rank one even when $ Q_\Eg'(1)$ is unbounded.

\begin{lemma}\label{oo:lem:noncollapse}
Fix $p,n,q$ in $OC^q$. For each group $g$, suppose $Q_{g,k}\to Q_g$
uniformly on $[0,1]$, with all distributions satisfying the assumptions
of \autoref{sec:environment}. For each $k$, consider any regular equilibrium
branch for $(Q_{\Eg,k},Q_{\Ng,k})$ that satisfies \eqref{oo:eq:terminal}. The bid of each fixed eligible rank
$r_0\in(0,1]$ is bounded away from zero uniformly over all
sufficiently large $k$, caps $a\ge r_0$, and such branches. The bid of each
fixed ineligible rank $u\in(0,1]$ is likewise bounded away
from zero, now uniformly over all caps $a\in(0,1]$.
\end{lemma}

\begin{proof}
\emph{Ineligible ranks.} \autoref{lem:ordinary-lower}
bounds the bid of rank $u>0$ from below by $(\T_{n-1}Q_{\Ng,k})(u)$,
at every cap of $OC^q$, including on the ineligible-only tail. Uniform convergence of the
quantiles makes this bound converge to $(\T_{n-1}Q_{\Ng})(u)>0$.

\emph{Eligible ranks.} Uniform convergence of $Q_{\Eg,k}$ gives
$C_k(r_0)\to C(r_0)>0$, since $C$ is either $Q_\Eg$ or
$\T_{p-1}Q_\Eg$. Choose $u_*>0$ with $Q_\Ng(u_*)<C(r_0)/2$.
Then $Q_{\Ng,k}(u_*)<C_k(r_0)/2$ for all sufficiently large $k$.
At the terminal state, $ Q_{\Ng,k}(u_T)\ge C_k(a)\ge C_k(r_0)$.
For $u_T<1$, $E_T=0$ gives
$n(Q_{\Ng,k}(u_T)-C_k(a))=Q_{\Ng,k}(u_T)-b_T>0$ by the terminal
surplus bound in \autoref{oo:lem:rent}. For $u_T=1$, use
$Q_{\Ng,k}(1)=1\ge C_k(a)$. Thus $u_T>u_*$.
Let $u_0$ be the ineligible rank tied with eligible rank $r_0$.
If $u_0<u_*$, follow the branch until it reaches $u_*$. While
$r\ge r_0$ and $u\le u_*$,
\[
\frac{d\log u}{d\log r}=\frac NE\le\frac pn,
\]
because $N\le p Q_{\Ng,k}(u)$ and $E>n\{C_k(r)- Q_{\Ng,k}(u)\}$.
The later eligible rank is at most one, so $u_0\ge u_*r_0^{p/n}$.
This also holds when $u_0\ge u_*$. Hence the eligible bid is at least
$(\T_{n-1} Q_{\Ng,k})(u_*r_0^{p/n})$, which converges to a positive number.
\end{proof}

\begin{lemma}\label{oo:prop:general}
For distributions as in \autoref{sec:environment}, with quantiles
$Q_\Eg$ and $Q_\Ng$, and for
$q\in\{0,1\}$, $p\ge q+2$, and $n\ge2$, $OC^q$ has a
continuous, southeast-ordered selection of regular equilibria over all caps
$a\in(0,1]$. Its willingness $\mathcal W$ is continuous and nondecreasing, with $\mathcal W(0):=0$ and
$0<\mathcal W(a)\le C(a)\le  Q_\Eg(a)$. 
\end{lemma}

\begin{proof}
\emph{Limits at a fixed cap.} For each pair $( Q_{\Eg,k}, Q_{\Ng,k})$, take the family of
\autoref{oo:prop:linear}. Its terminal bid $b_{T,k}$ at the given cap is bounded
away from zero by \autoref{oo:lem:noncollapse} and above by one. We pass to a
convergent subsequence. Parameterize each branch by $t=b/b_{T,k}\in[0,1]$. For $t$ bounded away from
zero, \autoref{oo:lem:rent} gives uniformly positive denominators and uniform derivative
bounds in \eqref{oo:eq:inverse}, and bids below value keep both inverse ranks away from
zero. The vector fields converge uniformly on these compact regions because
$ Q_{\Ng,k},A_k,C_k$ do. Arzel\`a--Ascoli and the integral form of the system give a limiting
branch, with $E,N\ge0$ and positive surplus margins up to the terminal state.
\autoref{oo:lem:noncollapse} gives equicontinuity of both inverse ranks at bid zero, so
the limit starts at $(0,0,0)$ rather than with a positive mass of types at a zero bid.
The uniform derivative bounds prevent jumps in the limiting inverse ranks, hence pooling of types at positive bids.

Condition \eqref{oo:eq:terminal} passes to the limit. An interior $u=1$ would give $N\ge1-b>0$ and push $u$ above one. An interior $r=a$ would make $r$ constant up to the endpoint, requiring $E=0$ on an interval where $nC(a)-(n-1)Q_\Ng(u)-b$ strictly decreases. The boundary derivatives in \autoref{oo:sec:open} likewise exclude an interior zero of either slack. Thus both inverse ranks are strictly increasing with continuous interior derivatives. If $u_T<1$, append the tail and apply \autoref{oo:lem:verify}, which also covers the common-top case.

\emph{One family over all caps.} Extract a diagonal subsequence on the
rational caps in $(0,1]$, including one. Southeast order and monotonicity of
$b_{T,k}$ and $\mathcal W_k$ pass to the limit. Approach each interior cap
from below and above along rational caps. At one, use the selected branch for
the upper limit. The fixed-cap estimates are uniform on compact intervals
of positive caps, so each subsequential limit is a verified branch, with
$r_+\ge r_-$, $u_+\le u_-$ and $b_T^+\ge b_T^-$.
If $b_T^+>b_T^-$, the $+$ branch would satisfy $r_+(b_T^-)\ge r_-(b_T^-)=a$ before its own
endpoint, which is impossible. So the terminal bids agree, and both eligible ranks equal
$a$ there. If $u_+<1$, then $E_+=0$, and $u_-\ge u_+$ with $E_-\ge0$ forces $u_-=u_+$. If
$u_+=1$, both equal one. The limit has positive terminal surplus by \autoref{oo:lem:rent}.
For $a<1$ or $q=1$, \autoref{oo:lem:backward-uniqueness} below then gives
the same branch. For the remaining case
$q=0$, $a=1$, put $x_\pm= Q_\Eg(r_\pm)$ and $y_\pm= Q_\Ng(u_\pm)$. Since
$A=C= Q_\Eg$, \eqref{oo:eq:inverse} gives
\[
\frac d{db}\log\frac{r_+}{r_-}
=\frac nS\left(\frac1{y_+-b}-\frac1{y_--b}\right)
+\frac{n-1}{S}\left(\frac1{x_--b}-\frac1{x_+-b}\right)\ge0.
\]
This nonnegative logarithm is nondecreasing and ends at zero, so $r_+=r_-$.
The displayed equality then forces $y_+=y_-$ and $u_+=u_-$.

The same comparison rules out a jump at a selected rational cap. Hence
the ordered limits agree at every cap, and the rational selection extends
continuously to all caps. Inverse ranks converge uniformly after the common bid interval is rescaled
to $[0,1]$, and terminal states converge. Strict monotonicity gives convergence
of forward bids, which the tail equation preserves beyond the common range.
The willingness is the continuous
extension of the nondecreasing $\mathcal W_k$, so it is nondecreasing. By \eqref{oo:eq:W} it lies
between the terminal bid, which is positive by \autoref{oo:lem:noncollapse}, and $C(a)$.
This gives the bounds and continuity at zero. The selection is jointly measurable in cap and bid. In the final
auction a type outside the inferred support can choose the smallest
optimal bid in $[0,1]$. For each rational $z\in[0,1]$, this bid is at
most $z$ exactly when the maximal payoff on $[0,z]$ equals that on
$[0,1]$. Both maxima are measurable as suprema over countable dense
sets, since payoffs are continuous in the bid. Thus the chosen bid and
the optimized payoff used in the preceding set-aside are measurable. \end{proof}

\begin{lemma}\label{oo:lem:backward-uniqueness}
Suppose $a<1$ or $q=1$. Let two solutions of \eqref{oo:eq:inverse} be
admissible on $(b_0,b_T)$, continuous up to $b_T$, and have the same
terminal state $(a,u_T)$ satisfying \eqref{oo:eq:terminal}. If
$0<b_T<Q_\Ng(u_T)$, the two solutions coincide on $(b_0,b_T]$.
\end{lemma}

\begin{proof}
Write $y_T=Q_\Ng(u_T)$. If $u_T=1$, then $y_T=1\ge A(a)$.
If $u_T<1$, then $E_T=0$ gives
$n(y_T-C(a))=y_T-b_T>0$, and $C(a)\ge A(a)$. Thus
$N_T=(p-1)(y_T-A(a))+y_T-b_T>0$ in both cases.

The ineligible rank increases strictly along each branch. Use it as the
independent variable on a common left neighborhood of $u_T$. The bid
and eligible rank then solve
\[
 \frac{db}{du}=\frac{(Q_\Ng(u)-b)L}{uN},\qquad
 \frac{dr}{du}=\frac{rE}{uN}.
\]
Near the terminal state $uN$ is bounded away from zero. For $a<1$,
$A$ and $C$ are continuously differentiable near $a$. For $q=1$,
their derivatives extend continuously to $a=1$ by
\autoref{oo:lem:reserve}. On a sufficiently small closed one-sided
box the displayed field is therefore bounded, continuous in $u$, and
uniformly Lipschitz in $(b,r)$. Only the value $Q_\Ng(u)$ enters
these coefficients. Integrating back from the common terminal data
$(b_T,a)$, the distance $d(u)$ between the two pairs satisfies
$d(u)\le K\int_u^{u_T}d(t)\,dt$ for some finite $K$. Gronwall's
inequality gives equality of the pairs near $u_T$. Inverting the bids
gives equality on a left neighborhood of $b_T$. At every earlier
interior bid the ranks are below one and the original field is locally
Lipschitz. Interior uniqueness extends equality to $(b_0,b_T]$.
\end{proof}

\subsection{Equilibria under the two selling orders}\label{oo:sec:prefix}

\begin{proof}[Proof of \autoref{thm:global-existence}(i)]
For open first use \autoref{oo:prop:general} with $(p,q)=(m,1)$.
For set-aside first, $(p,q)=(m-1,0)$ gives a cap-continuous family of final open auctions. Let $V_t(v)$ be a type $v$'s optimized payoff after an eligible winner of rank $t$ and $\mathcal W(t)=Q_\Eg(t)-V_t(Q_\Eg(t))$. Our selection makes $\mathcal W$ continuous and nondecreasing, with $\mathcal W(0)=0$ and $\mathcal W(t)>0$ for $t>0$. The initial bid $B(r)=(\T_p\mathcal W)(r)$ then satisfies $B(r)<\mathcal W(r)$ for $r>0$, since the average gives positive weight to values near zero. Hence $B'(r)=p(\mathcal W(r)-B(r))/r>0$.

At any initial eligible cap $a$, imitating rank $z\le a$ gives type $v$ the payoff
\[
 a^{-p}\left[(v-B(z))z^p+\int_z^a V_t(v)\,d(t^p)\right].
\]
Raising the imitated rank from $z_1$ to $z_2$ changes this payoff by
$a^{-p}\int_{z_1}^{z_2}[v-V_t(v)-\mathcal W(t)]\,d(t^p)$.
The optimized payoff is a supremum of affine functions of $v$ with slopes in $[0,1]$.
Hence $v-V_t(v)$ is nondecreasing, so the integrand is nonnegative below the true rank and nonpositive above it. Bids above the maximum only raise the price. The payoff is continuous in $(a,z,v)$ at $a>0$ by boundedness, measurability in $t$, and the uniform Lipschitz bound in $v$. Maximizing on $[0,a]$ preserves continuity in the cap. The top type wins and has willingness $B(a)$.

In Appendix~\ref{oo:sec:open}, we specify feasible beliefs at every history and optimal bids outside the inferred support. By Lemmas~\ref{oo:lem:reserve} and~\ref{oo:lem:verify}, the continuation bids are optimal, so optimizing over the first bid covers deviations at both stages. The construction is measurable by \autoref{oo:prop:general}, and \eqref{oo:eq:inverse} gives continuously differentiable interior inverse bids. Taking $a=1$ establishes existence under both orders.
\end{proof}

\subsection{Uniqueness}\label{oo:sec:uniqueness}

\begin{proof}[Proof of part~(ii) of \autoref{thm:global-existence}]
Write $Q=F^{-1}$ and $B_k=\beta_k^F\circ Q$ for $k\ge2$.
The relevant open stages have $(p,A,C)=(m-1,Q,Q)$ under $\CO$ at each
proper eligible cap $a<1$, and $(p,A,C)=(m,B_{m-1},B_m)$ under $\OC$ at $a=1$.
Use $E,N,L$ from \autoref{oo:sec:open} and put $S=p+n-1$, $x=Q(r)$, $y=Q(u)$.
As we show in Appendices~\ref{oo:sec:open} and~\ref{app:one-group}, every
regular branch satisfies \eqref{oo:eq:FOCE}--\eqref{oo:eq:FOCN} and the
terminal conditions \eqref{oo:eq:terminal} and has positive interior slacks.
Both bid supports start at zero, and the positive terminal bid is strictly
below $Q(u_T)$ by the deviation preceding \autoref{lem:ordinary-lower}.

\emph{Bounds near zero.} Constants $c,M>0$ below may change between uses.
The elasticity bounds give
$(t/v)^{\overline e}\le F(t)/F(v)\le(t/v)^{\underline e}$ for $0<t\le v$
near zero. The symmetric first-price bidding formula therefore gives, for each fixed $k\ge2$,
$cv\le\beta_k^F(v)\le(1-c)v$ and $rB_k'(r)\ge cQ(r)$.
For $C=Q$ under $\CO$, use $rQ'(r)=x/e(x)$ directly.
Thus $cx\le C(r)\le x$, $d\log C/d\log x\ge c$, and
$rC'(r)\ge cx$ and $rA'(r)\ge cx$.
\autoref{lem:ordinary-lower} gives $b<y\le Mb$. Under $\CO$, \autoref{het:lem:co-ordering} gives $x<y$, so $x\le Mb$.
For $\OC$, put $\varphi=y/C(r)$.
Since $N\le py$ and $E>n(C-y)$, the inverse-bid equations give, whenever
$\varphi\le\varepsilon<1/2$,
\[
\frac{d\log\varphi}{d\log x}
=\frac{e(x)}{e(y)}\frac NE-\frac{d\log C}{d\log x}
\le M\varphi-c\le-c/2
\]
for sufficiently small fixed $\varepsilon>0$.
On this lower-tail interval, the set $\{x:\varphi(x)\le\varepsilon\}$ is an upper interval.
If $\varphi\le\varepsilon$ for all sufficiently small $x$, integration
backward gives $\varphi\to\infty$ as $x\downarrow0$, a contradiction.
Hence $\varphi>\varepsilon$
near zero, and $x\le C/c<y/(c\varepsilon)\le Mb$.
We have proved $b<x,y\le Mb$ on each regular branch near zero.

\emph{Comparison.} If two branches have the same terminal bid at a given
cap, they have the same terminal state, since \eqref{oo:eq:terminal} gives
$Q(u_T)=\min\{1,(nC(a)-b_T)/(n-1)\}$. With $b_0=0$,
\autoref{oo:lem:backward-uniqueness} applies to $(q,p,a)=(0,m-1,a)$,
$a<1$, under $\CO$ and to $(1,m,1)$ under $\OC$.

Otherwise label their terminal bids $\tau_1<\tau_2$. At $\tau_1$,
$r_1=a>r_2$. If $u_1=1$ then $u_1>u_2$. If $u_1<1$, $E_1=0<E_2$
and $C(r_1)>C(r_2)$ again give $u_1>u_2$. Both inequalities persist
backward. At an earlier first contact, the cross-effects in
\autoref{oo:lem:competitive} would give $r_1'<r_2'$ if the eligible
ranks meet alone, and $u_1'<u_2'$ if the ineligible ranks meet alone.
These signs preclude strict ordering immediately to the right.
Simultaneous contact contradicts interior uniqueness.
Set $d_1=\log(r_1/r_2)>0$, $d_2=\log(u_1/u_2)>0$ and
$H=pd_1+nd_2$. Near zero the value ratios are at most $M$, and
$d\log F(v)/d\log v\le\overline e$, so $d_1,d_2\le\overline e\log M$.

The ineligible first-order condition gives
\[
H'=\Phi(r_1,u_1;b)-\Phi(r_2,u_2;b),\qquad
\Phi(r,u;b)=\frac1{y-b}+\frac{N}{(y-b)L}.
\]
On a coordinatewise nondecreasing path joining the two states inside
$E,N\ge0$, direct differentiation and the cross-effect formula in \autoref{oo:lem:competitive} give
\begin{align*}
\partial_{\log u}\Phi
&=\left(\frac{(p-1)(A-b)}L-1\right)\frac{uQ'(u)}{(y-b)^2}
\le-\frac cb,\\
\partial_{\log r}\Phi
&=-\frac{p\{(p-1)rA'E+n rC'N\}}{(y-b)L^2}
\le-\frac cb.
\end{align*}
For the first bound use $(p-1)(A-b)/L\le(p-1)/S<1$ and
$uQ'(u)=y/e(y)\ge y/\overline e$.
For the second use the scale bounds, $L\le pnMb$ and
$(p-1)E+nN\ge(p-1)L/p$.
Such a path follows
$u(r)=\max\{u_2,F(((p-1)A(r)+b)/p)\}$ from $r_2$ to $r_1$ and then moves
vertically to $u_1$. Along the first part, the horizontal segment preserves $E\ge0$ as
$C$ increases. On the $N=0$ segment, $pE=L>0$ since $C(r)\ge
C(r_2)>b$ and $C\ge A$. On the vertical segment $N$ increases and
$E$ decreases to its positive value at $(r_1,u_1)$.
Integrating the gradient along this path gives, for some $\eta>0$,
\[
H'(b)\le-\frac cb(d_1+d_2)\le-\frac{\eta}{b}H(b).
\]
Consequently $H(b)\ge H(b_*)(b_*/b)^\eta\to\infty$ as $b\downarrow0$,
contradicting boundedness. Each open stage therefore has a unique regular
branch, and its ineligible-only tail is fixed by \eqref{oo:eq:tail}.

Under $\OC$, \autoref{oo:lem:reserve} fixes the final symmetric bid.
Under $\CO$, uniqueness at every proper cap of the continuation game
fixes the willingness $\mathcal W(r)$. Applying \eqref{eq:onegroup-payment}
to the initial set-aside and using boundedness at zero gives
$r^{m-1}\widetilde b_C(r)=\int_0^r \mathcal W(t)\,d(t^{m-1})$,
hence $\widetilde b_C=\T_{m-1}\mathcal W$.
This establishes on-path uniqueness without assuming differentiability of
the initial bid.
\end{proof}

\begin{lemma}[Continuity in the common power exponent]
\label{oo:lem:power-continuity}
Suppose both groups draw values from $F(v)=v^\alpha$, and fix the group
sizes. For each $\alpha>0$, every open stage has a unique regular branch,
by the proof of \autoref{thm:global-existence}(ii). Fix an eligible
bidder's percentile $r\in(0,1)$. In the initial open auction, the
percentile of the ineligible bidder who matches her bid on that branch
varies continuously with $\alpha$. The same holds in the final open
continuation game at any fixed set-aside winner's percentile $a\in(r,1)$.
\end{lemma}

\begin{proof}
Let $\alpha_j\to\alpha>0$. The quantiles $Q_j(r)=r^{1/\alpha_j}$ converge
uniformly on $[0,1]$ to $Q(r)=r^{1/\alpha}$ and in $C^1$ on compact
interior rank intervals. Fix a proper eligible rank cap for the final
open auction, or cap one for the initial open auction. By
\autoref{oo:lem:noncollapse}, the terminal bids are bounded away from
zero and both inverse ranks are equicontinuous at bid zero. Away from
zero, \autoref{oo:lem:rent} bounds the denominators in
\eqref{oo:eq:inverse} away from zero, so the inverse slopes are uniformly
bounded. Parameterizing by the fraction of the
terminal bid, as in the proof of \autoref{oo:prop:general}, we find that every
subsequence has a further subsequence converging uniformly to a branch
for $Q$. The same fixed-cap argument gives \eqref{oo:eq:terminal}
and strict increase of both limiting inverse ranks on the interior.
By the fixed-cap uniqueness established in the proof of
\autoref{thm:global-existence}(ii), this is the unique regular branch for $Q$.
At a fixed
interior eligible rank, strict increase gives convergence of its bid
and hence of the ineligible rank tied at that bid.
\end{proof}

\fi

\end{document}